\documentclass{article}
\usepackage{fullpage}
\usepackage{amsmath,amssymb,amsthm}
\usepackage{graphicx,booktabs,xcolor}
\usepackage{microtype}
\IfFileExists{algpseudocode.sty}{\usepackage{algorithm,algpseudocode}}{%
  \usepackage{float}
  \floatstyle{ruled}\newfloat{algorithm}{htbp}{loa}\floatname{algorithm}{Algorithm}
  \floatstyle{plain}
  \newcounter{BEXline}\newlength{\BEXindent}
  \newenvironment{algorithmic}[1][]{\setcounter{BEXline}{0}\setlength{\BEXindent}{0pt}%
    \begin{list}{}{\setlength{\leftmargin}{1.8em}\setlength{\labelwidth}{1.45em}%
    \setlength{\labelsep}{.35em}\setlength{\itemsep}{0pt}\setlength{\parsep}{0pt}%
    \setlength{\topsep}{3pt}}}{\end{list}}
  \newcommand{\Statex}{\item[]}
  \newcommand{\State}{\stepcounter{BEXline}\item[{\footnotesize\arabic{BEXline}:}]\hspace*{\BEXindent}}
  \newcommand{\Loop}{\State\textbf{loop}\addtolength{\BEXindent}{1.5em}}
  \newcommand{\For}[1]{\State\textbf{for} ##1 \textbf{do}\addtolength{\BEXindent}{1.5em}}
  \newcommand{\If}[1]{\State\textbf{if} ##1 \textbf{then}\addtolength{\BEXindent}{1.5em}}
  \newcommand{\EndLoop}{\addtolength{\BEXindent}{-1.5em}\State\textbf{end loop}}
  \newcommand{\EndFor}{\addtolength{\BEXindent}{-1.5em}\State\textbf{end for}}
  \newcommand{\EndIf}{\addtolength{\BEXindent}{-1.5em}\State\textbf{end if}}
  \newcommand{\Return}{\textbf{return}\space}
}
\usepackage{tikz}
\usepackage[nocompress]{cite}
\definecolor{refblue}{HTML}{205F97}
\usepackage[colorlinks=true,linkcolor=refblue,citecolor=refblue,urlcolor=refblue]{hyperref}
\newcommand*{\paperref}[2]{\hyperref[#2]{#1~\ref*{#2}}}
\hypersetup{pdftitle={Compound Determinant Criteria for Optimal Experimental Design},pdfauthor={Radoslav Harman}}
\hypersetup{pdfkeywords={Approximate design, design augmentation, vertex-exchange algorithm, generalized variance, sensitivity function}}
\newcommand{\R}{\mathbb R}

\newcommand{\Wbb}{\mathbb W}

\newcommand{\Ac}{\mathcal A}

\newcommand{\Lc}{\mathcal L}

\newcommand{\Rn}{\mathcal R}
\newcommand{\Sc}{\mathcal S}

\newcommand{\Xc}{\mathcal X}

\newcommand{\0}{\mathbf 0}
\newcommand{\1}{\mathbf 1}
\newcommand{\ab}{\mathbf a}
\newcommand{\bb}{\mathbf b}
\newcommand{\bbeta}{\boldsymbol \beta}
\newcommand{\cb}{\mathbf c}
\newcommand{\db}{\mathbf d}
\newcommand{\e}{\mathbf e}
\newcommand{\f}{\mathbf f}

\newcommand{\g}{\mathbf g}

\newcommand{\hb}{\mathbf h}

\newcommand{\p}{\mathbf p}

\newcommand{\ub}{\mathbf u}
\newcommand{\vb}{\mathbf v}
\newcommand{\w}{\mathbf w}
\newcommand{\x}{\mathbf x}
\newcommand{\y}{\mathbf y}
\newcommand{\z}{\mathbf z}

\newcommand{\A}{\mathbf A}

\newcommand{\B}{\mathbf B}

\newcommand{\Cb}{\mathbf C}

\newcommand{\E}{\mathbf E}
\newcommand{\F}{\mathbf F}

\newcommand{\G}{\mathbf G}
\newcommand{\Hb}{\mathbf H}
\newcommand{\I}{\mathbf I}
\newcommand{\J}{\mathbf J}

\newcommand{\M}{\mathbf M}

\newcommand{\N}{\mathbf N}
\newcommand{\Pb}{\mathbf P}
\newcommand{\Pib}{\boldsymbol \Pi}

\newcommand{\Q}{\mathbf Q}
\newcommand{\Rb}{\mathbf R}
\newcommand{\Sb}{\mathbf S}

\newcommand{\T}{\mathbf T}
\newcommand{\U}{\mathbf U}
\newcommand{\V}{\mathbf V}
\newcommand{\W}{\mathbf W}
\newcommand{\X}{\mathbf X}
\newcommand{\Y}{\mathbf Y}
\newcommand{\Z}{\mathbf Z}

\DeclareMathOperator{\Conv}{conv}
\DeclareMathOperator{\tr}{tr}
\DeclareMathOperator{\rank}{rank}
\DeclareMathOperator{\diag}{diag}

\theoremstyle{plain}

\newtheorem{theorem}{Theorem}
\newtheorem{lemma}{Lemma}
\newtheorem{corollary}{Corollary}

\newtheorem{proposition}{Proposition}

\theoremstyle{definition}
\newtheorem{example}{Example}
\newtheorem*{calibrationcontinued}{\paperref{Example}{ex:calibration} (continued)}
\newcommand{\exampleendmark}{%
    \renewcommand{\qedsymbol}{\ensuremath{\lozenge}}%
    \qed
}
\AddToHook{env/example/end}{\exampleendmark}
\AddToHook{env/calibrationcontinued/end}{\exampleendmark}

\title{Compound Determinant Criteria\\for Optimal Experimental Design}
\author{Radoslav Harman\\[3pt]
    \small Department of Applied Mathematics and Statistics,\\
    \small Faculty of Mathematics, Physics and Informatics,\\
    \small Comenius University in Bratislava, Slovakia}

\begin{document}
\maketitle

\begin{abstract}
We identify a class of compound determinant criteria for experimental design that admits a unified theoretical and computational treatment. By taking arithmetic means of generalized variances for parameter systems of the same dimension, we recover the standard $D$-, $c$-, $A$-, and $I$-criteria and all characteristic criteria. The same construction allows us to tailor criteria to specific experimental objectives. We consider single-response models with uncorrelated observations and a positive definite prior information matrix arising, for example, from a fixed set of trials or a Bayesian prior on the model parameters. We establish analytic and algebraic properties shared by these criteria. For approximate designs, we derive an equivalence theorem and a lower bound on efficiency. We also characterize the polytope of all optimal designs.

For every criterion in the class, the loss is a convex rational function of the weight transferred between two design points, with numerator and denominator of degree at most two. This yields a closed-form expression for the optimal transfer and leads to a simple batch vertex-exchange algorithm for the entire class. We prove almost-sure convergence of the criterion values to the optimum under uniformly random orderings within batches. With the default batch sizes, we derive an upper bound on the expected objective gap that decreases geometrically with the number of batches.
\end{abstract}

%%%%%%%%%%%%%%%%%%%%%%%%
\section{Introduction}

The aim of optimal experimental design is to obtain as much useful information as possible about the underlying statistical model (see, e.g., \cite{Chaloner1984,pukelsheim,ChalonerVerdinelli1995,AtkinsonEA07,Huan2024}). A central question is how to measure this information, that is, how an experimenter should choose an optimality criterion that reflects the objectives of the experiment and, at the same time, makes it possible to identify efficient designs by analytic or numerical methods.

In this paper, we consider experiments in which several, possibly overlapping, systems of parameters are of interest. We seek to give experimenters the freedom to choose these systems and their relative importance while retaining a common theory and a single algorithm for computing optimal designs. To this end, we identify a class of compound determinant criteria, which we call compound $D_A$-criteria, or $D_\Ac$-criteria for short, where $\Ac$ specifies the parameter systems of interest. The class includes the $D$-, $D_S$-, $c$-, $A$- and $I$-criteria, the characteristic criteria and many others.

Consider a finite set $\Xc=\{x_1,\ldots,x_N\}$ of candidate design points, each specifying the experimental conditions of a trial. An approximate design $\w$ assigns to each $x_i$ a weight $w_i \in [0,1]$ representing the proportion of trials to be performed at $x_i$. The set of all designs is therefore the probability simplex
\begin{equation*}
    \Wbb=\left\{\w\in\R^N:w_i\geq0\ \text{for all }i,\ \sum_{i=1}^N w_i=1\right\}.
\end{equation*}
The support of $\w$ has index set $S(\w):=\{i:w_i>0\}$. Even for very large $N$, an optimal design may require relatively few support points (see \paperref{Proposition}{lem:optimal-support}).

To carry out $n$ trials, we need a so-called exact design, i.e., nonnegative integer trial counts summing to $n$. We can round the numbers $nw_i$ while preserving their sum (see, e.g., Chapter~12 of \cite{pukelsheim}) or use an exact design algorithm on the support of $\w$ (e.g., \cite{sagnol2015}). Unless otherwise specified, we use the term design for an approximate design.

We assume that each design $\w\in\Wbb$ is associated with an $m\times m$ information matrix $\M(\w)$ of the form
\begin{equation}\label{eq:intro_information}
    \M(\w) := \M_{\B,\F}(\w) := \B + \sum_{i=1}^N w_i \f_i\f_i^T,
\end{equation}
where $\B$ is a known positive definite $m \times m$ matrix and $\f_1,\ldots,\f_N\in\R^m$ are known vectors collected as columns of the matrix $\F:=[\f_1\ \cdots\ \f_N]$. This form of the information matrix arises naturally in single-response regression models with uncorrelated observations, after normalization by the number of trials to be designed and omission of any common positive factor. In this setting, $\B$ represents prior information and $\f_i$ is the regressor vector corresponding to the design point $x_i$.

Positive definiteness of $\B$ ensures that $\M(\w)$ is nonsingular for every design. For singular or zero prior information, \paperref{Section}{ssec:regularization} shows how to reduce the problem to one with positive definite prior information and attain any prescribed efficiency below one, provided that the parameter systems of interest are jointly estimable.

To compare designs, we use functions of their information matrices called optimality criteria. Our building blocks are the criteria of $D_A$-optimality in their determinant form. Let $\A$ be an $m\times s$ matrix of rank $s$, where $1\leq s\leq m$. For any positive definite $m\times m$ information matrix $\M$, the corresponding $D_A$-criterion is defined by
\begin{equation}\label{eq:intro_DA}
    \Psi_\A(\M) := \det(\A^T\M^{-1}\A).
\end{equation}
As we illustrate below, this criterion arises naturally when we seek to minimize the generalized variance of an estimator of $\A^T\bbeta$, where $\bbeta\in\R^m$ is the parameter vector of the underlying statistical model.

With this interpretation in mind, suppose that we are interested in estimating several parameter systems $\A_1^T\bbeta,\ldots,\A_K^T\bbeta$, each of dimension $s$. Given $\Ac=(\A_1,\ldots,\A_K)$, where each $\A_k$ is an $m\times s$ matrix of rank $s$, we define the compound $D_A$-criterion by
\begin{equation}\label{eq:intro_CoDA}
    \Psi_\Ac(\M) := \sum_{k=1}^K \Psi_{\A_k}(\M).
\end{equation}
We call $s$ the degree of the criterion and $r:=\rank(\A_{\circ})$ its rank, where $\A_{\circ}:=[\A_1\ \cdots\ \A_K]$. Although the representation \eqref{eq:intro_CoDA} need not be unique, $r$ is intrinsic to $\Psi_\Ac$ as a function on positive definite matrices (by \paperref{Lemma}{lem:CoDA_gradient1} in the following section). Note also that since all components have the same degree $s$, the function $\Phi_\Ac:=\Psi_\Ac^{-1/s}$ is positively homogeneous of degree one; ratios of its values thus provide a natural measure of design efficiency.

In Section~10.9 of \cite{AtkinsonEA07}, compound $D_A$-optimality refers to minimizing a weighted sum of log determinants or, equivalently, a weighted \emph{geometric} mean of generalized variances. Minimizing \eqref{eq:intro_CoDA} amounts to minimizing their \emph{arithmetic} mean. For $K=1$, both formulations reduce to ordinary $D_A$-optimality.

\begin{samepage}
Taking the arithmetic mean brings two entire families of criteria within the scope of our theory and algorithm. For $s=1$, sums of variances yield all linear criteria, including $A$- and $I$-optimality. For each~$s$, summing over all $s$-dimensional parameter subvectors gives the characteristic criterion $\Omega_s$.\footnote{Neither a linear criterion of rank $r>1$ nor a characteristic criterion of degree $s<m$ is proportional to a finite weighted geometric mean of $D_A$-criteria. Indeed, let $\ub$ be a unit vector in the column space of a matrix defining a component with positive weight. As $\M^{-1}\to\I_m-\ub\ub^T$, that component and hence the geometric mean tend to zero. The respective limits in \eqref{eq:intro_linear} and \eqref{eq:intro_characteristic} are $\tr(\A^T(\I_m-\ub\ub^T)\A)>0$ and $\binom{m-1}{s}>0$.}\par
\end{samepage}

The arithmetic mean also has a computational advantage. Along a pairwise exchange of design weights, each component is a ratio of two polynomials of degree at most two in the weight transferred. All components share the same denominator. A weighted geometric mean of the numerators need not be a polynomial, whereas their sum has degree at most two for every $K$. Thus, for a transfer of weight $\alpha$ from $x_j$ to $x_i$, we have
\begin{equation*}
    \Psi_\Ac(\M+\alpha\f_i\f_i^T-\alpha\f_j\f_j^T) = \Psi_\Ac(\M)\frac{1+\tilde{\tau}\alpha+\tilde{\delta}\alpha^2}{1+\tau\alpha+\delta\alpha^2},
\end{equation*}
where $\M=\M(\w)$, $-w_i\leq\alpha\leq w_j$ and $\tilde{\tau},\tilde{\delta},\tau,\delta$ are explicitly computable constants. We can minimize this convex rational function of $\alpha$ in closed form over the feasible interval. This is the basic step of our batch vertex-exchange algorithm (BEX).

To illustrate the statistical meaning of \eqref{eq:intro_information}--\eqref{eq:intro_CoDA}, consider independent normal observations with common variance $\sigma^2$ and mean $\f^T\bbeta$ for a trial with regressor $\f$. For a choice of the design point $x_i \in \Xc$ the regressor is $\f=\f_i$. Suppose that we augment $b$ fixed trials corresponding to the regressors $\f^{(b)}_1,\ldots,\f^{(b)}_b$ by $n$ trials designed according to $\w$. If $\f^{(b)}_1,\ldots,\f^{(b)}_b$ span $\R^m$ then
\begin{equation*}
    \B=\frac{1}{n}\sum_{j=1}^b \f^{(b)}_j(\f^{(b)}_j)^T
\end{equation*}
is positive definite and $(n/\sigma^2)\M(\w)$ is the Fisher information matrix for $\bbeta$ based on all $b+n$ trials. Such problems arise in optimal augmentation and data fusion \cite{CoveyCrump1970,AtkinsonEA07,Li2023}. For each $k$, the generalized variance of the best linear unbiased estimator of $\A_k^T\bbeta$ is $(\sigma^2/n)^s\Psi_{\A_k}(\M(\w))$.

In the Bayesian version of the same model, suppose instead that $\sigma^2$ is known and $\bbeta\sim\mathcal N(\bbeta_0,\sigma^2\Rb^{-1})$ with $\Rb$ positive definite. Taking $\B=\Rb/n$ gives $(n/\sigma^2)\M(\w)$ as the posterior precision matrix after $n$ trials \cite{Chaloner1984,ChalonerVerdinelli1995}. Now $(\sigma^2/n)^s\Psi_{\A_k}(\M(\w))$ is the determinant of the posterior covariance matrix of $\A_k^T\bbeta$. 

Note that in both settings, for a fixed amount of prior information, $\B$ is inversely proportional to $n$. Therefore, in contrast to the classical situation $\B=\0$, the optimal design may depend on the number of trials to be designed. 

In an augmentation problem, we can assess the precision provided by the initial design in advance. We can then choose a compound $D_A$-criterion targeting functions of the parameters estimated with insufficient precision under that design. Related ideas have been explored in \cite{Liu2023}. More generally, $\B$ can also serve as a regularization term \cite{DuMuchel1994,Gutman2014}. 

For $K=1$, every $D_\Ac$-criterion reduces to an ordinary $D_A$-criterion. Taking $s=1$ then gives $c$-optimality for estimating a scalar linear function of $\bbeta$. Choosing $s$ columns of $\I_m$ gives $D_S$-optimality for the corresponding subvector of $\bbeta$. The numerous applications include target-dose estimation \cite{DetteEA2008}, estimation in the presence of nuisance block effects \cite{GoosDonev2006} and, for more general $\A$, estimation of treatment contrasts, e.g., \cite{RosaHarman2016}.

If we fix $s=1$ and allow $K$ to vary, we obtain precisely the so-called linear criteria\footnote{These criteria are linear in the inverse information matrix $\M^{-1}$.}
\begin{equation}\label{eq:intro_linear}
    \Upsilon_\A(\M) := \tr(\A^T\M^{-1}\A),
\end{equation}
where $\A$ is any $m\times r$ matrix of rank $r$, $1\leq r\leq m$. Indeed, writing $\A=[\ab_1\ \cdots\ \ab_r]$ gives $\Upsilon_\A=\Psi_\Ac$ for $\Ac=(\ab_1,\ldots,\ab_r)$. Conversely, every linear criterion, i.e., a sum $\sum_{k=1}^K\ab_k^T\M^{-1}\ab_k$ with nonzero $\ab_k\in\R^m$, admits the representation \eqref{eq:intro_linear}; it suffices to choose a matrix $\A$ of full column rank such that $\A\A^T=\sum_{k=1}^K\ab_k\ab_k^T$. In the frequentist model above, $\Psi_\A$ is proportional to the generalized variance of the best linear unbiased estimator of $\A^T\bbeta$, while $\Upsilon_\A$ is proportional to its \emph{total} variance. Special cases include $A$-optimality for $\Ac=(\e_1,\ldots,\e_m)$, where $\e_i$ are the standard unit vectors in $\R^m$, and uniform or weighted $I$-optimality, also called $V$-optimality (see Section~10.6 of \cite{AtkinsonEA07}).

The class also includes the characteristic criteria (see \cite{LopezFidalgoRodriguezDiaz1998,RodriguezDiazLopezFidalgo2003}). For $1\leq s\leq m$, these are defined by
\begin{equation}\label{eq:intro_characteristic}
    \Omega_s(\M):= \sum_{I\subseteq[m], |I|=s} \det([\M^{-1}]_I),
\end{equation}
where $[m]=\{1,\ldots,m\}$ and $[\M^{-1}]_I$ denotes the principal submatrix of $\M^{-1}$ with rows and columns indexed by $I$. Each summand is a $D_A$-criterion with $\A$ formed by selecting the columns of $\I_m$ indexed by $I$. Thus $\Omega_s$ is proportional to the average generalized variance for all $s$-dimensional parameter subvectors (see also Section~4.2 of \cite{PronzatoWynnZhigljavsky2017}). These criteria interpolate between $A$-optimality ($s=1$) and $D$-optimality ($s=m$). For their interpretation in terms of elementary symmetric polynomials and their logarithmic convexity, see \cite{MarietSra2017}.

Orthogonal averaging singles out $\Omega_s$ among the compound $D_A$-criteria of degree $s$. A criterion $\Psi$ is orthogonally invariant if $\Psi(\U^T\M\U)=\Psi(\M)$ for every positive definite $\M$ and every orthogonal $\U$ (e.g., \cite{Harman2004}). Equivalently, $\Psi(\M)$ depends only on the eigenvalues of $\M$.

\begin{proposition}\label{prop:orthogonal_averaging}
Let $\Psi_\Ac$ be a compound $D_A$-criterion of degree $s$, $1\leq s\leq m$, and let $\U$ be uniformly distributed on the orthogonal group $\mathcal{O}(m)$. Then, for every positive definite $m\times m$ matrix $\M$,
\begin{equation*}
    \mathbb{E}_{\U}\bigl[\Psi_\Ac(\U^T\M\U)\bigr]
    = \binom{m}{s}^{-1}\Psi_\Ac(\I_m)\,\Omega_s(\M).
\end{equation*}
Consequently, $\Psi_\Ac$ is orthogonally invariant if and only if it is a positive multiple of $\Omega_s$.
\end{proposition}
Note that we collect all nontrivial proofs in \paperref{Appendix}{app:proofs}.

For each fixed $s$, the class of compound $D_A$-criteria is closed under finite positive linear combinations. Indeed, any positive weight $c$ assigned to an individual $D_A$-criterion can be absorbed into its coefficient matrix, since $c\Psi_\A=\Psi_{c^{1/(2s)}\A}$. This method of combining several design objectives, an approach known as compounding, can yield criterion-robust designs (e.g., \cite{CookWong1994,DuarteEA2026}).

As in ordinary $A$-optimality, unless $m=s$, the choice of units can matter for $D_\Ac$-optimality. Rescaling one system by a factor $c>0$ multiplies its generalized variance by $c^{2s}$. This can change the design minimizing the arithmetic mean, whereas the minimizers of the geometric mean are unaffected. Equal weights are therefore natural when the systems are of equal interest and their losses are measured on a common scale. To combine relative losses, we can choose a positive definite reference information matrix $\N$, for instance $\N=\B$, and set
\begin{equation*}
    c_k:=\bigl(\det(\A_k^T\N^{-1}\A_k)\bigr)^{-1/(2s)}, \:\: k=1,\ldots,K.
\end{equation*}
The resulting compound criterion is
\begin{equation*}
    \sum_{k=1}^K\Psi_{c_k\A_k}(\M) = \sum_{k=1}^K \frac{\Psi_{\A_k}(\M)}{\Psi_{\A_k}(\N)},
\end{equation*}
so that each component equals one at $\N$ and is unaffected by changes in the units of the quantities to be estimated. An analogous standardization in \cite{Dette1997}, equation~(2.4), divides each variance by its own attainable minimum.

A compound $D_A$-criterion can also be tailored to a specific experimental problem. \paperref{Example}{ex:calibration} illustrates how such a criterion arises when several parameter systems of interest overlap.

\begin{example}[Optimal augmentation of a calibration experiment]\label{ex:calibration}
Consider an instrument that measures a physical signal, such as light absorbance, to determine the concentration of a substance in a solution. Calibration consists in measuring samples of known concentrations to establish the relationship between concentration and expected signal. When this relationship is linear, joint estimation of the intercept and slope is of interest, for instance, in assessing the uncertainty of the entire calibration line \cite{MandelLinnig1957,Hunter1981}.

Suppose that we calibrate the instrument for four substances, measured separately in the same solvent under identical conditions. Throughout this example, point $0$ denotes the blank, consisting of the solvent alone. Point $k\in \{1,2,3,4\}$ denotes the standard for substance $k$, a solution of that substance alone at a known concentration.

For each substance we wish to calibrate the instrument over the range from the blank to its standard. We therefore express the concentration $x$ as a fraction of the concentration in that standard. The calibration lines $\mu_k(x)=\beta_0+\beta_k x$, $k\in \{1,2,3,4\}$, have a common intercept, the expected signal at the blank, and possibly different slopes. We assume independent measurement errors with common variance $\sigma^2$.

Our objective is to estimate the four lines with equal emphasis. Each line is determined by the two mean signals $(\mu_k(0),\mu_k(1))=(\beta_0,\beta_0+\beta_k)$ at the blank and the corresponding standard. All four pairs are expressed in the same signal units. We therefore minimize the sum of the generalized variances of their estimators. Since the transformation from $(\beta_0,\beta_k)$ to $(\beta_0,\beta_0+\beta_k)$ has determinant one, we can equivalently use the compound $D_A$-criterion with $m=5$, $s=2$, $K=4$ and $\A_k=[\e_1\ \e_{k+1}]$ for all $k\in \{1,2,3,4\}$.

Suppose that $24$ trials have already been performed at the blank and $14$ at each standard. How should we allocate $40$ further trials among these five design points? Let $n_0$ and $n_k$ denote the final counts at the blank and at standard $k$, respectively. It is straightforward to show that ordinary $D$-optimality maximizes $n_0\prod_{k=1}^4 n_k$, giving $24$ trials at each point, i.e., $10$ additional measurements at each standard. For the compound criterion, the sum of the four generalized variances is $\sigma^4 n_0^{-1}\sum_{k=1}^4 n_k^{-1}$. Its minimum is attained at $n_0=60$ and $n_k=15$ for every $k$ (\paperref{Figure}{fig:calibration-augmentation}). Both optimal approximate designs yield integer trial counts and therefore also solve the corresponding exact design problems.

Under the compound criterion, each standard receives one new trial and the blank receives $36$, since it contributes to all four pairs. For each calibration line, the resulting augmentation reduces the area of the unit covariance ellipse of the intercept and slope estimators by $20\%$ relative to ordinary $D$-optimality. Moreover, the absolute value of the correlation between the two estimators decreases from $1/\sqrt{2}$ to $1/\sqrt{5}$.
\end{example}

\begin{figure}[!htbp]
\centering
\definecolor{calInk}{HTML}{1C3045}
\definecolor{calRed}{HTML}{AD3744}
\definecolor{calBlue}{HTML}{205F97}
\definecolor{calGrid}{HTML}{D6E0E9}
\resizebox{.93\linewidth}{!}{%
\begin{tikzpicture}[x=1cm,y=1cm,font=\sffamily\small,text=calInk,
    line cap=round,line join=round,inner sep=1pt,
    head/.style={font=\sffamily\bfseries},
    ordinary/.style={draw=calRed,line width=1.0pt,dash pattern=on 3pt off 1.65pt},
    compound/.style={draw=calBlue,line width=1.1pt},
    base/.style={draw=calInk!70,line width=.45pt},
    guide/.style={draw=calGrid,line width=.43pt}]
% One shared blank, four standards. The last two designs show additions only.
\foreach \pos/\heading/\col/\blankcount/\stdcount/\total in {
  0/{Initial trials}/calInk/24/14/{80 fixed trials},
  3.55/{$D$-optimality}/calRed/0/10/{40 new trials},
  7.10/{$D_\Ac$-optimality}/calBlue/36/1/{40 new trials}}{
  \node[head,text=\col] at (\pos,2.1) {\heading};
  \begin{scope}[xshift=\pos cm,
     count/.style={circle,minimum size=5.8mm,draw=\col,fill=\col!9,
                   text=\col,line width=.75pt,font=\sffamily\bfseries}]
    \foreach \ang in {45,135,225,315}{
      \draw[draw=calInk!38,line width=.65pt] (0,0)--(\ang:1.32);
      \node[count] at (\ang:1.32) {\stdcount};
    }
    \ifnum\blankcount=0
      \node[count,fill=white,densely dashed] at (0,0) {0};
    \else
      \node[count] at (0,0) {\blankcount};
    \fi
    \node at (0,-1.92) {\total};
  \end{scope}
}
% The same axes and the same units for both covariance ellipses.
\node[head] at (11.97,2.1) {Coefficient errors};
\begin{scope}[xshift=11.97cm,x=4.88cm,y=4.88cm]
  \foreach \h in {-.288675135,.288675135}
    \draw[calInk!45,dash pattern=on 1.3pt off 1.8pt] (-.33,\h)--(.33,\h);
  \draw[guide] (-.33,0)--(.33,0) (0,-.33)--(0,.33);
  \draw[base] (-.33,.33)--(-.33,-.33)--(.33,-.33);
  \foreach \t in {-.2,0,.2}{
    \draw[base] (\t,-.33)--(\t,-.345) (-.33,\t)--(-.345,\t);
    \node at (\t,-.39) {$\pgfmathprintnumber{\t}$};
    \node[left=1pt] at (-.345,\t) {$\pgfmathprintnumber{\t}$};
  }
  \foreach \nz/\nk/\styleline in {24/24/ordinary,60/15/compound}{
    \draw[\styleline] plot[domain=0:360,samples=121,variable=\ct,smooth]
      ({cos(\ct)/sqrt(\nz)},{sin(\ct)/sqrt(\nk)-cos(\ct)/sqrt(\nz)}) --cycle;
  }
  \node at (0,-.463) {Intercept ($u$)};
  \node[rotate=90] at (-.578,0) {Slope ($v$)};
\end{scope}
\draw[ordinary] (2.18,-2.83)--(2.94,-2.83);
\node[anchor=west] at (3.04,-2.83) {$D$-optimality};
\draw[compound] (6.02,-2.83)--(6.78,-2.83);
\node[anchor=west] at (6.88,-2.83) {Compound $D_A$-optimality};
\end{tikzpicture}%
}
\caption{Optimal augmentation of the calibration experiment. The central node represents the shared blank and the four outer nodes the standards. The unit covariance ellipses $n_0u^2+n_k(u+v)^2=1$ are based on all $120$ trials, with intercept and slope errors measured in units of $\sigma$. Under normal errors, rescaling these ellipses and centring them at the estimated parameter pairs gives joint confidence ellipses. Relative to ordinary $D$-optimality, compound $D_A$-optimality reduces the variance of the fitted mean response by $60\%$ at the blank and increases it by $60\%$ at each standard. The slope variance remains unchanged at $\sigma^2/12$.}
\label{fig:calibration-augmentation}
\end{figure}
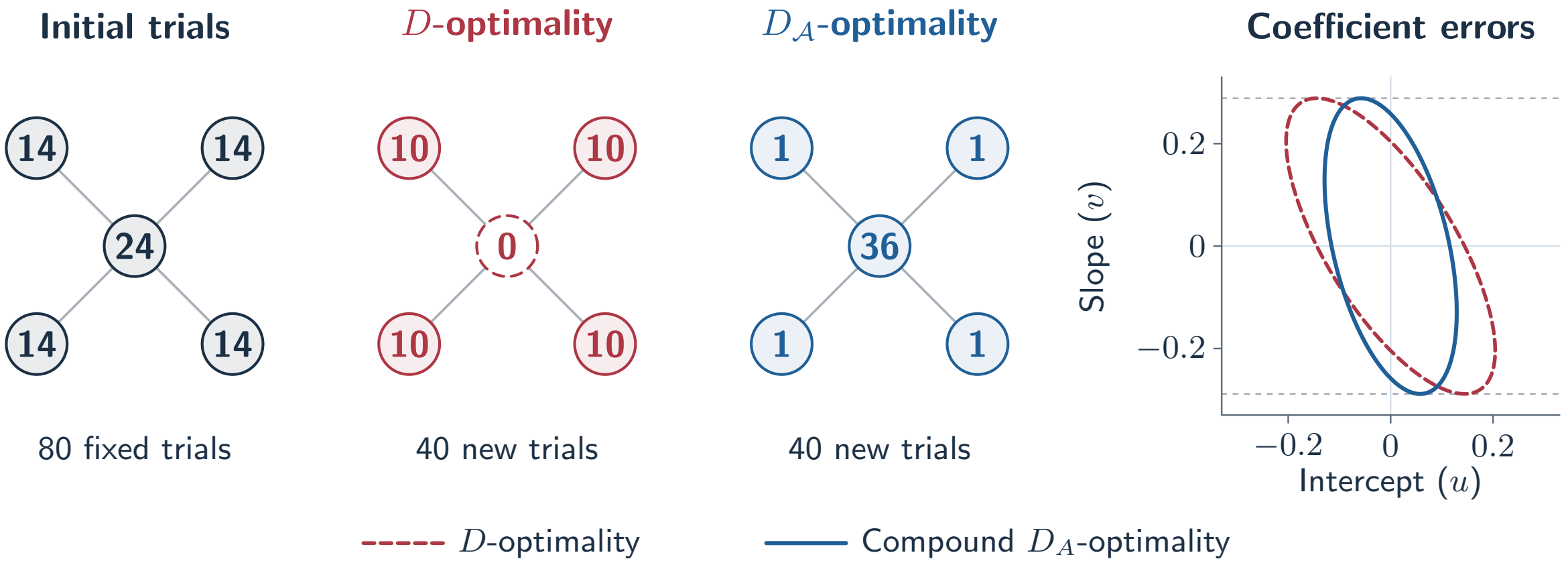

Although the class of $D_\Ac$-criteria is broad, it excludes, for example, the reciprocal of the smallest eigenvalue, that is, the usual loss for $E$-optimality. Indeed, for $m>1$ this loss is not differentiable at $\I_m$, whereas every $D_\Ac$-criterion is smooth there. \paperref{Figure}{fig:criteria_map} illustrates how the compound $D_A$-criteria are related to several other familiar classes of criteria.

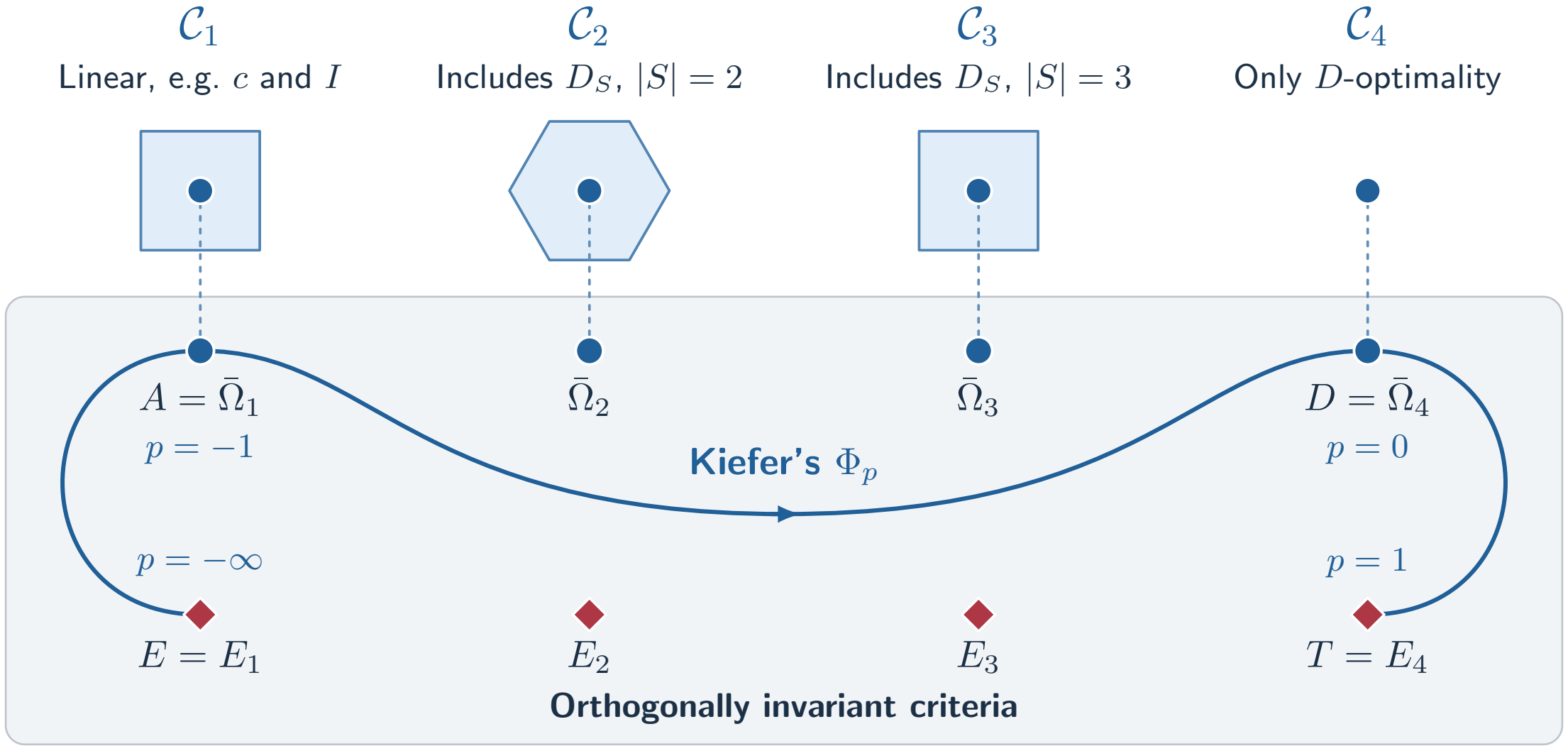
\begin{figure}[htbp]
\centering
\definecolor{mapInk}{HTML}{1C3045}
\definecolor{mapBlue}{HTML}{205F97}
\definecolor{mapRim}{HTML}{5184B3}
\definecolor{mapShade}{HTML}{E1EEF9}
\definecolor{mapGrey}{HTML}{F1F4F7}
\definecolor{mapRed}{HTML}{AD3744}

\resizebox{.88\linewidth}{!}{%
\begin{tikzpicture}[
    x=1cm,y=1cm,
    line cap=round,line join=round,
    text=mapInk,font=\sffamily,inner sep=1pt,
    degree/.style={text=mapBlue,font=\large},
    degree shape/.style={
        draw=mapRim,fill=mapShade,line width=.70pt},
    example/.style={font=\small\sffamily},
    power/.style={text=mapBlue,font=\small}
]

% Degree classes
\foreach \mx/\ms in {1.8/1,5.4/2,9/3,12.6/4}{
    \node[degree] at (\mx,6.64) {$\mathcal C_{\ms}$};
}

% Squares for degrees 1 and 3
\foreach \mx in {1.8,9}{
    \begin{scope}[shift={(\mx,5.12)}]
        \path[degree shape]
            (-.55,-.55) rectangle (.55,.55);
    \end{scope}
}

% Hexagon for degree 2
\begin{scope}[shift={(5.4,5.12)}]
    \path[degree shape]
        (0:.74) -- (60:.74) -- (120:.74)
        -- (180:.74) -- (240:.74) -- (300:.74) -- cycle;
\end{scope}

% Examples of criteria
\node[example] at (1.8,6.15)
    {Linear, e.g.\ $c$ and $I$};
\node[example] at (5.4,6.15)
    {Includes $D_S$, $|S|=2$};
\node[example] at (9,6.15)
    {Includes $D_S$, $|S|=3$};
\node[example] at (12.6,6.15)
    {Only $D$-optimality};

% Convex set of orthogonally invariant criteria
\filldraw[
    fill=mapGrey,draw=mapInk!28,
    line width=.5pt,rounded corners=5pt
] (0,0) rectangle (14.4,4.14);

% Correspondence between identical normalized criteria
\foreach \mx in {1.8,5.4,9,12.6}{
    \draw[
        mapBlue!70,line width=.7pt,
        dash pattern=on 1.15pt off 2.2pt
    ] (\mx,5.12)--(\mx,3.64);
    \filldraw[fill=mapBlue,draw=white,line width=.7pt]
        (\mx,5.12) circle[radius=3.45pt];
}

% Kiefer's family of orderings
\draw[mapBlue,line width=1.12pt]
    (1.8,1.20)
    .. controls (.10,1.20) and (.10,3.64) .. (1.8,3.64)
    .. controls (3.38,3.64) and (3.73,2.13) .. (7.2,2.13)
    .. controls (10.67,2.13) and (11.02,3.64) .. (12.6,3.64)
    .. controls (14.30,3.64) and (14.30,1.20) .. (12.6,1.20);

\draw[mapBlue,line width=1.12pt,-latex]
    (7.08,2.13)--(7.36,2.13);

\node[font=\sffamily\bfseries,text=mapBlue]
    at (7.2,2.57) {Kiefer's $\Phi_p$};

% Characteristic criteria and E_k-criteria
\foreach \mx/\ma/\me in {
    1.8/{A=\bar\Omega_1}/{E=E_1},
    5.4/{\bar\Omega_2}/{E_2},
    9/{\bar\Omega_3}/{E_3},
    12.6/{D=\bar\Omega_4}/{T=E_4}
}{
    \filldraw[fill=mapBlue,draw=white,line width=.7pt]
        (\mx,3.64) circle[radius=3.60pt];

    \path[fill=mapRed,draw=white,line width=.65pt]
        (\mx,1.20)
        ++(0,.154)
        --++(.154,-.154)
        --++(-.154,-.154)
        --++(-.154,.154)
        --cycle;

    \node[font=\normalsize] at (\mx,3.21) {$\ma$};
    \node[font=\normalsize] at (\mx,.81) {$\me$};
}

% Special values of p
\node[power] at (1.8,2.73)   {$p=-1$};
\node[power] at (12.6,2.73)  {$p=0$};
\node[power] at (1.8,1.68)   {$p=-\infty$};
\node[power] at (12.6,1.68)  {$p=1$};

\node[font=\sffamily\bfseries\small]
    at (7.2,.33) {Orthogonally invariant criteria};

\end{tikzpicture}%
}
\caption[Optimality criteria for $m=4$]{Schematic map of criteria for $m=4$, normalized to satisfy $\Psi(\mathbf I_4)=1$. The convex class $\mathcal C_s$ of compound $D_A$-criteria of degree $s$ meets the grey convex set of orthogonally invariant losses only at $\bar\Omega_s=\Omega_s/\binom{4}{s}$. Dotted guides match identical losses in the two views. The curve traces Kiefer's $\Phi_p$-orderings \cite{pukelsheim}, with the inverse determinant representing $p=0$. The diamonds denote the $E_k$-criteria \cite{Harman2004}, represented by the reciprocals of the means of the $k$ smallest eigenvalues. Here $T=E_4$ denotes trace optimality (Section~9.1 of \cite{pukelsheim}), which is distinct from $T$-optimality for model discrimination.}
\label{fig:criteria_map}
\end{figure}

For $s=m$, every compound $D_A$-criterion is a positive multiple of the standard $D$-criterion, since $\Psi_{\A_k}(\M)=\det(\A_k)^2/\det(\M)$. We assume $s<m$ below to simplify the notation involving complementary matrices. The results on convexity, constancy and gradients, as well as the equivalence theorem, efficiency bound, optimal design polytope, support bound and quadratic growth condition, remain valid for $s=m$. We indicate separately how the exchange formula, sensitivities and convergence results specialize to standard $D$-optimality.

The compound $D_A$-optimality problem can now be stated as
\begin{equation}\label{eq:DA_problem}
    \text{Find } \w^* \in \operatorname*{argmin}_{\w\in\Wbb} \Psi_\Ac(\M_{\B,\F}(\w)),
\end{equation}
and is fully determined by the triple $(\Ac,\B,\F)$.
\bigskip

The main purpose of this paper is to demonstrate that the class of compound $D_A$-criteria is sufficiently broad to accommodate a wide variety of statistical objectives, yet sufficiently structured to admit a unified theoretical and computational treatment. In particular, several mathematical properties shared by these criteria are of independent theoretical interest and also enable us to construct a simple algorithm for computing
highly efficient designs even for very large candidate sets.

The explicit formula for optimal weight transfers naturally lends itself to the vertex-exchange method (VEM), also known as the pairwise Frank--Wolfe method \cite{LacosteJulienJaggi2015}. To the best of our knowledge, no previous closed-form exchange formula covers the entire class of compound $D_A$-criteria with prior information.

\begin{samepage}\textbf{Notation.} For any positive integer $J$, write $[J]:=\{1,\ldots,J\}$. Vectors and matrices are generally denoted by bold lowercase and uppercase letters, respectively. The symbols $\0$ and $\I_m$ denote a zero vector or matrix of appropriate dimensions and the $m\times m$ identity matrix. We write $\X^T$, $\Rn(\X)$ and $\rank(\X)$ for the transpose, column space and rank of $\X$. Square brackets enclosing matrices with the same number of rows denote horizontal concatenation. We use the inner product $\langle\X,\Y\rangle:=\tr(\X^T\Y)$ and the associated Frobenius norm $\|\X\|$, which reduces to the Euclidean norm for vectors. We write $\Sc^m$ for the space of real symmetric $m\times m$ matrices and $\Sc^m_+$ and $\Sc^m_{++}$ for its subsets of positive semidefinite and positive definite matrices, respectively. The Loewner ordering $\X\preceq\Y$ means that $\Y-\X\in\Sc^m_+$.\par\end{samepage}

The remainder of the paper is organized as follows. \paperref{Section}{sec:criteria} establishes the common properties of the criteria and derives the exchange formula. \paperref{Section}{ssec:nsDAopt} characterizes optimal designs and gives an efficiency bound. In \paperref{Section}{sec:VEM}, we develop BEX, prove its convergence and show how to handle singular prior information. \paperref{Section}{sec:numerical} illustrates the computational implications of batching in an R implementation. \paperref{Section}{sec:X} concludes the paper.

%%%%%%%%%%%%%%%%%%%%%%%%%%%%%%%%%%%%%%%%%%%%%%%%%
\section{Properties of compound \texorpdfstring{$D_A$}{D-A}-criteria}\label{sec:criteria}

In this section, we establish several analytic and algebraic properties shared by all compound $D_A$-criteria $\Psi_\Ac:\Sc^m_{++}\to(0,\infty)$. We first study their convexity and differentiability, which provides the basis for the characterization of optimal designs and the assessment of design efficiency in \paperref{Section}{ssec:nsDAopt}. We then examine their restrictions to line segments in $\Sc^m_{++}$ and show how the rank of the direction matrix determines bounds on the degrees of the polynomials in the resulting rational functions. These bounds are particularly useful for the computation of optimal pairwise weight exchanges in \paperref{Section}{sec:VEM}.

We use the loss function $\Psi_\Ac$ to compute optimal designs and the corresponding positively homogeneous function $\Phi_\Ac=\Psi_\Ac^{-1/s}$ to assess their efficiency.

\begin{proposition}\label{lem:CoDA_properties}
For any $p>0$, the function $\Psi_\Ac^p$ is Loewner antitonic and logarithmically convex, hence also convex. For any $p<0$, the function $\Psi_\Ac^p$ is Loewner isotonic and logarithmically concave. In the latter case, $\Psi_\Ac^p$ is concave if and only if $p \in [-\frac{1}{s}, 0)$. In particular, $\Phi_\Ac$ is Loewner isotonic and concave.
\end{proposition}

An immediate consequence of logarithmic convexity is that $\Psi_\Ac$ cannot be a nonconstant affine function on any nontrivial convex subset of $\Sc^m_{++}$; it can, however, be constant:

\begin{lemma}\label{lem:constant_segments}
For any $\M\in\Sc^m_{++}$, define the affine set
\begin{equation*}
    \Lc_\M:=\{\M'\in\Sc^m: \M'\M^{-1}\A_{\circ}=\A_{\circ}\}.
\end{equation*}
The affine set $\Lc_\M$ has dimension $(m-r)(m-r+1)/2$. Its intersection with $\Sc^m_{++}$ is the largest convex subset of $\Sc^m_{++}$ containing $\M$ on which $\Psi_\Ac$ is constant.
\end{lemma}

For $\M,\M'\in\Sc^m_{++}$, we can write $\M\sim_{\A_\circ}\M'$ iff $\M'\in\Lc_\M$. Since $\M'\in\Lc_\M \Leftrightarrow (\M')^{-1}\A_\circ=\M^{-1}\A_\circ$, this is an equivalence relation with classes $\Lc_\M\cap\Sc^m_{++}$. 

\begin{corollary}\label{cor:strict_convexity}
If $r=m$, then $\Psi_\Ac$ is strictly convex on $\Sc^m_{++}$. Otherwise, $\Psi_\Ac$ is not strictly convex on any nonempty open convex subset of $\Sc^m_{++}$.
\end{corollary}

The compound $D_A$-criterion $\Psi_\Ac$ is clearly smooth on $\Sc^m_{++}$. The following lemma gives an explicit formula for the gradient and shows that it has rank $r$ everywhere and is constant on each equivalence class.

\begin{lemma}\label{lem:CoDA_gradient1}
For every $\M\in\Sc^m_{++}$, we have
\begin{equation}\label{eq:gradbasic}
    \nabla\Psi_\Ac(\M) = -\sum_{k=1}^K\Psi_{\A_k}(\M)\,\T_{\A_k}(\M),
\end{equation}
where
\begin{equation*}
    \T_\A(\M) := \M^{-1}\A(\A^T\M^{-1}\A)^{-1}\A^T\M^{-1} = -\nabla\log\Psi_\A(\M).
\end{equation*}
The gradient is constant on $\Lc_\M\cap\Sc^m_{++}$, has rank $r$, and satisfies $\0\preceq-\nabla\Psi_\Ac(\M) \preceq \Psi_\Ac(\M)\M^{-1}$.
\end{lemma}

We call an $m\times s$ matrix $\A$ of rank $s$ and an $m\times(m-s)$ matrix $\Cb$ of rank $m-s$ complementary if their column spaces are orthogonal complements. We write $\Cb\in\A^\perp$ or, equivalently, $\A\in\Cb^\perp$. As we will see, complementary matrices give useful alternative expressions for both the gradient and the criterion itself.

For $\A\in\R^{m\times s}$ of rank $s$ and $1\leq s<m$, define the matrix-valued function $\Sb_\A$ on $\Sc^m_{++}$ by
\begin{equation*}
    \Sb_\A(\M):=\Cb(\Cb^T\M\Cb)^{-1}\Cb^T,
\end{equation*}
where $\Cb\in\A^\perp$. This definition is independent of the choice of $\Cb$, since any other complementary matrix has the form $\Cb\Rb$ for some nonsingular matrix $\Rb$, and this change of basis leaves $\Sb_\A(\M)$ unchanged. In particular, $\Sb_\A$ depends on $\A$ only through $\Rn(\A)$. When the columns of $\Cb$ are orthonormal, $\Cb^T\M\Cb$ is the ``compression'' of $\M$ to $\Rn(\Cb)$ in this basis. For each $k\in[K]$, we fix a complementary matrix $\Cb_k\in\A_k^\perp$.

We first relate $\Sb_\A(\M)$ to the negative logarithmic gradient $\T_\A(\M)$ of $\Psi_\A$.

\begin{lemma}\label{lem:matdiff}
For every $\M\in\Sc^m_{++}$ and every $m\times s$ matrix $\A$ of rank $s$, $1\leq s<m$, we have
\begin{equation}\label{eq:TSidentity}
    \Sb_\A(\M)+\T_\A(\M) = \M^{-1}.
\end{equation}
\end{lemma}

Substitution into \eqref{eq:gradbasic} gives a useful alternative gradient formula
\begin{equation}\label{eq:gradalter}
    \nabla\Psi_\Ac(\M) = \sum_{k=1}^K\Psi_{\A_k}(\M) \left(\Sb_{\A_k}(\M)-\M^{-1}\right).
\end{equation}

Our second use of complementary matrices is to express $\Psi_\A(\M)$ as a ratio of determinants without inverting $\M$:

\begin{lemma}\label{lem:DA_complement}
For every $\M\in\Sc^m_{++}$ and every pair of complementary matrices $\A$ and $\Cb$, we have
\begin{equation}\label{eq:DA_complement}
    \Psi_\A(\M) = \frac{\det(\A^T\A)}{\det(\Cb^T\Cb)}\frac{\det(\Cb^T\M\Cb)}{\det(\M)}.
\end{equation}
\end{lemma}

A familiar special case is $D_S$-optimality. Suppose that the first $s$ parameters are of interest, so that $\A$ consists of the first $s$ columns of $\I_m$ and we may take the remaining columns for $\Cb$. Partitioning $\M$ accordingly gives
\[
  \M=\begin{pmatrix}\M_{11}&\M_{12}\\ \M_{12}^T&\M_{22}\end{pmatrix},
  \qquad
  \Psi_\A(\M)=\frac{\det(\M_{22})}{\det(\M)}
  =\frac{1}{\det(\M_{11}-\M_{12}\M_{22}^{-1}\M_{12}^T)}.
\]
Thus minimizing the criterion of $D_S$-optimality amounts to maximizing the determinant of the Schur complement of $\M_{22}$, as in equation~(10.7) of \cite{AtkinsonEA07}. For general compound $D_A$-optimality, the key feature of \eqref{eq:DA_complement} is that the denominator $\det(\M)$ is common to all $K$ components. We now exploit this fact to study the criterion along line segments.
\bigskip

Iterative algorithms for computing optimal designs often improve the current design along line segments in $\Wbb$. By the affine dependence of $\M(\w)$ on $\w$, these line segments correspond to line segments in $\Sc^m_{++}$. Given the current information matrix $\M\in\Sc^m_{++}$ and a direction $\Delta\in\Sc^m$, we seek an optimal step length by solving
\begin{equation}\label{eq:gen1D}
    \text{Find } \alpha^*\in \operatorname*{argmin}_{\alpha\in[\ell,u]} \Psi_\Ac(\M+\alpha\Delta).
\end{equation}
The interval $[\ell,u]$, where $\ell\leq0\leq u$ and $\ell<u$, is chosen by the algorithm so that $\M_\alpha:=\M+\alpha\Delta\in\Sc^m_{++}$ for every $\alpha\in[\ell,u]$. In the following analysis, we regard $\M$, $\Delta$, $\ell$ and $u$ as fixed and suppress the dependence of some quantities on these objects in the notation.

To solve \eqref{eq:gen1D} efficiently, we study its univariate objective function
$\psi_\Ac:[\ell,u]\to(0,\infty)$, defined by
\begin{equation*}
    \psi_\Ac(\alpha) := \Psi_\Ac(\M_\alpha) = \sum_{k=1}^K\det(\A_k^T\M_\alpha^{-1}\A_k).
\end{equation*}
Like $\Psi_\Ac$, the function $\psi_\Ac$ is continuously differentiable and logarithmically convex. For $k\in[K]$, \eqref{eq:DA_complement} and Sylvester's determinant identity (a consequence of Theorem~1.3.22 of \cite{HornJohnson2013}) give
\begin{equation}\label{eq:linecut_det}
    \Psi_{\A_k}(\M_\alpha) = \Psi_{\A_k}(\M)\frac{\det(\Cb_k^T\M_\alpha\Cb_k)}{\det(\Cb_k^T\M\Cb_k)} \frac{\det(\M)}{\det(\M_\alpha)}
    = \Psi_{\A_k}(\M)\frac{\det(\I_m+\alpha\Sb_{\A_k}(\M)\Delta)}{\det(\I_m+\alpha\M^{-1}\Delta)}.
\end{equation}
To bound the degrees of the numerator and denominator in \eqref{eq:linecut_det}, we use the expansion in principal minors (see equation~(1.2.13) of \cite{HornJohnson2013} for the corresponding characteristic polynomial). For any $\X\in\R^{m\times m}$, we have
\begin{equation*}
    \det(\I_m+\alpha\X)
    = 1+\sum_{h=1}^m \alpha^h
          \sum_{\substack{I\subseteq[m], |I|=h}}\det([\X]_I).
\end{equation*}
Indeed, by multilinearity, choosing the columns indexed by $I$ from $\alpha\X$ and expanding along the remaining columns of $\I_m$ gives $\alpha^{|I|}\det([\X]_I)$ for each nonempty $I$. For $\X=\M^{-1}$, the coefficient of $\alpha^h$ is precisely the characteristic criterion $\Omega_h(\M)$ in \eqref{eq:intro_characteristic}.

All minors of order greater than $\rank(\X)$ vanish. Hence the denominator in \eqref{eq:linecut_det} has degree at most $\rank(\Delta)$ and, since $\Sb_{\A_k}(\M)$ has rank $m-s$, the numerator has degree at most $\min\{m-s,\rank(\Delta)\}$. The same bounds apply to $\psi_\Ac$ because all $K$ components of the sum forming $\psi_\Ac$ have the same denominator.

By \paperref{Lemma}{lem:constant_segments}, $\psi_\Ac$ is constant on $[\ell,u]$ if and only if $\Delta\M^{-1}\A_{\circ}=\0$. Otherwise, $\psi_\Ac$ is strictly convex. Indeed, any affine restriction to a nontrivial subinterval would be constant by logarithmic convexity, and rationality would then imply constancy on the entire interval. Consequently, \eqref{eq:gen1D} has a unique solution unless $\psi_\Ac$ is constant, in which case every $\alpha\in[\ell,u]$ is optimal.

For a pairwise exchange, $\Delta=\f_i\f_i^T-\f_j\f_j^T$ has rank at most two. Thus both polynomials have degree at most two, irrespective of $m$, $s$ and $K$. For $\M\in\Sc^m_{++}$, $i,j\in[N]$ and $k\in[K]$, let
\begin{equation}\label{eq:vsandps}
    p_k:=\frac{\Psi_{\A_k}(\M)}{\Psi_\Ac(\M)}, \:\:
    v_{ij}:=\f_i^T\M^{-1}\f_j, \:\:
    v_{ij}^{(k)}:=\f_i^T\Sb_{\A_k}(\M)\f_j.
\end{equation}
Here $p_k>0$ and $\sum_k p_k=1$. We suppress the dependence on $\M$ in the notation below.

\begin{samepage}
\begin{theorem}\label{thm:quadrat}
Let $\M\in\Sc^m_{++}$ and $i,j\in[N]$. Define
\begin{align*}
    \tau&:=v_{ii}-v_{jj}, \:\:
    \tilde{\tau}:=\sum_{k=1}^K p_k \bigl(v_{ii}^{(k)}-v_{jj}^{(k)}\bigr),\\
    \delta&:=v_{ij}^2-v_{ii}v_{jj}, \:\:
    \tilde{\delta}:=\sum_{k=1}^K p_k \bigl((v_{ij}^{(k)})^2-v_{ii}^{(k)}v_{jj}^{(k)}\bigr).
\end{align*}
For every $\alpha\in\R$ such that $\M_\alpha:=\M+\alpha(\f_i\f_i^T-\f_j\f_j^T)\in\Sc^m_{++}$, we have
\begin{equation}\label{eq:Malphar3}
    \Psi_\Ac(\M_\alpha)
    =\Psi_\Ac(\M)
    \frac{1+\tilde{\tau}\alpha+\tilde{\delta}\alpha^2}
         {1+\tau\alpha+\delta\alpha^2},
\end{equation}
where both the numerator and denominator are strictly positive. Moreover, $\delta\leq\tilde{\delta} \leq 0$.
\end{theorem}
\end{samepage}

The key computational consequence of \paperref{Theorem}{thm:quadrat} is that the rational function in \eqref{eq:Malphar3} can be minimized over $[\ell,u]$ in closed form. Indeed, its derivative is nondecreasing by convexity, and the cubic terms in the numerator of the derivative cancel, leaving a polynomial of degree at most two. The following elementary lemma gives an explicit minimizer.

\begin{lemma}\label{lem:optrat}
Let $\ell\leq0\leq u$ with $\ell<u$, and let $p_t(x):=a_tx^2+b_tx+1$, $t=1,2$. Suppose that $p_2$ is positive on $[\ell,u]$ and that $r:=p_1/p_2$ is convex on this interval. Define $C:=b_1-b_2$. If
\begin{equation}\label{eq:nullcond}
    C=0 \:\:\text{or}\:\: (C>0\text{ and }\ell=0) \:\: \text{or}\:\: (C<0\text{ and }u=0),
\end{equation}
then $x^*=0$ is a minimizer of $r$ on $[\ell,u]$. Otherwise, define $A:=a_1b_2-a_2b_1$, $B:=2(a_1-a_2)$ and $q(x):=Ax^2+Bx+C$. Then a minimizer of $r$ on $[\ell,u]$ is given by $x^*=\ell$ if $q(\ell)\geq0$, $x^*=u$ if $q(u)\leq0$ and
\begin{equation}\label{eq:optstep}
    x^*=\displaystyle\frac{-2C}{B+\sqrt{B^2-4AC}} \: \text{ if } \: q(\ell)<0<q(u).
\end{equation}
In the last case, the minimizer is unique, $B^2-4AC>0$ and $B+\sqrt{B^2-4AC}>0$.
\end{lemma}

To apply \paperref{Lemma}{lem:optrat} to \eqref{eq:Malphar3}, take $a_1:=\tilde{\delta}$, $b_1:=\tilde{\tau}$, $a_2:=\delta$ and $b_2:=\tau$, giving $A=\tilde{\delta}\tau-\delta\tilde{\tau}$, $B=2(\tilde{\delta}-\delta)$, $C=\tilde{\tau}-\tau$. An optimal step of zero, corresponding to leaving the design weights unchanged, can therefore be detected by checking \eqref{eq:nullcond} before computing $\delta$ and $\tilde{\delta}$. Moreover, \paperref{Theorem}{thm:quadrat} implies that $B\geq0$, so the root formula in \eqref{eq:optstep} avoids subtractive cancellation in the denominator and remains valid even when $A=0$.

For standard $D$-optimality, the determinant ratio $\det(\M_\alpha)/\det(\M)$ is $1+\tau\alpha+\delta\alpha^2$, so the numerator in \eqref{eq:Malphar3} reduces to one. The familiar exchange formula (see, for instance, Appendix~A.1 of \cite{HarmanFilovaRichtarik2020}) therefore applies unchanged in the presence of prior information. For standard $A$-optimality, our procedure is mathematically equivalent to that in Appendix~A.2 of \cite{HarmanFilovaRichtarik2020}. 

%%%%%%%%%%%%%%%%%%%%%%%%%%%%%%%%%%%%%%%%
\section{Compound \texorpdfstring{$D_A$}{D-A}-optimal designs}\label{ssec:nsDAopt}

The matrices $\Hb_i:=\M(\e_i)=\B+\f_i\f_i^T$, $i \in [N]$, are the elementary information matrices in the sense that $\M(\w)=\sum_{i=1}^N w_i\Hb_i$ for any $\w \in \Wbb$. Therefore, the set of attainable information matrices is the compact polytope
\begin{equation*}
    \mathcal M:=\{\M(\w):\w\in\Wbb\}=\Conv\{\Hb_i:i\in[N]\}\subseteq\Sc^m_{++}.
\end{equation*}
Thus, by continuity of $\Psi_\Ac$, problem \eqref{eq:DA_problem} has at least one solution; let $\w^*$ be any such solution. Since $\Psi_\Ac$ is homogeneous of degree $-s$, we define the efficiency of a design $\w\in\Wbb$ by
\begin{equation*}
    \mathrm{eff}(\w):=\left(\frac{\Psi_\Ac(\M(\w^*))}{\Psi_\Ac(\M(\w))}\right)^{1/s}\in(0,1].
\end{equation*}

How can we tell whether $\w$ can be improved? Consider reallocating a proportion $t$ of the trials to $x_i$, leaving the remaining proportion $1-t$ distributed according to $\w$. This amounts to moving in $\Wbb$ along the line segment from $\w$ to $\e_i$. We define the compound sensitivity at $x_i$ by
\begin{equation}\label{eq:sens_def}
    d_i(\w):=s-\frac{1}{\Psi_\Ac(\M(\w))}
    \left.\frac{\mathrm d}{\mathrm dt}
    \Psi_\Ac\bigl(\M((1-t)\w+t\e_i)\bigr)\right|_{t=0+},
    \qquad i\in[N].
\end{equation}
Thus, $d_i(\w)-s$ is the initial relative rate of decrease of the criterion when moving from $\w$ to $\e_i$. In particular, if $d_i(\w)>s$, moving a sufficiently small distance towards $\e_i$ improves the design. Replacing $\Psi_\Ac$ in \eqref{eq:sens_def} by its $k$th component $\Psi_{\A_k}$ gives the corresponding partial sensitivity $d_i^{(k)}(\w)$.

We identify the sensitivity function $x_i\mapsto d_i(\w)$ with the vector $\db(\w):=(d_1(\w),\ldots,d_N(\w))^T$. This function plays a central role in what follows. We use it to assess efficiency, to characterize all optimal designs and, in \paperref{Section}{sec:VEM}, to select pairs of points for weight exchanges and to prove convergence of the algorithm.

For brevity, we fix $\w \in \Wbb$ and write $\M:=\M(\w)$, $d_i:=d_i(\w)$ and $d_i^{(k)}:=d_i^{(k)}(\w)$. Recall from \eqref{eq:vsandps} that $p_k$ is the proportion of the current loss attributable to the $k$th parameter system.

\begin{lemma}\label{lem:sensitivities}
The compound sensitivity at each candidate point is a weighted mean of the partial sensitivities:
\begin{equation}\label{eq:varfun}
    d_i=-\langle\nabla\log\Psi_\Ac(\M),\Hb_i\rangle
       =\sum_{k=1}^K p_k d_i^{(k)},\text{ where } d_i^{(k)}=\langle\T_{\A_k}(\M),\Hb_i\rangle.
\end{equation}
All partial and compound sensitivities are positive. Their weighted means over the design points satisfy
\begin{equation}\label{eq:sens_balance}
    \sum_{i=1}^N w_i d_i^{(k)}=s \text{ for all } k\in[K],\text{ and } \sum_{i=1}^N w_i d_i=s.
\end{equation}
In particular,
\begin{equation}\label{eq:sens_separation}
    \min_{j\in S(\w)}d_j\leq s\leq\max_{i\in[N]}d_i.
\end{equation}
For computation, the quantities in \eqref{eq:vsandps} give
\begin{equation}\label{eq:di}
    d_i=s+\rho_i-\sum_{j=1}^N w_j\rho_j, \text{ where } \rho_i:=\rho_i(\w):=v_{ii}-\sum_{k=1}^K p_k v_{ii}^{(k)}.
\end{equation}
Consequently, $d_i-d_j=\rho_i-\rho_j$ for all $i,j\in[N]$.
\end{lemma}

For a transfer of weight from $x_j$ to $x_i$, the coefficient $C$ in \paperref{Lemma}{lem:optrat} is $\tilde{\tau}-\tau=\rho_j-\rho_i=d_j-d_i$. Thus, if $w_j>0$, a strictly improving transfer exists if and only if $d_i>d_j$, which we can check by comparing $\rho_i$ and $\rho_j$.

The maximum sensitivity allows us to assess the efficiency of $\w$ without knowing an optimal design:
\begin{theorem}\label{thm:effbnd}
The efficiency of any design $\w\in\Wbb$ is bounded from below by the ratio of the weighted mean sensitivity to the maximum sensitivity,
\begin{equation}\label{eq:effbnd}
    \mathrm{eff}(\w)\geq
    \frac{\sum_{i=1}^N w_i d_i}{\max_{i\in[N]}d_i}
    =\frac{s}{\max_{i\in[N]}d_i}.
\end{equation}
If $\w$ is $D_\Ac$-optimal, then the lower bound equals one.
\end{theorem}

Since $\mathrm{eff}(\w)\leq1$, \paperref{Theorem}{thm:effbnd} immediately yields the following characterization of optimality, known as the equivalence theorem:
\begin{corollary}\label{eq:equivalence}
    $\w$ is $D_\Ac$-optimal if and only if $\max_{i\in[N]}d_i=s$, which holds if and only if $d_i\leq s$ for all $i\in[N]$. If $\w$ is optimal, then $d_i=s$ whenever $w_i>0$.
\end{corollary}

For the geometric mean of the component losses with fixed weights $q_k>0$ summing to one, the same test applies with $\sum_k q_k d_i^{(k)}$ in place of $d_i$. Indeed, its logarithm $\sum_k q_k\log\Psi_{\A_k}$ is convex by \paperref{Proposition}{lem:CoDA_properties} and has derivative $s-\sum_k q_k d_i^{(k)}$ towards $\e_i$. By \eqref{eq:varfun}, every $D_\Ac$-optimal design $\w^*$ thus minimizes the geometric mean with weights $q_k=p_k(\w^*)$. In \paperref{Examples}{ex:calibration} and~\ref{ex:factor-profiles}, symmetry gives $p_k(\w^*)=1/K$.

\begin{calibrationcontinued}
Let us see how the sensitivities lead from the ordinary $D$-optimal augmentation to the one tailored to the four calibration lines. For an augmentation design $\w$, the total trial counts are $n_0(\w)=24+40w_0$ and $n_k(\w)=14+40w_k$ for $k\in\{1,2,3,4\}$. The loss for line $k$ is proportional to $1/(n_0(\w)n_k(\w))$. Since the counts are affine in $\w$, differentiation in \eqref{eq:sens_def} gives
\begin{equation*}
    d_i^{(k)}(\w)=\frac{n_0(\e_i)}{n_0(\w)}
                 +\frac{n_k(\e_i)}{n_k(\w)}.
\end{equation*}
The ordinary $D$-optimal augmentation assigns equal weights to the four standards and none to the blank. With $24$ observations at each point, $p_k=1/4$ for every $k$, and the compound sensitivities are
\begin{equation*}
    d_0=\frac{13}{4},\qquad d_1=d_2=d_3=d_4=2.
\end{equation*}
Thus $d_i=s$ at every support point, yet $d_0>s$. The lower bound in \eqref{eq:effbnd} is $8/13$, whereas the actual efficiency, calculated from the two allocations in \paperref{Figure}{fig:calibration-augmentation}, is $4/5$. Moving towards the blank gives $n_0=24+40t$ and $n_k=24-10t$ for each standard. The four lines continue to contribute equally to the loss, so
\begin{equation*}
    d_0-d_j=\frac{40}{n_0}-\frac{10}{n_j},\qquad j\in \{1,2,3,4\}.
\end{equation*}
All five sensitivities coincide when $n_0=4n_j$, that is, at $t=9/10$. By \eqref{eq:sens_balance} their common value is $2$, so the efficiency bound is now one. We thus recover the optimal allocation of $36$ additional trials to the blank and one to each standard.

At the blank all four partial sensitivities equal $2$. At each standard they are $4$ for its own line and $4/3$ for each of the other three lines. Their mean is again $2$. Thus the design is optimal for the compound criterion even though it is optimal for none of its components. For the geometric mean, the sensitivity at standard $j$ is $4q_j+(4/3)(1-q_j)$, which exceeds $2$ if $q_j>1/4$. Thus any departure from equal weights changes the optimal approximate augmentation.
\end{calibrationcontinued}

Special cases of the equivalence theorem date back to the work of Kiefer. For $D_S$-optimality without prior information, see, for example, Theorem~1.1 and the historical references in \cite{LimStudden1988}. The characterization also follows by applying the general equivalence theorem for information functions (Theorem~7.15 of \cite{pukelsheim}) to $\Phi_\Ac$.

For standard $D$-optimality, $s=m$ and $-\nabla\log\Psi_\Ac(\M)=\M^{-1}$, so $d_i=\tr(\M^{-1}\B)+v_{ii}$ and we can take $\rho_i=v_{ii}$ in \eqref{eq:di}. Hence the optimality threshold for the variance function $v_{ii}$ is $m-\tr(\M^{-1}\B)$. For $\Hb_i=\B+\f_i\f_i^T$, the equivalence theorem follows from Theorem~1 of \cite{HarmanTrnovska09} and the efficiency bound from Theorem~1 of \cite{SomogyiRosaHarman2026}.

Thus, the maximum sensitivity suffices to verify optimality. Surprisingly, the full sensitivity function identifies the equivalence class of $\M(\w)$ under the relation $\sim_{\A_\circ}$ of \paperref{Section}{sec:criteria}, which holds even for a suboptimal design:
\begin{lemma}\label{lem:sens_equivalence}
For any $\w,\ub\in\Wbb$ we have $\M(\w)\sim_{\A_\circ}\M(\ub)$ if and only if $\db(\w)=\db(\ub)$.
\end{lemma}

In the setting of Section~2.3 of \cite{HFR24}, all optimal designs share the same information matrix. Under compound $D_A$-optimality, they may have different information matrices, but they share a single sensitivity function that characterizes the entire set of optimal designs.

\begin{theorem}\label{thm:optimal-polytope}
Let $\w^*$ be any $D_\Ac$-optimal design and set $\M^*:=\M(\w^*)$. The set of all $D_\Ac$-optimal designs is the polytope
\begin{equation*}
\begin{aligned}
    \Wbb^*:=\left\{\w\in\Wbb:\db(\w)=\db(\w^*)\right\}
           =\left\{\w\in\Wbb:\M(\w)(\M^*)^{-1}\A_{\circ}=\A_{\circ}\right\}.
\end{aligned}
\end{equation*}
The matrix $\M(\w)^{-1}\A_{\circ}$ is the same for all $\w\in\Wbb^*$. If $r=m$, all optimal designs have the same information matrix $\M^*$.
\end{theorem}

The second description of $\Wbb^*$ involves only linear equations in the design weights. The optimal information matrices form the intersection of $\mathcal M$ with the equivalence class of $\M^*$ in \paperref{Lemma}{lem:constant_segments}. In the right panel of \paperref{Figure}{fig:optimal-class}, this intersection is the solid red segment. All matrices on this segment yield the same sensitivity vector. For $L>1/2$, the matrices with loss $L$ lie on the parabola $M_{22}=M_{12}^2/(2-1/L)$. Recall that the loss is constant on the line segment joining any two equivalent matrices. Since a parabola contains no nontrivial line segment, no two distinct suboptimal information matrices in $\mathcal M$ are equivalent. Moreover, in this example, the mapping $\w\mapsto\M(\w)$ is one-to-one. Thus, by \paperref{Lemma}{lem:sens_equivalence}, two distinct designs have the same sensitivity vector if and only if both are optimal.

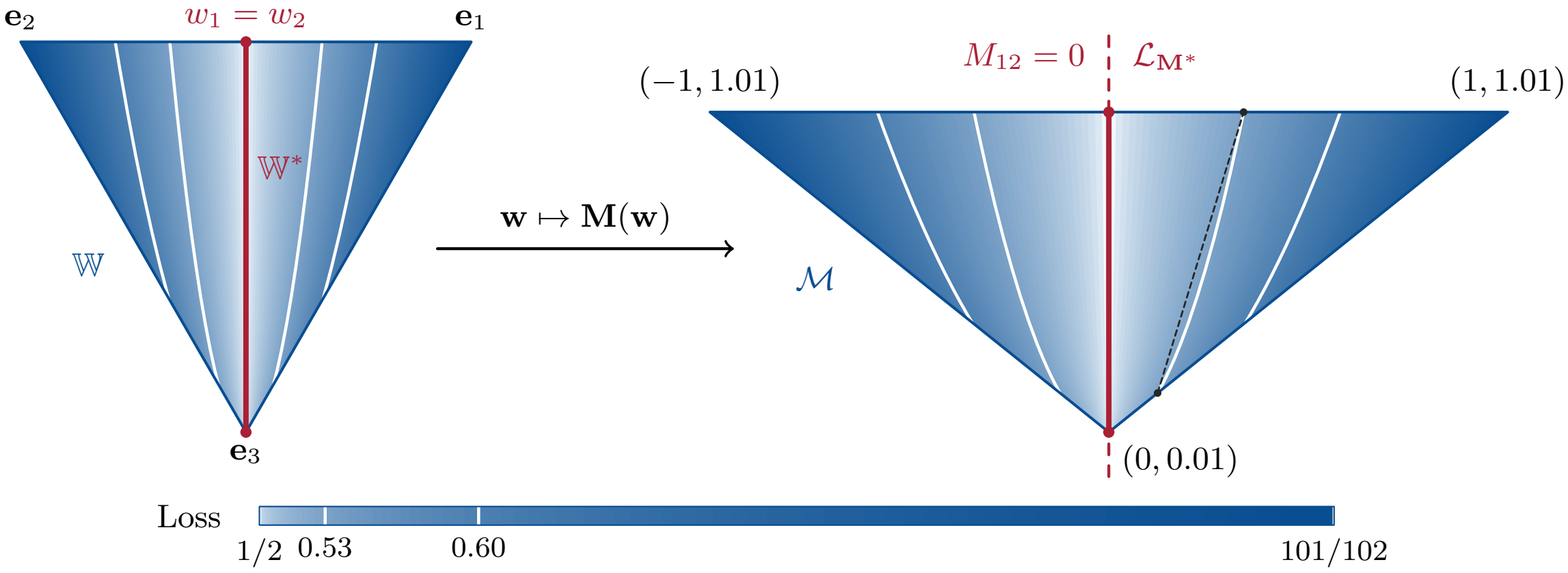
\begin{figure}[htbp]
\centering
\definecolor{lossLight}{HTML}{F2F9FE}
\definecolor{lossDark}{HTML}{084D91}
\definecolor{optRed}{HTML}{AA2035}
\begin{tikzpicture}[x=1cm,y=1cm,font=\small,line cap=round,line join=round]
% In both panels x=w_1-w_2 and y=w_1+w_2, with b=B_{22}=0.01.
% The plotted entries in the right panel are (x,b+y).
% At loss L, x=+/- z t and y=(1+b)t^2-b, with z=sqrt((1+b)(2-1/L)).
% The following cubic Bezier path represents a quadratic branch exactly.
\def\prior{0.01}
\def\branch#1{(0,-\prior) .. controls ({#1/3},-\prior)
   and ({2*#1/3},{(1-2*\prior)/3}) .. (#1,1)}
\foreach \xoff/\wdt/\hgt in {0/2.18/3.78,8.35/3.86/3.1}{
  \begin{scope}[xshift=\xoff cm,x=\wdt cm,y=\hgt cm]
    \begin{scope}
      \clip (-1,1)--(0,0)--(1,1)--cycle;
      \fill[lossLight] (-1,0) rectangle (1,1);
      \foreach \side in {-1,1}{
        \begin{scope}[xscale=\side]
          \foreach \j in {1,...,79}{
            \pgfmathsetmacro{\level}{\j/80}
            \pgfmathsetmacro{\reach}{sqrt(2*(1+\prior))*\level/sqrt(1+2*\prior+\level*\level)}
            \pgfmathsetmacro{\tone}{100*sqrt(\reach)*(.72+.28*sqrt(\reach))}
            \fill[lossDark!\tone!lossLight] \branch{\reach} -- (1,1)--(1,-1)--cycle;
          }
          \foreach \loss in {0.53,0.60}{
            \pgfmathsetmacro{\reach}{sqrt((1+\prior)*(2-1/\loss))}
            \draw[white,line width=.85pt] \branch{\reach};
          }
        \end{scope}
      }
    \end{scope}
    \draw[lossDark,line width=.75pt] (-1,1)--(0,0)--(1,1)--cycle;
    % Chord of the inner right-hand arc in the information-matrix panel.
    % Its endpoints are the intersections with y=x and y=1.
    \ifdim\xoff pt>0pt
      \pgfmathsetmacro{\coef}{2-1/0.53}
      \pgfmathsetmacro{\loX}{(\coef+sqrt(\coef*\coef+4*\prior*\coef))/2}
      \pgfmathsetmacro{\hiX}{sqrt((1+\prior)*\coef)}
      \draw[black!85,dash pattern=on 1.6pt off 1.15pt,line width=.52pt]
        (\loX,\loX)--(\hiX,1);
      \fill[black!85] (\loX,\loX) circle[radius=1.05pt]
                      (\hiX,1) circle[radius=1.05pt];
    \fi
    \draw[optRed,line width=1.5pt] (0,0)--(0,1);
    \foreach \yy in {0,1} \fill[optRed] (0,\yy) circle[radius=1.55pt];
  \end{scope}
}
\node[above] at (-2.18,3.78) {$\e_2$};
\node[above] at (2.18,3.78) {$\e_1$};
\node[below] at (0,0) {$\e_3$};
\node[text=lossDark] at (-1.526,1.625) {$\Wbb$};
\node[above,text=optRed] at (0,3.80) {$w_1=w_2$};
\node[right=-.4pt,text=optRed] at (0,2.57) {$\Wbb^*$};
\draw[->,line width=.8pt] (1.853,1.777)--(4.722,1.777)
  node[midway,above] {$\w\mapsto\M(\w)$};
\node[above] at (4.49,3.1) {$(-1,1.01)$};
\node[above] at (12.21,3.1) {$(1,1.01)$};
\node[below right] at (8.35,0) {$(0,0.01)$};
\node[text=lossDark] at (5.513,1.488) {$\mathcal M$};
\draw[optRed,dashed,line width=.8pt] (8.35,-.43)--(8.35,0) (8.35,3.1)--(8.35,3.87);
\node[right=3pt,text=optRed] at (8.35,3.64) {$\Lc_{\M^*}$};
\node[left=3pt,text=optRed] at (8.35,3.64) {$M_{12}=0$};
% Linear loss scale from 1/2 to (1+b)/(1+2b).
\begin{scope}[xshift=.13cm,yshift=-.90cm,x=10.4cm]
  \node[left=7pt] at (0,.09) {Loss};
  \fill[lossLight] (0,0) rectangle (1,.18);
  \foreach \j in {1,...,79}{
    \pgfmathsetmacro{\level}{\j/80}
    \pgfmathsetmacro{\reach}{sqrt(2*(1+\prior))*\level/sqrt(1+2*\prior+\level*\level)}
    \pgfmathsetmacro{\tone}{100*sqrt(\reach)*(.72+.28*sqrt(\reach))}
    \fill[lossDark!\tone!lossLight] ({\level*\level},0) rectangle (1,.18);
  }
  \foreach \pos/\lab in {0/{1/2},0.0612/0.53,0.204/0.60,1/{101/102}}{
    \draw[white,line width=.85pt] (\pos,0)--(\pos,.18);
    \node[below,font=\footnotesize] at (\pos,0) {$\lab$};
  }
  \draw[lossDark,line width=.4pt] (0,0) rectangle (1,.18);
\end{scope}
\end{tikzpicture}
\caption{Loss contours for $c$-optimality with $\A=\e_1$, $\B=\diag(1,0.01)$ and $\f_i=(1,t_i)^T$, where $(t_1,t_2,t_3)=(1,-1,0)$. Here $M_{11}=2$ and $(M_{12},M_{22})=(w_1-w_2,1.01-w_3)$. The loss $\Psi_\A(\M)=(2-M_{12}^2/M_{22})^{-1}$ attains its minimum
$1/2$ on the solid red segments, representing the optimal designs (left) and their information matrices (right). In each panel, the inner pair of white arcs corresponds to loss $0.53$ and the outer pair to loss $0.60$. The dashed black chord emphasizes the curvature of one of the inner arcs. The loss is strictly smaller in the interior of the chord than at its endpoints.}\label{fig:optimal-class}
\end{figure}

Even when the optimal information matrix is unique, the optimal design need not be. Following \cite{HFR24}, we can use linear programming to minimize a linear cost over $\Wbb^*$ or to find the range of each optimal weight. The support of a convex combination with positive coefficients is the union of the individual supports. Hence some vertex of $\Wbb^*$ has minimum support size among all optimal designs. If the number of vertices is manageable, we can find such a design by vertex enumeration (see Section~1 of \cite{HFR24}). Such vertices are also useful in constructing exact designs. If the weights of a vertex are integer multiples of $1/n$, it immediately yields an optimal exact design of size $n$. Otherwise, sparse vertices can serve as starting points for rounding or exact optimization.

\begin{samepage}
The following proposition gives an analogue of Theorem~4 of \cite{HFR24} and bounds the support size of vertex optimal designs.

\begin{proposition}\label{lem:optimal-support}
Let $\w^*\in\Wbb^*$, set $\M^*:=\M(\w^*)$ and define $\G:=-\nabla\log\Psi_\Ac(\M^*)$. Then $\w^*$ is a vertex of $\Wbb^*$ if and only if the matrices $\Hb_i\G$, $i\in S(\w^*)$, are linearly independent. Consequently, every vertex of $\Wbb^*$ has at most $q:=r(2m-r+1)/2$ support points. In particular, there exists a $D_\Ac$-optimal design with at most $q$ support points.
\end{proposition}
\end{samepage}

For standard $D$- and $A$-optimality, $r=m$ and $\Wbb^*=\{\w\in\Wbb:\M(\w)=\M^*\}$. At a vertex $\w$, the matrices $\Hb_i$, $i\in S(\w)$, are linearly independent, giving the bound $m(m+1)/2$. For $c$-optimality, $r=1$ and hence $q=m$. The existence of a $c$-optimal design with at most $m$ support points is classical, both without prior information (Corollary~8.3 of \cite{pukelsheim}, p.~190) and in Bayesian linear models \cite{Chaloner1984}.

How far from the polytope $\Wbb^*$ can a nearly optimal design lie? The following lemma relates the excess loss of a design to its Euclidean distance from the nearest optimal design.

\begin{lemma}[Quadratic growth]\label{lem:quadratic_growth}
Let $\Psi_\Ac^*:=\min_{\ub\in\Wbb}\Psi_\Ac(\M(\ub))$. There exists a constant $\mu>0$, depending only on $(\Ac,\B,\F)$, such that
\begin{equation}\label{eq:quadratic_growth}
    \Psi_\Ac(\M(\w))-\Psi_\Ac^*
    \geq \mu\,\operatorname{dist}(\w,\Wbb^*)^2
    \qquad \text{for every }\w\in\Wbb,
\end{equation}
where $\operatorname{dist}(\w,\Wbb^*):=\min_{\ub\in\Wbb^*}\|\w-\ub\|$.
\end{lemma}

The quadratic growth condition \eqref{eq:quadratic_growth} is weaker than strong convexity of the loss as a function of the design weights. In particular, it holds even when distinct optimal designs have different information matrices, as in \paperref{Figure}{fig:optimal-class}.

%%%%%%%%%%%%%%%%%%%%%%%%%%%%%%%%%%%%%%%%%%%%%%%%%%%%%%%%%%%%%%%%%%%%%%%%%
\section{A vertex-exchange algorithm for compound \texorpdfstring{$D_A$}{D-A}-optimality}\label{sec:VEM}

\subsection{A brief survey of related methods}

The classical vertex-direction method changes the design by moving towards a candidate point or, with an away step, away from a support point. For $D_S$-optimality without prior information, closed-form step lengths are available for both types of moves \cite{Atwood1973,AhipasaogluTodd2013}. These formulas generally do not extend directly to nonzero prior information. A vertex exchange transfers weight between just two points, leaving all other weights unchanged. Closed-form exchanges were previously available for standard $D$-optimality \cite{Welch1982,Bohning1986} and $A$-optimality \cite{HarmanFilovaRichtarik2020}.

The multiplicative algorithms analysed in \cite{Yu2010} cover several members of the compound $D_A$ class, including the $D_A$- and $A$-criteria. They accommodate prior information through the elementary information matrices $\Hb_i=\B+\f_i\f_i^T$. Since all sensitivities in our setting are positive, the multiplicative update (2) of \cite{Yu2010} preserves the initial support. With full initial support, this entails updating all $N$ weights at each iteration unless a separate rule is used to delete points.

Other methods repeatedly optimize the weights on selected supports \cite{UcinskiPatan2007,PronzatoZhigljavsky2014}. The algorithm of \cite{ybt} allows design augmentation and uses Newton's method for this optimization. The order of the Hessian grows with the support size (see Section~3.1 of \cite{ybt}) which can make the computation slow even for moderate values of $m$ and standard $D$-optimality; see Section 4 in \cite{HarmanFilovaRichtarik2020}.

Conic programming facilitates the inclusion of linear constraints on the weights (see, e.g., Section~V-E of \cite{JoshiBoyd2009} and \cite{sagnol2015}). The second-order cone programming (SOCP) formulation of \cite{sagnol2015} extends to the entire class of compound $D_A$-criteria. Indeed, \eqref{eq:DA_problem} is equivalent to
minimizing $\sum_{k=1}^K t_k$ over $\w\in\Wbb$ and nonnegative variables $t_k,z_k$, $k\in[K]$, subject to
\begin{equation*}
    z_k\leq\Psi_{\A_k}(\M(\w))^{-1/s}, \:\: (t_kz_k^s)^{1/(s+1)} \geq 1, \:\: k\in[K].
\end{equation*}
Corollary~4.4 and Lemma~3.4 of \cite{sagnol2015} give second-order cone representations of the two constraints, respectively. Applying (4.7d) of \cite{sagnol2015} separately to the $K$ components introduces as many as $KNs$ cones.

A simple batch-exchange method that we propose in this paper (BEX) follows the exchange structure of REX \cite{HarmanFilovaRichtarik2020}, developed for single-response $D$- and $A$-optimality. The multi-response extension mREX \cite{SomogyiRosaHarman2026} treats Kiefer's $\Phi_p$ for $-\infty<p\leq0$ in the notation of \paperref{Figure}{fig:criteria_map} and numerically maximizes a polynomial for $D$-optimal exchanges. A pairwise exchange requires no Hessian and can remove a support point in a single step. For single-response models with prior information, \paperref{Theorem}{thm:quadrat} and \paperref{Lemma}{lem:optrat} give BEX a closed-form exchange for every compound $D_A$-criterion. Once the quantities in \eqref{eq:vsandps} are available for the selected pair, the optimal step requires only $O(K)$ arithmetic operations, independently of $N$.

%%%%%
\subsection{The batch vertex-exchange method}\label{ssec:BEX}

For large candidate sets, a full sensitivity evaluation can cost considerably more than a single weight exchange. We therefore use one such evaluation to select a batch of pairs. We process the pairs sequentially, optimizing each exchange for the current design, which incorporates all preceding exchanges in the batch.

\paragraph{Pairwise optimality.}
By the equivalence theorem (\paperref{Corollary}{eq:equivalence}), a design $\w$ is optimal if and only if every support point has maximum sensitivity among all candidates. What is the corresponding condition if we are free to reallocate weight between just two points?

Fix two distinct indices $i,j\in[N]$. We say that $\w$ is pairwise optimal with respect to $i,j$ if no reallocation of their combined weight $w_i+w_j$, leaving all other weights unchanged, can strictly decrease the loss. Equivalently, $\alpha=0$ minimizes $\Psi_\Ac(\M(\w_\alpha))$ over $[-w_i,w_j]$, where $\w_\alpha:=\w+\alpha(\e_i-\e_j)$.

If $w_i=w_j=0$, then $\w$ is trivially pairwise optimal with respect to $i,j$. Suppose now that at least one of the two weights is positive. \paperref{Lemma}{lem:sensitivities} gives
\begin{equation}\label{eq:BEX_pair_derivative}
    \frac{\mathrm d}{\mathrm d\alpha}\log\Psi_\Ac(\M(\w_\alpha))
       =d_j(\w_\alpha)-d_i(\w_\alpha).
\end{equation}
Thus, if $w_j>0$ and $d_i(\w)>d_j(\w)$, a sufficiently small transfer of weight from $x_j$ to $x_i$ strictly decreases the loss. By convexity of $\log\Psi_\Ac(\M(\w_\alpha))$ in $\alpha$, these conditions are also necessary for a strictly improving transfer in this direction. Considering both directions, we obtain the following necessary and sufficient condition for pairwise optimality in each of the three cases.
\begin{equation}\label{eq:BEX_conv_pair}
    \begin{array}{cc@{\qquad}c}
        w_i & w_j & \text{Condition for pairwise optimality}\\[2pt]
        \hline
        \noalign{\smallskip}
        >0 & >0 & d_i(\w)=d_j(\w)    \\[2pt]
        >0 & =0 & d_i(\w)\geq d_j(\w) \\[2pt]
        =0 & >0 & d_i(\w)\leq d_j(\w)
    \end{array}
\end{equation}
Thus, analogously to the equivalence theorem, pairwise optimality means that, within the pair, every point with positive weight has maximum sensitivity.

\paragraph{Basic structure of BEX.}
Fix positive integers $n_s,n_a$. At the beginning of each batch of the algorithm, let $S:=S(\w)$, where $\w$ is the current design. Select a set $S^-\subseteq S$ indexing the $\min(n_s,|S|)$ support points with the smallest sensitivities and a set $T^+\subseteq[N]$ indexing the $\min(n_a,N)$ candidates with the largest sensitivities. Ties may be resolved arbitrarily. Form the batch of ordered pairs
\begin{equation}\label{eq:BEX_pairs}
    \mathcal P:=\{(j,i):j\in S^-,\ i\in T^+,\ i\ne j\}.
\end{equation}
Allowing $T^+$ to intersect $S$ permits both exchanges within the support and the introduction of new support points. If both $(j,i)$ and $(i,j)$ occur, we process both, since intervening exchanges may change the optimal allocation. We order the pairs uniformly at random, as in \paperref{Algorithm}{alg:BEX1}.

\begin{algorithm}[ht!]
\caption{Basic structure of BEX for $D_\Ac$-optimal designs.}
\label{alg:BEX1}
\begin{algorithmic}[1]
    \Statex \textbf{Input.}
    $(\Ac,\B,\F)$, an initial design $\w\in\Wbb$,
    a target efficiency $\eta\in(0,1)$ and positive integers $n_s,n_a$.
    \Statex \textbf{Output.}
    A design $\w\in\Wbb$ satisfying $\mathrm{eff}(\w)\geq\eta$.
    \Loop
        \State Compute the sensitivity vector $\db(\w)$.
        \If{$s/\max_{i\in[N]}d_i(\w)\geq\eta$}
            \State \Return $\w$
        \EndIf
        \State Select $S^-$ and $T^+$ as above and form $\mathcal P$ by \eqref{eq:BEX_pairs}.
        \For{each $(j,i)\in\mathcal P$ in uniformly random order}
            \State If $w_i=w_j=0$, \textbf{continue}.
            \State Choose $\alpha^*\in\operatorname*{argmin}_{-w_i\leq\alpha\leq w_j}
                \Psi_\Ac(\M(\w_\alpha))$, taking $0$ whenever optimal.
            \State $(w_i,w_j)\gets(w_i+\alpha^*,w_j-\alpha^*)$
        \EndFor
    \EndLoop
\end{algorithmic}
\end{algorithm}

The stopping rule guarantees the requested efficiency by \paperref{Theorem}{thm:effbnd}. If the test fails, \eqref{eq:sens_separation} gives
\[
    \min_{j\in S}d_j\leq s<\max_{i\in[N]}d_i.
\]
Thus $\mathcal P$ contains a pair violating \eqref{eq:BEX_conv_pair} at the start of the batch. Either an earlier exchange improves the design or this pair still admits a strict improvement when processed. Hence every batch performed before termination strictly decreases the criterion.

By default, we set $n_s=N$ and $n_a=m$. Our preliminary numerical experiments suggested this choice. Moreover, including the entire support gives the geometric bound of \paperref{Proposition}{prop:BEX_rate} under random ordering. Selecting only the $\min(m,N)$ most sensitive candidates for $T^+$ limits the batch to at most $\min(m,N)|S|$ pairs.

\paragraph{Implementation using block Cholesky factors.}
For each $k\in[K]$, we use a single Cholesky factor to evaluate both the criterion component $\Psi_{\A_k}$ and its partial sensitivities. The key is to choose an orthogonal matrix $\Q_k=[\Cb_k\ \U_k]$ whose last $s$ columns span $\Rn(\A_k)$. Note also that $\Cb_k\in\A_k^\perp$. We fix $\Q_k$ throughout the computation and factor the current information matrix $\M=\M(\w)$ in this basis,
\begin{equation}\label{eq:BEX_factors}
    \Q_k^T\M\Q_k=\Rb_k^T\Rb_k,\:\:
    \Rb_k=\begin{pmatrix}
       \Rb_{11,k}&\Rb_{12,k}\\
       \0&\Rb_{22,k}
    \end{pmatrix},
\end{equation}
where $\Rb_k$ is upper triangular with positive diagonal entries and $\Rb_{22,k}$ is of order $s$. Since $\Rb_{11,k}^T\Rb_{11,k}=\Cb_k^T\M\Cb_k$, the factors involving $\Rb_{11,k}$ cancel in \eqref{eq:DA_complement}, giving
\begin{equation}\label{eq:BEX_values}
    \Psi_{\A_k}(\M)=\frac{\det(\A_k^T\A_k)}{\det(\Rb_{22,k})^2}, \:\:
    p_k=\frac{\Psi_{\A_k}(\M)}{\sum_{\ell=1}^K\Psi_{\A_\ell}(\M)}.
\end{equation}
We precompute $\log\det(\A_k^T\A_k)$ by QR decomposition of $\A_k$. Evaluating $\Psi_{\A_k}(\M)$ then requires only the last $s$ diagonal entries of $\Rb_k$.

For any $i\in[N]$, let $\g_{ik}:=\Q_k^T\f_i$ and partition the solution of the triangular system
\begin{equation}\label{eq:BEX_vectors}
    \Rb_k^T\z_{ik}=\g_{ik},\:\:
    \z_{ik}=\begin{pmatrix}\ab_{ik}\\ \bb_{ik}\end{pmatrix},
    \:\: \ab_{ik}\in\R^{m-s},\:\: \bb_{ik}\in\R^s.
\end{equation}
The first $m-s$ equations give $\Rb_{11,k}^T\ab_{ik}=\Cb_k^T\f_i$. Hence, by \eqref{eq:vsandps},
\begin{equation}\label{eq:BEX_inner}
    v_{ij}=\z_{ik}^T\z_{jk},\:\:
    v_{ij}^{(k)}=\ab_{ik}^T\ab_{jk},\:\:
    v_{ij}-v_{ij}^{(k)}=\bb_{ik}^T\bb_{jk}.
\end{equation}
The first identity holds for any $k\in[K]$. In particular, \eqref{eq:di} gives
\begin{equation}\label{eq:BEX_rho}
    \rho_i=\sum_{k=1}^K p_k\|\bb_{ik}\|^2.
\end{equation}
We use this sum of squares to avoid subtracting two potentially large, nearly equal terms in \eqref{eq:di}.

\paragraph{Evaluating all sensitivities.}
To obtain the last $s$ entries of $\z_{ik}$ for all $N$ candidates at once, let $\E$ consist of the last $s$ columns of $\I_m$ and set
\[
    \Y_k:=\Q_k\Rb_k^{-1}\E.
\]
Then $\bb_{ik}=\Y_k^T\f_i$. Since \eqref{eq:BEX_inner} holds for arbitrary vectors in place of $\f_i$ and $\f_j$, its last identity and \eqref{eq:TSidentity} give $\T_{\A_k}(\M)=\Y_k\Y_k^T$. Writing $\B=\Rb_0^T\Rb_0$, we therefore obtain from \eqref{eq:varfun}
\begin{equation}\label{eq:BEX_varfun}
    d_i=\sum_{k=1}^K p_k\bigl(\|\Rb_0\Y_k\|^2+\|\Y_k^T\f_i\|^2\bigr), \:\: i\in[N].
\end{equation}
For each $k$, the first term is common to all candidates and the second terms are the squared column norms of $\Y_k^T\F$. We compute $\Y_k$ by solving $\Rb_k\X=\E$ and multiplying the solution by $\Q_k$.

\paragraph{Processing an individual pair.}
Once the batch has been selected, we store $\g_{ik}$ only for $i\in S^-\cup T^+$ and $k\in[K]$. For each pair $(j,i)$ with $w_i+w_j>0$, we solve \eqref{eq:BEX_vectors} for the two points using the \emph{current} factors. Equations~\eqref{eq:BEX_pair_derivative} and~\eqref{eq:BEX_rho} give
\begin{equation}\label{eq:BEX_linear}
    C=d_j-d_i=\sum_{k=1}^K p_k
        (\bb_{jk}-\bb_{ik})^T(\bb_{jk}+\bb_{ik}).
\end{equation}
If $C>0$, we interchange $i$ and $j$ and reverse the sign of $C$ for this pair only. By \eqref{eq:BEX_conv_pair}, we can then skip the pair unless $C<0$ and $w_j>0$.

For the remaining pairs the optimal step belongs to $(0,w_j]$. With the indices in their current order, compute $\tau=(\z_{i1}-\z_{j1})^T(\z_{i1}+\z_{j1})$. By \paperref{Theorem}{thm:quadrat}, $\lambda:=-\delta$ and $\mu:=\tilde{\delta}-\delta$ are nonnegative. To avoid subtracting Gram determinants that may be nearly equal, we use the following construction. For each $k$, let $\x_k$ be the longer of $\z_{ik}$ and $\z_{jk}$, breaking ties arbitrarily, and let $\y_k$ be the other vector. Since $C<0$, $\x_k\ne\0$. Partition $\x_k$ and the residual $\mathbf r_k$ as in \eqref{eq:BEX_vectors},
\begin{equation*}
    \x_k=\begin{pmatrix}\ab_k\\\bb_k\end{pmatrix},\:\:
    \mathbf r_k:=\y_k-\frac{\x_k^T\y_k}{\|\x_k\|^2}\x_k
        =\begin{pmatrix}\cb_k\\\ub_k\end{pmatrix}.
\end{equation*}
Replacing $\y_k$ by $\mathbf r_k$ preserves the Gram determinants of both the full vectors and their first blocks. Since $\x_k^T\mathbf r_k=0$, we have $\ab_k^T\cb_k=-\bb_k^T\ub_k$. Expanding the determinants in \paperref{Theorem}{thm:quadrat} using \eqref{eq:BEX_inner} therefore gives
\begin{equation}\label{eq:BEX_quadratic}
    \lambda=\|\x_1\|^2\|\mathbf r_1\|^2,\:\:
    \mu=\sum_{k=1}^K p_k\bigl(\|\bb_k\|^2\|\mathbf r_k\|^2+\|\ab_k\|^2\|\ub_k\|^2
          +(\bb_k^T\ub_k)^2\bigr).
\end{equation}

With $C=\tilde{\tau}-\tau$, the polynomial $q$ of \paperref{Lemma}{lem:optrat} then takes the form
\[
    q(\alpha)=C(1+\lambda\alpha^2)+\mu\alpha(2+\tau\alpha).
\]
For $u:=w_j$ and $h:=u(2+\tau u)/(1+\lambda u^2)>0$, \eqref{eq:optstep} reduces to
\begin{equation}\label{eq:BEX_step}
    \alpha^*=\begin{cases}
        u, & -C\geq\mu h,\\[2pt]
        \displaystyle\frac{t}{1+\sqrt{1+\tau t-\lambda t^2}},
          & -C<\mu h,\quad t:=-C/\mu.
    \end{cases}
\end{equation}
The first case includes $\mu=0$. In the second case, $0<t<h$, and we evaluate the radicand as a sum of nonnegative terms,
\[
    1+\tau t-\lambda t^2
    =\frac{h-t}{h}
      +\frac{t}{h}\left(\frac{1+\tau u-\lambda u^2}{1+\lambda u^2}\right)^2
      +\lambda t(h-t).
\]

\paragraph{Updating the factors and other numerical considerations.}
A transfer of weight $\alpha^*$ from $x_j$ to $x_i$ changes the matrix factored in \eqref{eq:BEX_factors} to
\begin{equation}\label{eq:BEX_factorupdate}
    \Rb_k^T\Rb_k+\alpha^*\g_{ik}\g_{ik}^T-\alpha^*\g_{jk}\g_{jk}^T.
\end{equation}
We therefore apply a rank-one Cholesky update with $\sqrt{\alpha^*}\,\g_{ik}$ followed by a downdate with $\sqrt{\alpha^*}\,\g_{jk}$. In this order both the intermediate and final matrices dominate $\Q_k^T\B\Q_k\succ\0$. In R, both operations can be performed using \texttt{mgcv::cholup}.

\begin{algorithm}[ht!]
\caption{Block Cholesky implementation of BEX for $D_\Ac$-optimal designs.}
\label{alg:BEX2}
\begin{algorithmic}[1]
    \Statex \textbf{Input and output.} As in \paperref{Algorithm}{alg:BEX1}.
    \State Factor $\B=\Rb_0^T\Rb_0$. Initialize the support list $S=S(\w)$.
    \State Choose $\Q_k$ and precompute $\log\det(\A_k^T\A_k)$ for $k\in[K]$.
    \Loop
        \State Form the factors $\Rb_k$ in \eqref{eq:BEX_factors} from the current design.
        \State Compute the proportions $p_k$ by \eqref{eq:BEX_values} and the sensitivities $d_i$ by \eqref{eq:BEX_varfun}.
        \State If $s/\max_{i\in[N]}d_i\geq\eta$, \textbf{return} $\w$ (subject to numerical verification).
        \State Select $S^-$ and $T^+$ as in \paperref{Algorithm}{alg:BEX1} and form $\mathcal P$ by \eqref{eq:BEX_pairs}.
        \State Compute $\g_{ik}=\Q_k^T\f_i$ for $i\in S^-\cup T^+$ and $k\in[K]$.
        \For{each $(j,i)\in\mathcal P$ in uniformly random order}
            \State If $w_i=w_j=0$, \textbf{continue}.
            \State Solve \eqref{eq:BEX_vectors} for both points and all $k\in[K]$. Compute $C$ by \eqref{eq:BEX_linear}.
            \State If $C>0$, set $(i,j,C)\gets(j,i,-C)$ for this pair only.
            \State If $C=0$ or $w_j=0$, \textbf{continue}.
            \State Compute $\tau$, then $\lambda,\mu$ by \eqref{eq:BEX_quadratic} and $\alpha^*$ by \eqref{eq:BEX_step}.
            \State $(w_i,w_j)\gets(w_i+\alpha^*,w_j-\alpha^*)$. Update the support list $S$.
            \State Update and downdate each $\Rb_k$ according to \eqref{eq:BEX_factorupdate}.
            \State Recompute the proportions $p_k$ by \eqref{eq:BEX_values}.
        \EndFor
    \EndLoop
\end{algorithmic}
\end{algorithm}

By default, we start with a design $\w$ concentrated at a uniformly chosen candidate point. We break ties in $T^+$ by index and in $S^-$ by position in the support list, initially ordered by index. We append new support points as they enter.

To limit the accumulation of rounding errors, we reconstruct the factors at the beginning of each batch and whenever a downdate fails. We adapt the numerical stabilization technique
of \cite{Rosa2024} (Sections~2.4--2.5), which combines the QR decomposition of the \emph{half-information matrix} with rank-one Cholesky updates and downdates. To incorporate prior information, we form $\X$ by appending the rows $\sqrt{w_i}\f_i^T$, $i\in S(\w)$, to $\Rb_0$. Since $\X^T\X=\M$, the unpivoted QR decomposition of $\X\Q_k$ gives $\Rb_k$ after adjustment of the diagonal signs. The advantage of this approach is that the spectral condition number of $\X\Q_k$ is the square root of that of $\M$.

At a tentative stop or at the batch limit (by default $10000$), our R implementation recomputes the sensitivities in the original coordinates. Let $\Rb$ be the triangular factor in an unpivoted QR decomposition of $\X$. For each $k$, compute a thin QR decomposition $\Rb^{-T}\A_k\Pib_k=\V_k\W_k$ with column permutation $\Pib_k$. Then $\Psi_{\A_k}(\M)=\det(\W_k)^2$ and we may use $\Y_k=\Rb^{-1}\V_k$ in \eqref{eq:BEX_varfun}. If the recomputed bound falls below $\eta$ and the batch limit has not been reached, we continue with the recomputed proportions and sensitivities.

As a numerical safeguard, we check the agreement between the two evaluations of the sensitivity vector and verify the balance identity \eqref{eq:sens_balance}. If the
numerical discrepancies exceed a prescribed tolerance, we return the design with a warning and without an efficiency bound. The details of these checks are given in the supplementary R code.

\paragraph{Computational cost.}
With $S=S(\w)$ at the start of a batch, forming the factors and the matrices $\Y_k$ costs $O(K(m+|S|)m^2)$ arithmetic operations. Evaluating all $N$ sensitivities then costs $O(NKms)$. Provided no downdate fails, the matrix operations for each pair, including rotations and factor updates, cost $O(Km^2)$, independently of $N$. The corresponding cost for all pairs in a default batch is $O(Km^2\min\{m,N\}|S|)$. Storing the rotated regressors for the selected points requires $O(Km|S^-\cup T^+|)$ additional storage. The linear dependence on $K$ can be restrictive, for instance for the characteristic criterion $\Omega_s$ with $K=\binom{m}{s}$.
\bigskip

In \paperref{Example}{ex:calibration}, the optimal weights were available analytically and gave integer trial counts. In \paperref{Example}{ex:factor-profiles}, we use BEX to compute the weights and assess the effect of rounding.

\begin{example}[Graphical assessment of factor effects]
\label{ex:factor-profiles}
Suppose that we wish to plot how the mean yield of a process changes as we vary either temperature or pressure, keeping the other factor at its current level. We code temperature $x_1$ and pressure $x_2$ so that each factor is zero at its current level and ranges from $-1$ to $1$ over the interval of interest. We assume the standard second-order response surface model for two factors,
\begin{equation*}
      \mu(x_1,x_2)=\beta_0+\beta_1 x_1+\beta_2 x_2+\beta_{11}x_1^2+\beta_{22}x_2^2+\beta_{12}x_1x_2,
\end{equation*}
with uncorrelated errors of common variance $\sigma^2>0$. For $u\in[-1,1]$, the two profiles of interest are
\begin{equation*}
  C_1(u):=\mu(u,0)-\mu(0,0)=\beta_1 u+\beta_{11}u^2,\:\:
  C_2(u):=\mu(0,u)-\mu(0,0)=\beta_2 u+\beta_{22}u^2.
\end{equation*}
The fitted profiles can be viewed as centred individual conditional expectation curves \cite{GoldsteinEtAl2015}. Each profile is determined by the two changes in mean yield
\begin{equation*}
    (C_j(-1),C_j(1))=(-\beta_j+\beta_{jj},\,\beta_j+\beta_{jj}),\qquad j=1,2.
\end{equation*}
To give the profiles equal emphasis on this common scale, we minimize the sum of the generalized variances of the estimators of these two pairs. For each $j$, the transformation from $(\beta_j,\beta_{jj})$ has determinant $-2$, so both generalized variances are multiplied by the same factor of four. Equivalently, we can use the compound $D_A$-criterion with $s=K=2$, $\A_1=[\e_2\ \e_4]$ and $\A_2=[\e_3\ \e_5]$, with the coefficients ordered as above.

Note that the same construction applies to second-order response surface models with any number of factors. Indeed, when all other factors are held at their coded zero levels, each centred profile is determined by just the linear and pure quadratic coefficients of the factor being varied.

Consider two regular octagons centred at the origin, of radii $1/2$ and $1$, each with four vertices on the coordinate axes. Suppose that we fix three trials at the origin and one at each vertex of the inner octagon. How should we allocate $32$ further trials among all $17$ points?

We used BEX with the default batch sizes to compute the $D_\Ac$-optimal approximate augmentation. For ordinary $D$-optimality, we adapted REX \cite{HarmanFilovaRichtarik2020} to include the information from the $11$ fixed trials. In both cases we divided this information by $32$ to obtain $\B$ and set $\eta=1-10^{-10}$.

Multiplying the REX weights by $32$ gave, to numerical precision, four trials at each vertex of the outer octagon. The BEX counts were $4.039$ at the origin and $6.990$ at each outer axial point. Rounding gives $4+4\cdot7=32$ trials. To bound the efficiency of this exact design, we multiplied the bound for the unrounded design by the square root of the ratio of the losses before and after rounding. The resulting $D_\Ac$-efficiency bound exceeds $99.999\%$.

\paperref{Figure}{fig:factor-profiles} compares the two exact augmentations. Relative to ordinary $D$-optimality, compound $D_A$-optimality reduces the area of each unit covariance ellipse by $11.0\%$. At $u=1$, the variance of $\widehat C_j(1)=\widehat\beta_j+\widehat\beta_{jj}$ decreases from $0.2984\sigma^2$ to $0.2342\sigma^2$, a reduction of $21.5\%$. The rounded $D_\Ac$-optimal augmentation places no new trials off the axes, so the variance of $\widehat\beta_{12}$ increases from $16\sigma^2/65$ to $16\sigma^2$. The interaction vanishes on both axes and is orthogonal to the other regressors in both designs. Thus this loss of precision affects neither the profiles nor the ellipses in \paperref{Figure}{fig:factor-profiles}.
\end{example}

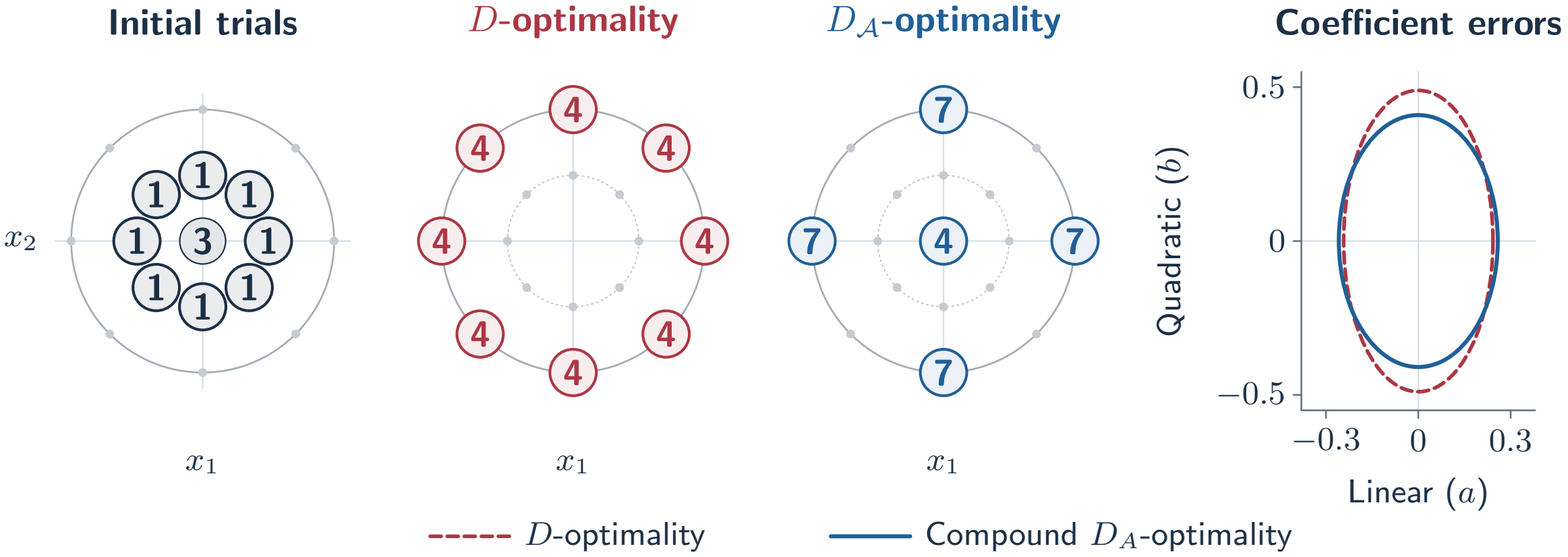
\begin{figure}[!htbp]
\centering
\definecolor{fxInk}{HTML}{1C3045}
\definecolor{fxRed}{HTML}{AD3744}
\definecolor{fxBlue}{HTML}{205F97}
\definecolor{fxGrid}{HTML}{D6E0E9}
\resizebox{.93\linewidth}{!}{%
\begin{tikzpicture}[x=1cm,y=1cm,font=\sffamily\small,text=fxInk,
    line cap=round,line join=round,inner sep=1pt,
    head/.style={font=\sffamily\bfseries},
    ordinary/.style={draw=fxRed,line width=1.0pt,dash pattern=on 3pt off 1.65pt},
    compound/.style={draw=fxBlue,line width=1.1pt},
    base/.style={draw=fxInk!70,line width=.45pt},
    guide/.style={draw=fxGrid,line width=.43pt}]
% The three diagrams use the same coordinate system.
\foreach \p/\titletext/\col/\rad/\step/\num in {
  0/{Initial trials}/fxInk/.5/45/1,
  3.55/{$D$-optimality}/fxRed/1/45/4,
  7.10/{$D_\Ac$-optimality}/fxBlue/1/90/7}{
  \node[head,text=\col] at (\p,2.1) {\titletext};
  \begin{scope}[xshift=\p cm,x=1.26cm,y=1.26cm]
    \draw[guide] (-1.12,0)--(1.12,0) (0,-1.12)--(0,1.12);
    \draw[draw=fxInk!40,line width=.5pt] (0,0) circle[radius=1.26cm];
    \draw[draw=fxInk!25,densely dotted] (0,0) circle[radius=.63cm];
    \foreach \ang in {0,45,...,315}{
      \fill[fxInk!25] (\ang:1) circle[radius=1.2pt];
      \fill[fxInk!25] (\ang:.5) circle[radius=1.2pt];
    }
    \ifnum\num=1
      \node[fill=fxInk!12,draw=fxInk,circle,minimum size=4.4mm,font=\sffamily\bfseries] at (0,0) {3};
    \fi
    \ifnum\num=7
      \node[fill=fxBlue!9,draw=fxBlue,text=fxBlue,line width=.75pt,circle,minimum size=4.45mm,font=\sffamily\bfseries] at (0,0) {4};
    \fi
    \pgfmathtruncatemacro{\lastangle}{360-\step}
    \foreach \ang in {0,\step,...,\lastangle}{
      \node[fill=\col!9,draw=\col,text=\col,line width=.75pt,circle,minimum size=4.45mm,
            font=\sffamily\bfseries] at (\ang:\rad) {\num};
    }
    \node at (0,-1.7) {$x_1$};
  \end{scope}
}
\node at (-1.74,0) {$x_2$};

% Symmetry gives identical ellipses for the two profiles after augmentation.
\node[head] at (11.65,2.1) {Coefficient errors};
\begin{scope}[xshift=11.65cm,x=2.95cm,y=2.95cm]
  \draw[guide] (-.38,0)--(.38,0) (0,-.55)--(0,.55);
  \draw[base] (-.38,.55)--(-.38,-.55)--(.38,-.55);
  \foreach \t in {-.3,0,.3}{
    \draw[base] (\t,-.55)--(\t,-.575);
    \node at (\t,-.648) {$\pgfmathprintnumber{\t}$};
  }
  \foreach \t in {-.5,0,.5}{
    \draw[base] (-.38,\t)--(-.405,\t);
    \node[left=1pt] at (-.405,\t) {$\pgfmathprintnumber{\t}$};
  }
  \draw[ordinary] (0,0) ellipse[x radius={sqrt(1/17)},y radius={sqrt(4/65+86/483)}];
  \draw[compound] (0,0) ellipse[x radius={sqrt(1/15)},y radius={sqrt(4/113+86/651)}];
  \node at (0,-.822) {Linear ($a$)};
  \node[rotate=90] at (-.80,0) {Quadratic ($b$)};
\end{scope}
\draw[ordinary] (2.18,-2.83)--(2.94,-2.83);
\node[anchor=west] at (3.04,-2.83) {$D$-optimality};
\draw[compound] (6.02,-2.83)--(6.78,-2.83);
\node[anchor=west] at (6.88,-2.83) {Compound $D_A$-optimality};
\end{tikzpicture}%
}
\caption{Initial trial counts, allocations of the $32$ new trials and unit covariance ellipses based on all $43$ trials. By symmetry, both profiles have the same ellipse under each design. In units of $\sigma$, $a$ and $b$ are the coefficient errors and the maximum of $a+b$ on the ellipse is the standard error of $\widehat C_j(1)$.}
\label{fig:factor-profiles}
\end{figure}

%%%%%%%%%%%%%%%%%%%%%%%%%%%%%%%%%%%%%%%
\subsection{Convergence of BEX}\label{ssec:BEX_convergence}

A design is optimal if and only if it is pairwise optimal with respect to every pair of candidate points. In fact, it suffices to check the pairs selected for a single batch at that design. To see this, suppose that $\w$ is suboptimal. The batch then pairs a least sensitive support point $x_j$ with a most sensitive candidate $x_i$. By \eqref{eq:sens_separation} and \paperref{Corollary}{eq:equivalence}, $d_j(\w)\leq s<d_i(\w)$. Since $w_j>0$, the condition for pairwise optimality in \eqref{eq:BEX_conv_pair} fails for this pair.

BEX establishes pairwise optimality for each pair in turn, but a subsequent exchange may destroy pairwise optimality for a previously processed pair. Thus, even processing all possible pairs in a single batch need not yield an optimal design. Does repeated processing of batches guarantee convergence to optimality, and to what extent does convergence depend on the ordering of the pairs?

We analyse \paperref{Algorithm}{alg:BEX1}, or equivalently \paperref{Algorithm}{alg:BEX2}, in exact arithmetic without the stopping condition. If an optimal design is reached, we extend the sequence by repeating this design indefinitely. Let $\w^{(t)}$ denote the design at the beginning of batch $t$ and let $\db^*$ denote the sensitivity vector common to all optimal designs (see \paperref{Theorem}{thm:optimal-polytope}).
\bigskip

Fix positive integers $n_s,n_a$. Ties in selecting $S^-$ and $T^+$ may be broken arbitrarily. Conditional on the entire history up to and including this selection, the algorithm orders the pairs in \eqref{eq:BEX_pairs} uniformly at random.

\pagebreak[2]
\begin{samepage}
\begin{theorem}\label{thm:BEX_convergence}
For any initial design $\w^{(0)}\in\Wbb$, with probability one,
\begin{equation}\label{eq:BEX_conv_conclusion}
    \Psi_\Ac(\M(\w^{(t)}))\downarrow\Psi_\Ac^*,
    \:\: \operatorname{dist}(\w^{(t)},\Wbb^*)\longrightarrow0,
    \:\: \db(\w^{(t)})\longrightarrow\db^*.
\end{equation}
In particular,
\begin{equation}\label{eq:BEX_conv_certificate}
    \frac{s}{\max_{i\in[N]}d_i(\w^{(t)})}\longrightarrow1,
    \:\: \mathrm{eff}(\w^{(t)})\longrightarrow1.
\end{equation}
\end{theorem}
\end{samepage}

Is random ordering of the pairs essential for convergence? The answer is no. In the proof of \paperref{Theorem}{thm:BEX_convergence}, we give a deterministic rule for ordering the pairs that guarantees convergence for every rank $r$ and every choice of the batch parameters $n_s$ and $n_a$. Nevertheless, we prefer uniformly random ordering because it is simple to describe and implement and has performed very well in our numerical experiments.

The ordering of the pairs does matter, however. In \paperref{Section}{sec:ordering} of the supplementary material, we give an example of $c$-optimality with $m=3$ and $N=5$ in which a particular ordering prevents convergence to optimality even with $n_s=n_a=N$. Although BEX processes all ten unordered pairs of candidate points in every batch and the loss strictly decreases from batch to batch, the efficiency of the designs never exceeds $75\%$.

When $n_s=N$, every support point with less than maximum sensitivity is paired with a most sensitive candidate. Together with the quadratic growth condition of \paperref{Lemma}{lem:quadratic_growth}, this allows us to derive the following bound on the expected objective gap.

\begin{proposition}\label{prop:BEX_rate}
Suppose that $n_s=N$ and the ordering in each batch is conditionally uniform as in \paperref{Theorem}{thm:BEX_convergence}. For every fixed $n_a\geq1$ there exists $\kappa\in(0,1)$, depending only on the problem instance and $n_a$, such that, for every initial design $\w^{(0)}\in\Wbb$ and every integer $t\geq0$,
\begin{equation*}
    \mathbb E\bigl[\Psi_\Ac(\M(\w^{(t)}))-\Psi_\Ac^*\bigr]
    \leq \kappa^t\bigl[\Psi_\Ac(\M(\w^{(0)}))-\Psi_\Ac^*\bigr].
\end{equation*}
\end{proposition}

In particular, with the default batch sizes and random ordering, the expected objective gap decreases at least geometrically in the number of batches, even when the optimal information matrix is nonunique. The bound can be very conservative, since the proof accounts only for the expected improvement from the first pair in each batch.

\begin{corollary}\label{cor:BEX_finite_termination}
Under the random ordering of \paperref{Theorem}{thm:BEX_convergence}, BEX with its stopping condition terminates almost surely after finitely many batches and returns a design $\w$ with $\mathrm{eff}(\w)\geq\eta$ for any prescribed $\eta\in(0,1)$.
\end{corollary}

\begin{corollary}\label{cor:standardD}
For standard $D$-optimality with $\B\succ\0$, \paperref{Theorem}{thm:BEX_convergence}, \paperref{Proposition}{prop:BEX_rate} and \paperref{Corollary}{cor:BEX_finite_termination} hold with $s=r=m$. Under the random ordering of \paperref{Theorem}{thm:BEX_convergence}, the information matrices converge almost surely to the unique $D$-optimal information matrix.
\end{corollary}

For standard $D$-optimality, a single Cholesky factor of $\M$ suffices, and the exchange formula following \paperref{Lemma}{lem:optrat} applies. No additional leading B\"ohning exchange is required before processing the batch (cf.~\cite{HarmanFilovaRichtarik2020}).

%%%%%%%%%%%%%%%%%%%%%%%%
\subsection{Singular or zero prior information}\label{ssec:regularization}

Even with singular or zero prior information, we can attain any prescribed efficiency below one by reserving a small fraction of the design weight for a reference design and using BEX to allocate the rest.

Let $\B_0\succeq\0$ denote the original prior information matrix and set $\M_0(\w):=\B_0+\sum_i w_i\f_i\f_i^T$. We extend $\Phi_\Ac$ to $\Sc^m_+$ and define efficiency in the original problem by
\[
    \Phi_\Ac(\M):=\lim_{t\downarrow0}\Phi_\Ac(\M+t\I_m),
    \qquad
    \mathrm{eff}_0(\w):=
    \frac{\Phi_\Ac(\M_0(\w))}
         {\max_{\z\in\Wbb}\Phi_\Ac(\M_0(\z))}.
\]
As shown in \paperref{Appendix}{app:regularization}, this extension is an information function in the sense of Definition~5.8 of \cite{pukelsheim}. The maximum exists by upper semicontinuity and is positive precisely when the targets are jointly estimable. We therefore assume that $\Rn(\A_\circ)\subseteq\Rn(\B_0+\F\F^T)$. Note that if necessary, we can restrict the model to the subspace $\Rn(\B_0+\F\F^T)$ without changing the optimal design problem, since this subspace contains all regressors and all columns of $\A_\circ$. We may therefore assume, without loss of generality, that $\B_0+\F\F^T\succ\0$.

Reserve a fraction $1-a$ of the weight for a reference design $\vb\in\Wbb$ with $\M_0(\vb)\succ\0$. Allocating the remaining fraction $a\in(0,1)$ according to $\w$ gives a design $\ub:=a\w+(1-a)\vb$ with
\[
    \M_0(\ub)=a\M_0(\w)+(1-a)\M_0(\vb)=a\M_{\B,\F}(\w),
    \qquad
    \B:=\B_0+\frac{1-a}{a}\M_0(\vb)\succ\0.
\]
Thus we can optimize $\w$ using the modified prior $\B$. Let $\mathrm{eff}$ denote efficiency in this regularized problem.

By positive homogeneity and Lemma~5.7(c) of \cite{pukelsheim}, every information function is continuous along each line segment in $\Sc^m_+$, even if all its matrices are singular. Hence $\mathrm{eff}_0(\ub)\to\mathrm{eff}_0(\w)$ as $a\uparrow1$. The following bound guides the choice of $a$.

\begin{corollary}\label{cor:regularized-bex}
For every $\w\in\Wbb$,
\[
    \mathrm{eff}_0(a\w+(1-a)\vb)\geq a\,\mathrm{eff}(\w).
\]
Given $\eta\in(0,1)$, set $a:=\sqrt{\eta}$ and run BEX with prior $\B$ and target efficiency $a$. In exact arithmetic with the random ordering of \paperref{Theorem}{thm:BEX_convergence}, BEX almost surely returns a design $\w$ with $\mathrm{eff}_0(a\w+(1-a)\vb)\geq\eta$.
\end{corollary}

For singular $\B_0$, we can take $\vb$ uniform on $m-\rank(\B_0)$ points whose regressors extend a basis of $\Rn(\B_0)$ to a basis of $\R^m$. Since $\M_0(\ub)\succ\0$, we can also bound $\mathrm{eff}_0(\ub)$ directly by \eqref{eq:effbnd}, evaluating the sensitivities at $\ub$ with the original prior $\B_0$.

%%%%%%%%%%%%%%%%%%%%%%%%
\section{Numerical study of the BEX algorithm}\label{sec:numerical}

We study how the problem parameters affect the support size of the resulting design, the number of batches and the computing time for the general implementation of BEX described in \paperref{Subsection}{ssec:BEX}. To assess the effect of batching, we compare BEX with its single-pair variant in the same R implementation.
\bigskip

We generated approximate design problems by drawing all entries of the regressors $\g_1,\ldots,\g_m$, $\f_1,\ldots,\f_N$ and the $m\times s$ matrices $\A_1,\ldots,\A_K$ independently from the standard normal distribution. For $\gamma>0$, we set
\begin{equation}\label{eq:numerical_information}
    \M(\w)=\underbrace{\frac{1}{\gamma m}
    \sum_{j=1}^m \g_j\g_j^T}_{\B} + \sum_{i=1}^N w_i\f_i\f_i^T.
\end{equation}
The matrix $\B$ is positive definite with probability one. For fixed $\w$, the two terms in \eqref{eq:numerical_information} have expectations $\gamma^{-1}\I_m$ and $\I_m$, respectively. In an augmentation problem with equal replication at the $m$ fixed regressors, $\gamma$ is the ratio of additional to fixed trials.
\bigskip

We varied one parameter at a time in a ``star design'' centred at $(m,N,s,K,\gamma)=(14,10^4,3,3,1)$, with $m \in \{6,10,14,18,22\}$, $N \in \{10^2,10^3,10^4,10^5,10^6\}$, $s,K \in \{1,2,3,4,5\}$, and $\gamma \in \{10^{-2},10^{-1},1,10,10^2\}$. We generated $100$ independent problems at each level, sampling the centre afresh in each series. This gave $2\,500$ problems at $21$ distinct settings.

We ran \paperref{Algorithm}{alg:BEX2} with the default batch sizes $n_s=N$ and $n_a=m$ and target efficiency $\eta=1-10^{-5}$. We used the threshold $w_i>10^{-8}$ to count support points. Timings include preprocessing and verification of the efficiency bound and exclude problem generation.

Note that the reported computing times illustrate the practical performance of a general R implementation of BEX on standard laptop hardware.\footnote{We used R~4.5.2 and \texttt{mgcv}~1.9-5 under 64-bit Windows~11 on a computer with an Intel Core i7-9750H processor (2.60~GHz, release 2019) and 16~GB of RAM. The supplementary material includes the R implementation for $s<m$ and scripts for both studies.} There is considerable scope for further computational improvements, for instance by implementing the algorithm in a compiled language and exploiting the independence of the sensitivity evaluations at individual candidate points.

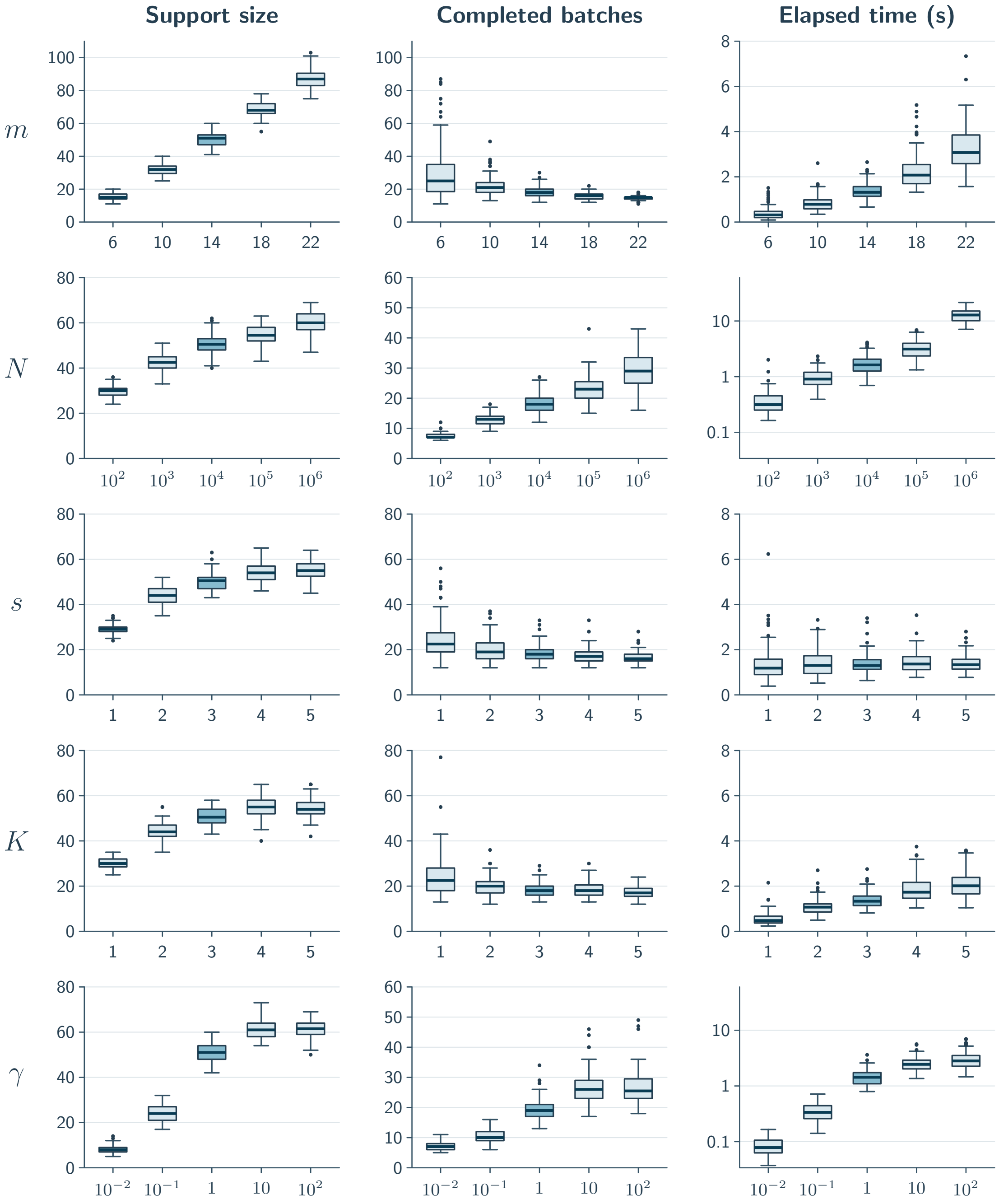
\begin{figure}[p]
    \centering
\definecolor{simInk}{HTML}{263F51}
\definecolor{simLine}{HTML}{345265}
\definecolor{simGrid}{HTML}{DFE6EA}
\definecolor{simMedian}{HTML}{093C54}
\definecolor{simBox}{HTML}{D9E8EF}
\definecolor{simCentre}{HTML}{86BBCF}
% Figure drawn directly in TeX from the coordinates of the R boxplots.
% All vertical positions are in bp measured from the base of a panel.
\resizebox{!}{.82\textheight}{%
\begin{tikzpicture}[x=1bp,y=1bp,line cap=round,line join=round,inner sep=0pt,
    text=simInk,font=\sffamily\small]
\path[use as bounding box] (0,0) rectangle (518,619);
\foreach \xpos/\heading in {113.88/Support size,280.08/Completed batches,446.28/Elapsed time (s)}
  \node[font=\sffamily\bfseries\large] at (\xpos,607) {\heading};
% Arguments: horizontal offset, vertical offset, vertical ticks, box data.
% Box data: lower whisker / lower hinge / median / upper hinge / upper whisker / outliers.
\newcommand{\simPanel}[4]{%
  \begin{scope}[shift={(#1,#2)}]
    \foreach \yt/\val in {#3}{
      \draw[simGrid,line width=.49bp] (0,\yt)--(129.36,\yt);
      \draw[simLine,line width=.6bp] (-2.5,\yt)--(0,\yt);
      \node[anchor=east] at (-4.65,\yt) {\val};
    }
    \draw[simLine,line width=.6bp] (0,91.68)--(0,0)--(129.36,0);
    \foreach \val [count=\idx] in \simLevels{
      \pgfmathsetmacro{\xt}{14.54+25.07*(\idx-1)}
      \draw[simLine,line width=.6bp] (\xt,0)--(\xt,-2.5);
      \node at (\xt,-10.25) {\val};
    }
    \foreach \lo/\bot/\med/\topval/\hi/\outs [count=\idx] in {#4}{
      \begin{scope}[shift={({14.54+25.07*(\idx-1)},0)}]
        \ifnum\idx=3 \def\shadebox{simCentre}\else \def\shadebox{simBox}\fi
        \draw[simLine,line width=.75bp] (0,\lo)--(0,\bot) (0,\topval)--(0,\hi)
                (-3.65,\lo)--(3.65,\lo) (-3.65,\hi)--(3.65,\hi);
        \draw[draw=simInk,fill=\shadebox,line width=.75bp] (-7.02,\bot) rectangle (7.02,\topval);
        \draw[simMedian,line cap=butt,line width=1.39bp] (-7.02,\med)--(7.02,\med);
        \ifx\outs\empty\else
          \foreach \yout in \outs \fill[simInk] (0,\yout) circle[radius=.945bp];
        \fi
      \end{scope}
    }
  \end{scope}}

% Vary m
\node[font=\Large] at (14.8,548.76) {$m$};
\def\simLevels{6,10,14,18,22}
\simPanel{49.2}{502.92}{0/0,16.67/20,33.34/40,50.01/60,66.68/80,83.35/100}{%
  9.17/11.67/12.5/14.17/16.67/{},
  20.84/24.59/26.67/28.34/33.34/{},
  34.17/39.17/42.51/44.17/50.01/{},
  50.01/55.01/56.67/60.01/65.01/{45.84},
  62.51/69.18/72.51/75.43/84.18/{85.85}}
\simPanel{215.4}{502.92}{0/0,16.67/20,33.34/40,50.01/60,66.68/80,83.35/100}{%
  9.17/15.42/20.84/29.17/49.17/{70.85,72.51,62.5,70.01,60,53.35,55.85},
  10.83/15/17.5/20/25.84/{30,28.34,30,40.84,28.34,31.68,30.84},
  10/13.34/15/16.67/21.67/{22.5,25},
  10/11.67/13.34/14.17/16.67/{18.34},
  10.83/11.67/12.5/12.5/13.34/{10.01,14.17,10.01,15,10.01,10.01,14.17,14.17,10.01,9.17,14.17,10.01,10.01,15,15}}
\simPanel{381.6}{502.92}{0/0,22.92/2,45.84/4,68.76/6,91.68/8}{%
  1.04/2.27/3.59/5.39/8.88/{14.57,15.34,10.45,13.6,17.28,11.34,10.1,12.37,11.68},
  3.95/6.7/8.99/11.23/17.97/{19.29,29.85,19.1,18.35},
  7.62/13.06/15.08/17.96/24.47/{26.49,25.57,30.37},
  15.14/19.47/23.79/29.12/40.07/{45.48,44.29,53.37,48.43,59.32,55.99,44.76},
  17.99/29.61/35.21/44.13/59.25/{72.24,84.1}}
% Vary N
\node[font=\Large] at (14.8,428.88) {$N$};
\def\simLevels{$10^2$,$10^3$,$10^4$,$10^5$,$10^6$}
\simPanel{49.2}{383.04}{0/0,22.92/20,45.84/40,68.76/60,91.68/80}{%
  27.5/32.09/34.38/35.53/40.11/{41.25},
  37.82/45.84/48.7/51.57/58.45/{},
  46.99/55.01/57.87/60.74/68.76/{69.91,45.83,69.91,71.06},
  49.28/59.59/62.46/66.47/72.2/{},
  53.86/65.32/68.76/73.34/79.07/{}}
\simPanel{215.4}{383.04}{0/0,15.28/10,30.56/20,45.84/30,61.12/40,76.4/50,91.68/60}{%
  9.17/10.7/10.7/12.22/13.75/{18.33,15.28,15.28},
  13.75/17.57/19.86/21.39/25.98/{27.5},
  18.34/24.45/27.5/30.56/39.73/{41.25,41.25},
  22.92/30.56/35.14/38.96/48.9/{65.7},
  24.45/38.2/44.31/51.19/65.7/{}}
\simPanel{381.6}{383.04}{13.25/0.1,41.48/1,69.71/10}{%
  19.25/24.52/27.28/31.77/37.9/{50.03,43.97,39.42},
  29.99/37.49/40.25/43.7/48.4/{49.89,49.94,51.84},
  37.01/44.3/47.43/50.33/55.88/{58.3,58.81,56.51,57.64},
  44.93/51.99/55.47/58.39/64.01/{64.48,65.11,64.39},
  65.46/69.86/72.74/74.74/79.09/{}}
% Vary s
\node[font=\Large] at (14.8,309) {$s$};
\def\simLevels{1,2,3,4,5}
\simPanel{49.2}{263.16}{0/0,22.92/20,45.84/40,68.76/60,91.68/80}{%
  28.65/32.09/33.23/34.38/37.82/{40.1,38.96,27.5,38.96},
  40.11/46.99/50.42/53.86/59.59/{},
  49.28/53.86/57.87/59.59/66.47/{72.19,68.75},
  52.72/58.45/61.88/65.32/74.49/{},
  51.57/60.16/63.03/66.47/73.34/{}}
\simPanel{215.4}{263.16}{0/0,22.92/20,45.84/40,68.76/60,91.68/80}{%
  13.75/21.77/25.78/31.51/44.69/{57.3,53.86,64.18,49.27,49.27,49.27,55},
  13.75/18.34/21.77/26.36/35.53/{38.96,41.25,42.41},
  13.75/18.34/20.63/22.92/29.8/{35.52,33.24,37.82},
  13.75/17.19/19.48/21.77/27.5/{37.82,32.08},
  13.75/17.19/18.34/20.63/24.07/{32.08,26.35,26.35,27.5}}
\simPanel{381.6}{263.16}{0/0,22.92/2,45.84/4,68.76/6,91.68/8}{%
  4.45/10.31/13.57/18.09/29.18/{71.43,30,35.3,36.58,38.29,40.24},
  5.98/10.83/14.92/19.86/33.14/{38.02,33.6},
  7.3/12.93/14.88/17.87/24.78/{38.93,31.08,36.8,26.47},
  8.87/12.83/15.66/19.42/27.46/{40.41,31.22},
  8.88/13.05/15.3/18.03/24.89/{32.1,26.63,28.91}}
% Vary K
\node[font=\Large] at (14.8,189.12) {$K$};
\def\simLevels{1,2,3,4,5}
\simPanel{49.2}{143.28}{0/0,22.92/20,45.84/40,68.76/60,91.68/80}{%
  28.65/32.66/34.38/36.67/40.11/{},
  40.11/48.13/50.42/53.86/58.45/{63.02,63.02},
  49.28/55.01/57.87/61.88/66.47/{},
  51.57/59.59/63.03/66.47/74.49/{45.83},
  53.86/59.59/61.88/65.32/72.2/{48.13,74.49,74.49,74.49,74.49}}
\simPanel{215.4}{143.28}{0/0,22.92/20,45.84/40,68.76/60,91.68/80}{%
  14.9/20.63/25.78/32.09/49.28/{63.02,88.25},
  13.75/19.48/22.92/25.21/32.09/{34.38,41.25,34.38},
  14.9/18.34/20.63/22.92/28.65/{33.24,30.94},
  14.9/18.34/20.63/23.49/30.94/{34.38},
  13.75/17.76/19.48/21.77/27.5/{}}
\simPanel{381.6}{143.28}{0/0,22.92/2,45.84/4,68.76/6,91.68/8}{%
  2.71/4.22/5.47/7.67/12.71/{16.09,15.94,24.63},
  5.68/9.82/12.26/13.9/19.89/{22.06,24.44,20.67,30.95},
  9.31/13.05/15.26/17.87/23.94/{25.5,31.56,26.62},
  11.85/16.76/19.84/24.82/36.53/{38.67,38.37,42.94},
  11.93/19.01/23.09/27.34/39.73/{40.55,41.06}}
% Vary gamma
\node[font=\Large] at (14.8,69.24) {$\gamma$};
\def\simLevels{$10^{-2}$,$10^{-1}$,$1$,$10$,$10^2$}
\simPanel{49.2}{23.4}{0/0,22.92/20,45.84/40,68.76/60,91.68/80}{%
  5.73/8.02/9.17/10.31/13.75/{16.05,14.89},
  19.48/24.07/27.5/30.94/36.67/{},
  48.13/55.01/58.45/61.88/68.76/{},
  61.88/66.47/69.91/73.34/83.66/{},
  59.59/67.61/70.48/73.34/79.07/{57.3}}
\simPanel{215.4}{23.4}{0/0,15.28/10,30.56/20,45.84/30,61.12/40,76.4/50,91.68/60}{%
  7.64/9.17/10.7/12.22/16.81/{},
  9.17/13.75/15.28/18.34/24.45/{},
  19.86/25.98/29.03/32.09/39.73/{44.32,42.78,44.32,51.96},
  25.98/35.14/39.73/44.31/55.01/{70.28,67.24,61.12,61.12},
  27.5/35.14/38.96/45.08/55.01/{74.87,71.82,70.28}}
\simPanel{381.6}{23.4}{13.25/0.1,41.48/1,69.71/10}{%
  1.17/7.54/10.23/13.97/19.41/{},
  17.46/24.91/28.09/31.47/37.36/{},
  38.65/42.59/45.87/48.24/53.13/{54.53,57.26},
  45.24/50.13/52.44/54.54/59.06/{62.68,62.3,59.74},
  46.12/51.47/54.17/56.91/61.69/{62.83,63.33,65.32,62.21,63.32,65.08}}
\end{tikzpicture}%
}
\caption{Performance of BEX at a target efficiency of $0.99999$. Each row varies one parameter while holding the others at their central values. Each boxplot summarizes $100$ independent runs. The darker boxes correspond to the common centre $(m,N,s,K,\gamma)=(14,10^4,3,3,1)$, sampled independently in each row. In the $N$ and $\gamma$ rows, the horizontal axes and the vertical axis for elapsed time are logarithmic. All other vertical axes are linear and start at zero.}
\label{fig:1}
\end{figure}

\paragraph{Performance of BEX.}
The recomputed efficiency bound \eqref{eq:effbnd} reached the target in all $2\,500$ runs. No Cholesky downdate failed. As a numerical safeguard, we compared the final sensitivities computed from the block Cholesky factors with those recomputed in the original coordinates. In every run, the largest absolute difference was less than $6\cdot10^{-15}$ times the maximum recomputed sensitivity.

As $m$ increased from $6$ to $22$, the median number of batches decreased from $25$ to $15$, yet the median computing time increased from $0.31$ to $3.07$~s (\paperref{Figure}{fig:1}). This apparent discrepancy can be explained by the increasing size of the batches. Indeed, larger supports and the default choice $n_a=m$ allowed each batch to contain more pairs. The median number of exchanges per run increased from $1\,892$ to $17\,131$, with each exchange also becoming computationally more demanding.

Increasing $N$ by four orders of magnitude, from $10^2$ to $10^6$, only doubled the median support size, from $30$ to $60$. Moreover, each tenfold increase in $N$ added only five or six batches to the median batch count, which rose from $7$ to $29$. For the most computationally demanding of the $21$ settings, with one million candidate points, the median elapsed time was $12.80$~s and the $95$th percentile was $19.35$~s.

Varying $s$ and varying $K$ had remarkably similar effects on support size and batch count. For the corresponding settings $(s,K)=(j,3)$ and $(3,j)$, $j\in \{1,\ldots,5\}$, the medians differed by at most one support point and one batch. The similarity in support sizes may be related to the rank of the criterion. Indeed, in both settings, $\A_\circ$ is a $14\times 3j$ matrix of independent standard normal variates. Thus, the criteria have the same rank $r=\min\{14,3j\}$ almost surely, and \paperref{Proposition}{lem:optimal-support} gives the same upper bound on the support size of vertex optimal designs.

The effects of $s$ and $K$ on computing time were, however, quite different. The median computing time varied little with $s$ ($1.18$ to $1.37$~s), whereas it increased from $0.48$ to $2.01$~s as $K$ increased from $1$ to $5$. To understand this difference, recall that the cost of computing the products $\Y_k^T\F$ for all $k\in[K]$ is $O(NmKs)$, with $Ks=3j$ in
both series at corresponding levels. Each accepted exchange, however, requires updating $K$ Cholesky factors of order $m$, irrespective of $s$.

Finally, stronger prior information was generally associated with less computationally demanding problems. As $\gamma$ increased from $10^{-2}$ to $10$, reducing the relative contribution of the prior information, the median support size rose from $8$ to $61$ and the median batch count from $7$ to $26$. Both changed little as $\gamma$ increased further to $100$.

\paragraph{The effect of batching.}
We compared default BEX with standard VEM ($n_s=n_a=1$), which pairs a least sensitive support point with a most sensitive candidate. Our code rebuilds the factors and evaluates all sensitivities after each batch, hence after every VEM exchange.

For each $N\in\{10^3,10^4,10^5\}$, we reran replications 4 to 23 of the $N$ series in \paperref{Figure}{fig:1}. We timed these runs separately, using the same initial design for both methods on each problem and alternating which method ran first. In all $60$ reruns, BEX reproduced the original batch and exchange counts and the verified efficiency bounds. Both methods reached the target on all $60$ problems. Each run with $T$ batches required $T+2$ full sensitivity evaluations, one at the initial design, one after each batch and one for the final verification.

On every problem, BEX made more exchanges and required fewer full evaluations than VEM. At $N=10^5$, batching reduced the median number of full evaluations from $1\,361$ to $23$ despite increasing the median number of exchanges from $1\,359$ to $11\,662.5$. The median VEM/BEX time ratio was $13.75$ (\paperref{Table}{tab:BEX-VEM}). Thus, at $N=10^5$, the time saved on full sensitivity evaluations more than offset the cost of the additional exchanges.

For fixed $m$, $s$ and $K$, the cost of a full evaluation grows linearly with $N$, while the matrix operations for a pair are independent of $N$. VEM was faster on all $20$ problems at $N=10^3$ and BEX on all $40$ at $N=10^4$ and $10^5$. These timings of course depend on the implementation. For instance, updating sensitivities incrementally in VEM would change the cost per exchange.

\begin{table}[!ht]
\centering
\caption{Default BEX and single-pair VEM in the same R implementation at $(m,s,K,\gamma)=(14,3,3,1)$. Each row reports medians over $20$ problems. Time ratios are computed per problem, with quartiles in brackets.}
\label{tab:BEX-VEM}
\medskip
\setlength{\tabcolsep}{9pt}
\begin{tabular}{@{}r rr rr c@{}}
\toprule
& \multicolumn{2}{c}{Time (s)}
& \multicolumn{2}{c}{Full evaluations of $\db$}
& Time ratio \\
\cmidrule(lr){2-3}\cmidrule(lr){4-5}
$N$ & BEX & VEM & BEX & VEM & VEM/BEX \\
\midrule
$10^3$ & 0.72 &  0.47 & 15.0 &   535.5 & $0.64\ [0.58,\,0.71]$ \\
$10^4$ & 1.33 &  2.02 & 20.5 &   886.5 & $1.45\ [1.24,\,1.68]$ \\
$10^5$ & 2.28 & 31.82 & 23.0 & 1\,361.0 & $13.75\ [12.36,\,14.61]$ \\
\bottomrule
\end{tabular}
\end{table}

%%%%%%%%%%%%%%%%%%%%%%
\section{Concluding remarks}\label{sec:X}

The starting point of this research was the question of how far we can extend the closed-form formulas for optimal pairwise exchanges of design weights known for $D$- and $A$-optimality. In pursuing this question, we identified a class of optimality criteria that is also of considerable interest from the statistical and theoretical perspectives.

Two features of the construction are particularly useful. Combining $D_A$-criteria of the same degree preserves homogeneity and thus provides a natural scale for measuring design efficiency. Moreover, along a pairwise exchange of design weights, all components are rational functions with a common denominator and with numerators and denominator of degree at most two. Consequently, their sum retains the same simple form, irrespective
of the number of components.

An important role in both the theory and computation of optimal designs is played by the compound sensitivity function. Its maximum allows us to assess the efficiency of a design, and a transfer from a support point can improve the design if and only if the receiving point is more sensitive. Moreover, even when the optimal information matrix is nonunique, the sensitivity function is the same for all optimal designs and uniquely determines the polytope of these designs.

The common mathematical structure of the criteria allows us to develop a single algorithm for the entire class. In our numerical study with $14$ parameters and one million candidate points, the R implementation of BEX certified an efficiency of at least $0.99999$ in less than $20$~s on $97$ of the $100$ problems. For singular or zero prior information and jointly estimable targets, regularization allows us to attain any prescribed efficiency below one in exact arithmetic. In practice, very high target efficiencies can lead to ill-conditioning and slow convergence.

From the experimenter's perspective, a principal advantage of compound $D_A$-optimality is the freedom to tailor the criterion to the objectives of the experiment by choosing the parameter systems of interest and their relative importance. Changing these choices requires neither a new characterization of optimal designs nor a new algorithm for computing them.

\section*{Authorship and use of AI}
\addcontentsline{toc}{section}{Authorship and use of AI}

I began this project in December 2025. Working without AI assistance, I developed all the key ideas and wrote most of the manuscript. My records show that I devoted more than 500 hours to this initial phase and more than 700 hours to the project as a whole.

Much of my early work went into identifying the ``right'' class of criteria, broad enough to encompass a wide range of optimal design problems yet sufficiently structured to admit a unified theoretical and computational treatment. I proved that the loss along a pairwise exchange is a ratio of two polynomials of degree at most two (\paperref{Theorem}{thm:quadrat}). I established the equivalence theorem (\paperref{Corollary}{eq:equivalence}) and characterized the polytope of optimal designs (\paperref{Theorem}{thm:optimal-polytope}). By the end of this phase, I had also developed BEX, implemented it in R and tested it in numerical experiments. This early work suggested several directions for further research that I find particularly promising.

In late 2026, while revising a draft of the manuscript, I used OpenAI's ChatGPT to help check mathematical arguments, simplify some proofs, review the literature and develop illustrative examples. I also used it to prepare the figures in TikZ, translate and edit parts of the text, and improve the efficiency and numerical stability of my original R implementation.

I critically evaluated all of ChatGPT's suggestions and personally conducted all the reported numerical experiments on my own laptop. I take full responsibility for the content of this paper and would be happy to explain any part of it in person or to give a talk on the results.

\clearpage
%%%%%%%%%%%%%%%%%%%%%%%%%%%%%%%%%%%%%%%
\appendix
\numberwithin{equation}{section}
\section{Proofs}\label{app:proofs}

\subsection{Orthogonal averaging and the calibration example}

\begin{proof}[Proof of \paperref{Proposition}{prop:orthogonal_averaging}]
Let $\M^{-1}=\V\diag(\lambda_1,\ldots,\lambda_m)\V^T$ with $\V$ orthogonal. Fix $k$ and set $\Z=\V^T\U\A_k$. Let $\Z_J$ denote the submatrix of $\Z$ formed by the rows indexed by $J$.
By the Cauchy--Binet formula,
\begin{equation*}
    \Psi_{\A_k}(\U^T\M\U) = \sum_{J\subseteq[m], |J|=s} \det(\Z_J)^2\prod_{j\in J}\lambda_j.
\end{equation*}
Since the distribution of $\Z$ is invariant under row permutations, the squared minors have equal expectations. By Cauchy--Binet, their sum is $\det(\Z^T\Z)=\det(\A_k^T\A_k)=\Psi_{\A_k}(\I_m)$. Thus each has expectation $\Psi_{\A_k}(\I_m)/\binom{m}{s}$. Taking expectations and summing over $k$ gives the identity, since $\sum_{|J|=s}\prod_{j\in J}\lambda_j$ and $\Omega_s(\M)$ are both the coefficient of $t^s$ in $\det(\I_m+t\M^{-1})$. The characterization follows because an invariant criterion equals its orthogonal average and $\Omega_s$ is itself orthogonally invariant.
\end{proof}

\begin{proof}[Calculations for \paperref{Example}{ex:calibration}]
The five sample means independently estimate $\beta_0$ and $\beta_0+\beta_k$, $k\in \{1,2,3,4\}$. The transformation from these means to the intercept and four slope estimates has determinant one, so ordinary $D$-optimality maximizes $n_0\prod_{k=1}^4 n_k$ subject to $n_0+\sum_{k=1}^4 n_k=120$ and the lower bounds on the counts. Equal counts are clearly feasible and optimal. For line $k$, the estimated slope is the difference between the standard mean response and the blank mean response. The covariance matrix of the intercept and slope estimators is therefore
\begin{equation*}
  \sigma^2\begin{pmatrix}
       1/n_0&-1/n_0\\
       -1/n_0&1/n_0+1/n_k
  \end{pmatrix},
  \:\: \text{with determinant } \frac{\sigma^4}{n_0n_k}.
\end{equation*}
For fixed $n_0$, the sum of these determinants is minimized by $n_k=(120-n_0)/4$ for every $k$. Maximizing $n_0(120-n_0)$ then gives the stated allocation, which meets all bounds. The ratio of ellipse areas is $24/\sqrt{60\cdot15}=0.8$. The slope variance remains $\sigma^2/12$. The variance of the fitted mean at concentration $x$ is $\sigma^2[(1-x)^2/n_0+x^2/n_k]$. It falls from $\sigma^2/24$ to $\sigma^2/60$ at the blank and rises from $\sigma^2/24$ to $\sigma^2/15$ at a standard. The correlation between the two estimators is $-\sqrt{n_k/(n_0+n_k)}$, changing from $-1/\sqrt{2}$ to $-1/\sqrt{5}$.

\end{proof}

\subsection{Properties of compound \texorpdfstring{$D_A$}{D-A}-criteria}

\begin{proof}[Proof of \paperref{Proposition}{lem:CoDA_properties}]
Fix $\M\in\Sc^m_{++}$ and $\Delta\in\Sc^m$ and, for brevity, put $f(t):=\Psi_\Ac(\M+t\Delta)$ for $t$ near zero. Write $\M^{-1/2}\Delta\M^{-1/2}
=\V\diag(\lambda_1,\ldots,\lambda_m)\V^T$ and $\Z_k:=\V^T\M^{-1/2}\A_k$, where $\V$ is orthogonal. For each $J\subseteq[m]$ of size $s$, let $\Z_{k,J}$ consist
of the rows of $\Z_k$ indexed by $J$. Since
\[
  \A_k^T(\M+t\Delta)^{-1}\A_k = \Z_k^T\diag\bigl((1+t\lambda_1)^{-1},\ldots,
    (1+t\lambda_m)^{-1}\bigr)\Z_k,
\]
the Cauchy--Binet formula gives
\[
  f(t)=\sum_{|J|=s}c_J\prod_{j\in J}(1+t\lambda_j)^{-1},
  \qquad\text{where}\qquad
  c_J:=\sum_{k=1}^K\det(\Z_{k,J})^2.
\]
Set $a_J:=\sum_{j\in J}\lambda_j$ and $b_J:=\sum_{j\in J}\lambda_j^2$. Differentiating gives
\[
  f'(0)=-\sum_J c_Ja_J
  \qquad\text{and}\qquad
  f''(0)=\sum_J c_J(a_J^2+b_J),
\]
where the sums range over all $J\subseteq[m]$ of size $s$. We have
\[
  f''(0)\geq \left(1+\frac1s\right)\sum_J c_Ja_J^2
  \geq \left(1+\frac1s\right)\frac{f'(0)^2}{f(0)}.
\]
Both inequalities follow from Cauchy--Schwarz. For the first, we use $b_J\geq a_J^2/s$ for every $J$, and for the second, we use
\[
  \left(\sum_J c_Ja_J\right)^2
  \leq\left(\sum_J c_J\right)\left(\sum_J c_Ja_J^2\right)
\]
together with the identity $\sum_J c_J=f(0)$. Consequently,
\[
  (f^{-1/s})''(0)
  =-\frac{1}{s}f(0)^{-1/s-1}
  \left[f''(0)-\left(1+\frac1s\right)
  \frac{f'(0)^2}{f(0)}\right]
  \leq 0.
\]
Moreover, if $\Delta\succeq\0$, then all $\lambda_j$ are nonnegative, so $f'(0)\leq0$ and hence $(f^{-1/s})'(0)\geq0$. Since $\M$ and $\Delta$ were arbitrary and $\Phi_\Ac(\M+t\Delta)=f(t)^{-1/s}$, it follows that $\Phi_\Ac$ is concave and Loewner isotonic.

Since $\Phi_\Ac$ is positive and concave on $\Sc^m_{++}$, it is also logarithmically concave. The identities $\Psi_\Ac^p=\Phi_\Ac^{-sp}$ and $\log(\Psi_\Ac^p)=-sp\log\Phi_\Ac$ give the asserted monotonicity and logarithmic convexity or concavity properties. For $-1/s\leq p<0$, we have $0<-sp\leq1$, so $\Psi_\Ac^p$ is concave by composition with an increasing concave scalar function. Conversely, if $p<-1/s$, then for any fixed
$\M\in\Sc^m_{++}$ the function $t\mapsto\Psi_\Ac(t\M)^p=t^{-sp}\Psi_\Ac(\M)^p$, $t>0$,
is strictly convex since $-sp>1$. Thus $\Psi_\Ac^p$ cannot be concave.

For the proofs of \paperref{Lemmas}{lem:constant_segments} and~\ref{lem:quadratic_growth}, we also characterize the directions in which the second derivative vanishes. Specifically, we show that
\begin{equation}\label{eq:zero-curvature}
  \left.\frac{\mathrm d^2}{\mathrm dt^2}
  \Psi_\Ac(\M+t\Delta)\right|_{t=0}=0
  \quad\Longleftrightarrow\quad
  \Delta\M^{-1}\A_\circ=\0.
\end{equation}
Since all summands in the expression for $f''(0)$ are nonnegative, $f''(0)=0$ if and only if $\lambda_j=0$ for every $j$ belonging to some $J$ with $c_J>0$.

Now, an index $j$ belongs to such a set $J$ if and only if the $j$-th row of at least one of the matrices $\Z_k$ is nonzero. Indeed, $c_J>0$ means that $\Z_{k,J}$ is nonsingular
for some $k$, so all its rows are nonzero. Conversely, since $\Z_k$ has rank $s$, any nonzero row of $\Z_k$ can be extended to a basis of $\R^s$ using other rows of $\Z_k$.
The indices of these $s$ rows form a set $J$ with $c_J>0$. It follows that $f''(0)=0$ if and only if
\[
  \diag(\lambda_1,\ldots,\lambda_m)\Z_k
  =\V^T\M^{-1/2}\Delta\M^{-1}\A_k=\0
  \qquad\text{for every } k\in[K].
\]
Since $\V^T\M^{-1/2}$ is nonsingular and $\A_\circ=[\A_1\ \cdots\ \A_K]$, these equalities are equivalent to $\Delta\M^{-1}\A_\circ=\0$, proving \eqref{eq:zero-curvature}.
\end{proof}

\begin{proof}[Proof of \paperref{Lemma}{lem:constant_segments}]
Write $\M'=\M+\Delta$ with $\Delta\in\Sc^m$. Then $\M'\in\Lc_\M$ if and only if $\Delta$ annihilates the $r$-dimensional space $\Rn(\M^{-1}\A_\circ)$ in the sense that $\Delta\M^{-1}\A_\circ=\0$. In an orthonormal basis whose first $r$ vectors span this space, the first $r$ columns and, by symmetry, the first $r$ rows of $\Delta$ vanish. Thus, only the lower right symmetric block of order $m-r$ is free. Counting its independent entries gives the stated dimension.

The set $\Lc_\M\cap\Sc^m_{++}$ is clearly convex and contains $\M$. For every $\M'$ in this set, we have $(\M')^{-1}\A_\circ=\M^{-1}\A_\circ$, so all components of $\Psi_\Ac$ have the same values at $\M'$ and $\M$. Conversely, if $\Psi_\Ac$ is constant on the segment joining $\M$ and $\M'$, then \eqref{eq:zero-curvature} with $\Delta=\M'-\M$ gives $(\M'-\M)\M^{-1}\A_\circ=\0$. Thus, $\M'\in\Lc_\M$. Consequently, every convex subset of $\Sc^m_{++}$ containing $\M$ on which $\Psi_\Ac$ is constant is contained in $\Lc_\M\cap\Sc^m_{++}$.
\end{proof}

\begin{proof}[Proof of \paperref{Corollary}{cor:strict_convexity}]
By logarithmic convexity, any affine restriction of $\Psi_\Ac$ to a segment is constant. By \paperref{Lemma}{lem:constant_segments}, the equivalence classes are singletons if $r=m$, giving strict convexity. If $r<m$, then $\Lc_\M$ has positive dimension for every $\M\in\Sc^m_{++}$. Every neighbourhood of $\M$ therefore contains a nontrivial segment through $\M$ on which $\Psi_\Ac$ is constant.
\end{proof}

\begin{proof}[Proof of \paperref{Lemma}{lem:CoDA_gradient1}]
Differentiating the logarithm of \eqref{eq:intro_DA} in the direction $\Hb\in\Sc^m$ gives
\begin{align*}
    \left.\frac{d}{dt}\log\Psi_\A(\M+t\Hb)\right|_{t=0}
    =-\tr\left((\A^T\M^{-1}\A)^{-1} \A^T\M^{-1}\Hb\M^{-1}\A\right)
    =-\langle\T_\A(\M),\Hb\rangle,
\end{align*}
where the second equality follows from the cyclicity of the trace. Thus, $\nabla\log\Psi_\A(\M)=-\T_\A(\M)$ and $\nabla\Psi_\A(\M)=-\Psi_\A(\M)\,\T_\A(\M)$. See also the alternate proof of Theorem~7.19 in \cite{pukelsheim}, p.~179. Summing over the individual criteria yields \eqref{eq:gradbasic}.

Set $\Z:=\M^{-1/2}\A$ and $\Pb:=\Z(\Z^T\Z)^{-1}\Z^T$. Since $\Pb$ is the orthogonal projector onto $\Rn(\Z)$, we have $\0\preceq\Pb\preceq\I_m$. Thus $\T_\A(\M)=\M^{-1/2}\Pb\M^{-1/2}$ satisfies $\0\preceq\T_\A(\M)\preceq\M^{-1}$, and $\Rn(\T_\A(\M))=\M^{-1/2}\Rn(\Z)=\Rn(\M^{-1}\A)$. Applying these bounds to each term in \eqref{eq:gradbasic} yields the stated Loewner bounds on the negative gradient. Since the coefficients $\Psi_{\A_k}(\M)$ are positive and the range of a sum of positive semidefinite matrices is the sum of their ranges, we also obtain
\begin{equation}\label{eq:gradrange}
    \Rn(\nabla\Psi_\Ac(\M))=\Rn(\M^{-1}\A_{\circ}).
\end{equation}
Hence $\rank(\nabla\Psi_\Ac(\M))=\rank(\A_{\circ})=r$.

Finally, let $\M'\in\Lc_\M\cap\Sc^m_{++}$. Then $(\M')^{-1}\A_k=\M^{-1}\A_k$ for every $k\in[K]$. Consequently, both $\Psi_{\A_k}$ and $\T_{\A_k}$ take the same values at $\M'$ and $\M$ for every $k\in[K]$. The assertion concerning the constancy of the gradient now follows from \eqref{eq:gradbasic}.
\end{proof}

\begin{proof}[Proof of \paperref{Lemma}{lem:matdiff}]
Since $(\M^{-1/2}\A)^T(\M^{1/2}\Cb)=\A^T\Cb=\0$, the spaces $\Rn(\M^{-1/2}\A)$ and $\Rn(\M^{1/2}\Cb)$ are orthogonal. Their dimensions are $s$ and $m-s$, respectively, so they are orthogonal complements. Hence their orthogonal projectors sum to $\I_m$, giving
\begin{equation*}
    \M^{-1/2}\A(\A^T\M^{-1}\A)^{-1}\A^T\M^{-1/2}
    +\M^{1/2}\Cb(\Cb^T\M\Cb)^{-1}\Cb^T\M^{1/2} = \I_m.
\end{equation*}
Premultiplying and postmultiplying by $\M^{-1/2}$ yields \eqref{eq:TSidentity}.
\end{proof}

\begin{proof}[Proof of \paperref{Lemma}{lem:DA_complement}]
By \paperref{Lemmas}{lem:CoDA_gradient1} and~\ref{lem:matdiff},
\begin{align*}
    \nabla\log\bigl(\Psi_\A(\M)\det(\M)\bigr) = -\T_\A(\M)+\M^{-1} = \Sb_\A(\M) = \nabla\log\det(\Cb^T\M\Cb).
\end{align*}
Consequently, $\Psi_\A(\M)\det(\M)/\det(\Cb^T\M\Cb)$ is constant on $\Sc^m_{++}$. Evaluating it at $\M=\I_m$ gives \eqref{eq:DA_complement}.
\end{proof}

\begin{proof}[Proof of \paperref{Theorem}{thm:quadrat}]
Write $\Delta=\f_i\f_i^T-\f_j\f_j^T=\G\J\G^T$, where $\G:=[\f_i\ \f_j]$ and $\J:=\diag(1,-1)$.
For any $\X\in\Sc^m$ denote the diagonal elements of the $2 \times 2$ symmetric matrix $\G^T\X\G$ by $a$ and $c$, and the off-diagonal element by $b$. By Sylvester's determinant identity
$\det(\I_m+\U\V)=\det(\I_n+\V\U)$ for $\U\in\R^{m\times n}$ and $\V\in\R^{n\times m}$, we have
\begin{align*}
    \det(\I_m+\alpha\X\Delta) = \det(\I_2+\alpha\J\G^T\X\G) = 1+(a-c)\alpha+(b^2-ac)\alpha^2.
\end{align*}
Substituting the expansions for $\X=\M^{-1}$ and $\X=\Sb_{\A_k}(\M)$ into \eqref{eq:linecut_det}, summing over $k$ and applying the notation \eqref{eq:vsandps} gives \eqref{eq:Malphar3}. Next, the denominator equals $\det(\M_\alpha)/\det(\M)>0$, and positivity of the numerator follows from \eqref{eq:Malphar3} and the positivity of $\Psi_\Ac$. Finally, since $\0\preceq\Sb_{\A_k}(\M)\preceq\M^{-1}$, we have $\0 \preceq \G^T\Sb_{\A_k}(\M)\G \preceq \G^T\M^{-1}\G$. Loewner isotonicity of the determinant therefore gives
\begin{equation*}
    0 \leq \det(\G^T\Sb_{\A_k}(\M)\G) \leq\det(\G^T\M^{-1}\G)=-\delta.
\end{equation*}
Taking the weighted average with weights $p_k$ and reversing signs yields $\delta\leq\tilde{\delta}\leq0$.
\end{proof}

\begin{proof}[Proof of \paperref{Lemma}{lem:optrat}]
The lemma is clearly elementary; we outline a short proof. Direct differentiation gives $r'(x)=q(x)p_2^{-2}(x)$. Since $r'$ is nondecreasing and $r'(0)=C$, the conclusion under \eqref{eq:nullcond} and the two endpoint tests follow immediately.

Suppose now that \eqref{eq:nullcond} fails and $q(\ell)<0<q(u)$. Since $q$ has degree at most two, it has a unique root $x^*$ in $(\ell,u)$, at which it changes sign from negative to positive.
Thus, $x^*$ is the unique minimizer of $r$ and
\begin{equation*}
    q'(x^*)=2Ax^*+B=\sqrt{B^2-4AC}>0.
\end{equation*}
Moreover, $q(0)=C\neq0$, so $x^*$ and $C$ have opposite signs. Using $q(x^*)=0$, we obtain
\begin{equation*}
    B+\sqrt{B^2-4AC} = 2(Ax^*+B) = -\frac{2C}{x^*} > 0,
\end{equation*}
which proves the remaining assertions.
\end{proof}

\subsection{Compound \texorpdfstring{$D_A$}{D-A}-optimal designs}

\begin{proof}[Proof of \paperref{Lemma}{lem:sensitivities}]
The information matrix along the segment in \eqref{eq:sens_def} is $\M+t(\Hb_i-\M)$. For the $k$th component, the chain rule therefore gives
\[
  d_i^{(k)}=s+\langle\T_{\A_k}(\M),\Hb_i-\M\rangle
           =\langle\T_{\A_k}(\M),\Hb_i\rangle,
\]
where the second equality follows from $\tr(\T_{\A_k}(\M)\M)=s$. Since $\T_{\A_k}(\M)$ is positive semidefinite of rank $s$ and $\Hb_i$ is positive definite, the matrix $\Hb_i^{1/2}\T_{\A_k}(\M)\Hb_i^{1/2}$ is also positive semidefinite of rank $s$. Its trace is $d_i^{(k)}$, so $d_i^{(k)}>0$. Taking the weighted mean gives $\sum_i w_i d_i^{(k)}=\langle\T_{\A_k}(\M),\M\rangle=s$.

By \eqref{eq:intro_CoDA}, the derivative in \eqref{eq:sens_def} is the sum of the corresponding derivatives of the individual components $\Psi_{\A_k}$. Hence, by the definition of the
partial sensitivities, $d_i-s = \sum_{k=1}^K p_k(d_i^{(k)}-s)$. Since $\sum_k p_k=1$, we obtain $d_i=\sum_k p_kd_i^{(k)}$. The logarithmic gradient formula then follows from \eqref{eq:gradbasic}. Positivity and the weighted mean identity carry over to $d_i$, giving \eqref{eq:sens_balance} and hence \eqref{eq:sens_separation}.

Finally, by \eqref{eq:gradalter} and \eqref{eq:vsandps},
\[
  d_i=-\langle\nabla\log\Psi_\Ac(\M),\B\rangle
       +v_{ii}-\sum_k p_k v_{ii}^{(k)}.
\]
The first term is independent of $i$. Taking the weighted mean shows that it equals $s-\sum_j w_j\rho_j$, which proves \eqref{eq:di} and the assertion about differences.
\end{proof}

\begin{proof}[Proof of \paperref{Theorem}{thm:effbnd}]
Let $\M=\M(\w)$ and $\M^*=\M(\w^*)$. Since $\Phi_\Ac=\Psi_\Ac^{-1/s}$, the chain rule gives
\[
  \nabla\Phi_\Ac(\M)
  =-\frac{\Phi_\Ac(\M)}{s\Psi_\Ac(\M)}\nabla\Psi_\Ac(\M)
  =-\frac{1}{s}\Phi_\Ac(\M)\nabla\log\Psi_\Ac(\M).
\]
Consequently, by \eqref{eq:varfun}, $\langle\nabla\Phi_\Ac(\M),\Hb_i\rangle = \frac{1}{s}\Phi_\Ac(\M)d_i$ for any $i\in[N]$. Since $\M=\sum_i w_i\Hb_i$ and $\M^*=\sum_i w_i^*\Hb_i$, taking the weighted sums of these identities with weights $w_i$ and $w_i^*$, respectively, gives
\begin{align*}
  \langle\nabla\Phi_\Ac(\M),\M\rangle
  &=\frac{1}{s}\Phi_\Ac(\M)\sum_i w_i d_i
    =\Phi_\Ac(\M),\\
  \langle\nabla\Phi_\Ac(\M),\M^*\rangle
  &=\frac{1}{s}\Phi_\Ac(\M)\sum_i w_i^*d_i,
\end{align*}
where we used \eqref{eq:sens_balance} in the first line. By concavity of $\Phi_\Ac$, we therefore obtain
\begin{align*}
  \Phi_\Ac(\M^*)
  &\leq \Phi_\Ac(\M) + \langle\nabla\Phi_\Ac(\M),\M^*-\M\rangle = \langle\nabla\Phi_\Ac(\M),\M^*\rangle\\
  &=\frac{1}{s}\Phi_\Ac(\M)\sum_{i=1}^N w_i^*d_i \leq \frac{1}{s}\Phi_\Ac(\M)\max_{i\in[N]}d_i.
\end{align*}
Dividing by $\Phi_\Ac(\M)$ and recalling that $\mathrm{eff}(\w)=\Phi_\Ac(\M)/\Phi_\Ac(\M^*)$ proves \eqref{eq:effbnd}. If $\w$ is optimal, the derivatives in \eqref{eq:sens_def} are nonnegative, so $d_i\leq s$ for every $i$. Thus $\max_i d_i=s$ by \eqref{eq:sens_separation}.
\end{proof}

\begin{proof}[Proof of \paperref{Lemma}{lem:sens_equivalence}]
If $\M(\w)\sim_{\A_\circ}\M(\ub)$, then $\Psi_\Ac$ and its gradient agree at the two matrices by \paperref{Lemmas}{lem:constant_segments} and~\ref{lem:CoDA_gradient1}. Hence $\db(\w)=\db(\ub)$ by \eqref{eq:varfun}. Conversely, let $\db(\w)=\db(\ub)$. Set $\w_t=(1-t)\w+t\ub$ and $g(t)=\log\Psi_\Ac(\M(\w_t))$ for $0\leq t\leq1$. By \eqref{eq:varfun}, $g'(t)=(\w-\ub)^T\db(\w_t)$. The balance identity \eqref{eq:sens_balance} therefore gives $g'(0)=(\w-\ub)^T\db(\w)=(\w-\ub)^T\db(\ub)=g'(1)=0$. Since $g$ is convex, it is constant on $[0,1]$. Thus \paperref{Lemma}{lem:constant_segments} gives $\M(\w)\sim_{\A_\circ}\M(\ub)$.
\end{proof}

\begin{proof}[Proof of \paperref{Theorem}{thm:optimal-polytope}]
By convexity, $\w$ is optimal if and only if $\Psi_\Ac$ is constant on the segment joining $\M^*$ and $\M(\w)$. By \paperref{Lemma}{lem:constant_segments}, this is equivalent to $\M(\w)\sim_{\A_\circ}\M^*$, which gives both descriptions of $\Wbb^*$ by \paperref{Lemma}{lem:sens_equivalence} and the definition of $\sim_{\A_\circ}$. The second description expresses $\Wbb^*$ as the intersection of the simplex with an affine subspace. Finally, the defining equations are equivalent to $\M(\w)^{-1}\A_\circ=(\M^*)^{-1}\A_\circ$. If $r=m$, the columns of $\A_\circ$ span $\R^m$, so $\M(\w)=\M^*$.
\end{proof}

\begin{proof}[Proof of \paperref{Proposition}{lem:optimal-support}]
By \paperref{Theorem}{thm:optimal-polytope}, a design $\w\in\Wbb$ is optimal if and only if
$\M(\w)(\M^*)^{-1}\A_\circ=\A_\circ$, or, equivalently, $(\M(\w)-\M^*)(\M^*)^{-1}\A_\circ=\0$. Thus, $\w$ is optimal if and only if $\M(\w)-\M^*$ annihilates the column space of $(\M^*)^{-1}\A_\circ$. Since $\Rn(\G)=\Rn((\M^*)^{-1}\A_\circ)$, this is equivalent to
$(\M(\w)-\M^*)\G=\0$. Therefore, as $\M(\w)=\sum_{i=1}^N w_i\Hb_i$, we obtain
\begin{equation}\label{eq:optimal-polytope-G}
    \Wbb^*=\left\{\w\in\Wbb:
    \sum_{i=1}^N w_i\Hb_i\G=\M^*\G\right\}.
\end{equation}
Set $J:=S(\w^*)$. Suppose that the matrices $\Hb_i\G$, $i\in J$, are linearly dependent. Then there exists a nonzero vector $\hb\in\R^N$, supported on $J$, such that
$\sum_{i\in J}h_i\Hb_i\G=\0$. By \eqref{eq:varfun} and the support property in \paperref{Corollary}{eq:equivalence},
$\tr(\Hb_i\G)=s$ for every $i\in J$. Taking traces therefore gives $\sum_{i\in J}h_i=0$.
Thus, for sufficiently small $\varepsilon>0$, both $\w^*\pm\varepsilon\hb$ belong to $\Wbb^*$ by \eqref{eq:optimal-polytope-G}, so $\w^*$ is not a vertex.

Conversely, if $\w^*$ is not a vertex of $\Wbb^*$, it is the midpoint of two distinct optimal designs $\ub$ and $\vb$. Since $u_i,v_i\geq0$ and $w_i^*=(u_i+v_i)/2$, we have
$u_i=v_i=0$ for every $i\notin J$. By \eqref{eq:optimal-polytope-G},
\[
    \sum_{i\in J}u_i\Hb_i\G = \M^*\G = \sum_{i\in J}v_i\Hb_i\G.
\]
Subtracting the two sums gives $\sum_{i\in J}(u_i-v_i)\Hb_i\G=\0$. Since $\ub\neq\vb$, at least one of the coefficients $u_i-v_i$ is nonzero, proving that the matrices $\Hb_i\G$, $i\in J$, are linearly dependent.

To establish the bound on the support size, consider the linear map $\Delta\mapsto\Delta\G$ from $\Sc^m$ to $\R^{m\times m}$. Recall that $\Rn(\G)=\Rn((\M^*)^{-1}\A_\circ)$. Hence, $\Delta\G=\0$ is equivalent to $\Delta(\M^*)^{-1}\A_\circ=\0$, which is in turn equivalent to $\M^*+\Delta\in\Lc_{\M^*}$ by definition of $\Lc_{\M^*}$. Thus, the kernel of this map is the linear space $\Lc_{\M^*}-\M^*$, whose dimension is $(m-r)(m-r+1)/2$ by \paperref{Lemma}{lem:constant_segments}. Since the dimension of $\Sc^m$ is $m(m+1)/2$, the rank--nullity theorem gives the dimension of the image of this map as
\[
    \frac{m(m+1)}{2}-\frac{(m-r)(m-r+1)}{2}
    =\frac{r(2m-r+1)}{2}=q.
\]

All matrices $\Hb_i\G$, $i\in[N]$, belong to this $q$-dimensional linear space. Consequently, at most $q$ of them can be linearly independent. By the characterization of vertices proved above, every vertex of $\Wbb^*$ therefore has at most $q$ support points. Finally, since $\Wbb^*$ is
a nonempty polytope, it has at least one vertex, which proves the existence assertion.
\end{proof}

\begin{proof}[Proof of \paperref{Lemma}{lem:quadratic_growth}]
Write $F(\w):=\Psi_\Ac(\M(\w))$. Suppose that \eqref{eq:quadratic_growth} fails. Then there exist suboptimal designs $\w_n$ and nearest optimal designs $\ub_n$ such that
\[
    \frac{F(\w_n)-\Psi_\Ac^*}{a_n^2}\longrightarrow0, \:\: a_n:=\|\w_n-\ub_n\|>0.
\]
Since $a_n$ is bounded, $F(\w_n)\to\Psi_\Ac^*$. Hence every accumulation point of $\w_n$ is optimal and, by compactness, $a_n\to0$. Passing to a subsequence, we may assume that
\[
    \ub_n\longrightarrow\ub\in\Wbb^*, \:\: \z_n:=\frac{\w_n-\ub_n}{a_n}\longrightarrow\z,
    \:\: \|\z\|=1, \:\: \sum_{i=1}^N z_i=0.
\]

By Taylor's theorem, for some $\x_n$ on the segment joining $\ub_n$ and $\w_n$,
\[
    \frac{F(\w_n)-\Psi_\Ac^*}{a_n^2}
    =\frac{\nabla F(\ub_n)^T\z_n}{a_n}
     +\frac12\z_n^T\nabla^2 F(\x_n)\z_n.
\]
The first term is nonnegative by optimality of $\ub_n$ and the second by convexity of $F$. Thus both tend to zero. Since $\x_n\to\ub$ and $F$ is smooth on a neighbourhood of $\Wbb$, we obtain $\z^T\nabla^2 F(\ub)\z=0$.

Set $\Delta:=\sum_{i=1}^N z_i\f_i\f_i^T$. Since $F(\ub+t\z)=\Psi_\Ac(\M(\ub)+t\Delta)$ for $t$ near zero, \eqref{eq:zero-curvature} gives $\Delta\M(\ub)^{-1}\A_\circ=\0$. By \paperref{Theorem}{thm:optimal-polytope}, the matrix $\M(\ub)^{-1}\A_\circ$ is common to all optimal designs. Consequently,
\[
    \M(\ub_n+t\z)\M(\ub_n)^{-1}\A_\circ
    =(\M(\ub_n)+t\Delta)\M(\ub_n)^{-1}\A_\circ
    =\A_\circ.
\]
Thus, by the same theorem, moving from $\ub_n$ in direction $\z$ preserves optimality as long as the resulting design is feasible.

For each $i$ with $z_i<0$, we have $z_{n,i}<0$ and hence $u_{n,i}>w_{n,i}\geq0$ for all sufficiently large $n$. Since $\sum_i z_i=0$, for each such $n$ the design $\ub_n+t\z$ is feasible, and therefore optimal, for all sufficiently small $t>0$. As $\ub_n$ is a nearest optimal design to $\w_n$, we must have
\[
    0\leq\left.\frac{\mathrm d}{\mathrm dt}
    \|\w_n-(\ub_n+t\z)\|^2\right|_{t=0+}
    =-2a_n\z_n^T\z.
\]
This contradicts $\z_n^T\z\to\|\z\|^2=1$.
\end{proof}

\subsection{Convergence of BEX}\label{app:conv}

For brevity, throughout this subsection we write $F(\w):=\Psi_\Ac(\M(\w))$ and $F_*:=\Psi_\Ac^*$.

\begin{proof}[Proof of \paperref{Theorem}{thm:BEX_convergence}]
\emph{Vanishing changes in sensitivities.}
Monotonicity of the algorithm clearly implies that for any ordering of the pairs, the criterion values are nonincreasing and converge to some $F_\infty\geq F_*$. Let $\x_n$ and $\y_n$ denote the designs immediately before and after processing the $n$th pair of design points, respectively. We count a skipped pair or a repetition of an optimal design as an unchanged step. By pairwise optimality of $\y_n$ for the pair just processed and convexity of $F$,
\begin{equation}\label{eq:bounds_F}
    F(\y_n)\leq F(\w)\leq F(\x_n)
    \qquad\text{for every }\w\in[\x_n,\y_n].
\end{equation}
For an unchanged step the inequalities are trivial. Since both $F(\y_n)$ and $F(\x_n)$ converge to $F_\infty$, inequalities \eqref{eq:bounds_F} and continuity imply that $F$ is constant on $[\x,\y]$ for every accumulation point $(\x,\y)$ of $(\x_n,\y_n)$. \paperref{Lemmas}{lem:constant_segments} and~\ref{lem:sens_equivalence} give $\M(\x)\sim_{\A_\circ}\M(\y)$ and hence $\db(\x)=\db(\y)$. By compactness and continuity,
\begin{equation}\label{eq:BEX_sens_change}
    \|\db(\y_n)-\db(\x_n)\|\longrightarrow0.
\end{equation}
An important consequence of \eqref{eq:BEX_sens_change} is that, sufficiently late in the computation, the sensitivity vector changes arbitrarily little over any fixed number of consecutive batches. Indeed, consider a block of $b$ consecutive batches, where $b$ is fixed. Since each batch contains at most $H:=n_sn_a$ pairs, the entire block contains at most $bH$ pairs. By the triangle inequality, the norm of the difference between the sensitivity vectors of any two designs encountered within the block is bounded by $bH$ times the largest norm of an individual change in the sensitivity vector within the block. By \eqref{eq:BEX_sens_change}, this bound tends to zero as
the starting batch index tends to infinity.

It suffices to prove that $F_\infty=F_*$. Indeed, all accumulation points are then optimal, so compactness, continuity and \paperref{Theorem}{thm:optimal-polytope} give \eqref{eq:BEX_conv_conclusion}.
Since $\max_i d_i^*=s$ by \paperref{Corollary}{eq:equivalence}, the efficiency bound and hence the efficiency tend to one.

\emph{Convergence under favourable orderings.}
An exchange may restore a weight eliminated by an earlier exchange. To control this possibility, let $S$ be the support index set at the start of a batch and let $i_0$ be the smallest index in $T^+$ attaining the maximum sensitivity. Call an ordering \emph{favourable} if it processes the pairs $(j,i)$ in three successive groups according to their original second index,
\[
   i\in S\setminus\{i_0\}, \:\: i=i_0, \:\: i\notin S\cup\{i_0\}.
\]
Within each group the order is arbitrary. We count any batch starting at an optimal design as favourable.

Partition the sequence into blocks of $q:=\lceil N/n_s\rceil$ consecutive batches. Call a block favourable if all its batches are favourably ordered. We show that $F_\infty=F_*$ whenever infinitely many blocks are favourable.

Choose a subsequence of favourable blocks whose initial designs converge to some $\bar{\w}$. By continuity, the sensitivity vectors at the beginnings of these blocks converge to
$\bar{\db}:=\db(\bar{\w})$. Since each block consists of a fixed number $q$ of batches, the preceding observation implies that the sensitivity vectors of all intermediate designs
within these blocks converge uniformly to $\bar{\db}$. Suppose that $F_\infty>F_*$. Since $F(\bar{\w})=F_\infty$, $I:=\{i\in[N]:\bar d_i>s\}$ is nonempty by \paperref{Corollary}{eq:equivalence} (the equivalence theorem) and is a proper subset of $[N]$ by \eqref{eq:sens_balance}. Throughout any sufficiently late block of the subsequence,
\[
    \min_{i\in I}d_i(\w) > \max\bigl\{s,\max_{j\notin I}d_j(\w)\bigr\}.
\]
In particular, this separation holds immediately after each pair is processed. If exactly one index of the pair belongs to $I$, the point outside $I$ must then have zero weight by pairwise optimality.

Consider any batch in such a block. We have $i_0\in I$. The first group involves only indices in $S$. The second pairs every $j\in S^-\setminus I$ with $i_0$, leaving $j$ with zero weight. The support index set is now contained in $I\cup(S\setminus S^-)$. The third group preserves this inclusion. Indeed, it involves no index in $S\setminus S^-$, so any pair with both indices outside $I$ has zero combined weight, and a pair with just one index in $I$ retains all its weight there.

Since $S^-$ indexes the least sensitive support points, the support index set $S'$ at the end of the batch satisfies
\[
    |S'\setminus I|\leq |S\setminus I|-|S^-\setminus I|
        =\max\{0,|S\setminus I|-n_s\}.
\]
After $q$ batches the support index set is contained in $I$, contradicting $\sum_i w_i d_i(\w)=s$ since all sensitivities on $I$ exceed $s$. Thus $F_\infty=F_*$. In particular, ordering every batch
favourably, with a fixed order within each group, gives a deterministic ordering rule that guarantees convergence.

\emph{Random ordering.}
Under conditionally uniform ordering, each batch has conditional probability at least $1/H!$ of being favourably ordered. By successive conditioning, the probability that a block is favourable, given the past, is at least $p:=(H!)^{-q}$. Starting at any fixed block, the probability that none of the next $h$ blocks is favourable is at most $(1-p)^h$. Letting $h\to\infty$ shows that almost surely there is a favourable block after every fixed block. Hence, almost surely, infinitely many blocks are favourable.
\end{proof}

\begin{proof}[Proof of \paperref{Proposition}{prop:BEX_rate}]
Write $h(\w):=F(\w)-F_*$. Fix a suboptimal design $\w$ at the beginning of a batch, and let $\ub$ be a nearest optimal design. For each $j\in[N]$, let $b_j:=\max\{w_j-u_j,0\}$ be the excess weight at $x_j$ relative to $\ub$. By \paperref{Lemma}{lem:quadratic_growth},
\begin{equation}\label{eq:BEX_excess_weights}
    \sum_{j=1}^N b_j^2
    \leq\|\w-\ub\|^2
    =\operatorname{dist}(\w,\Wbb^*)^2
    \leq\frac{h(\w)}{\mu}.
\end{equation}

Choose $i\in T^+$ with $d_i=\max_{j\in[N]}d_j$, where $d_j=d_j(\w)$, and set $\M:=\M(\w)$. Recall that
\[
    \nabla\Psi_\Ac(\M) = \Psi_\Ac(\M)\nabla\log\Psi_\Ac(\M) = F(\w)\nabla\log\Psi_\Ac(\M).
\]
Consequently, by \eqref{eq:varfun},
\[
    \langle\nabla\Psi_\Ac(\M),\Hb_j\rangle = F(\w)\langle\nabla\log\Psi_\Ac(\M),\Hb_j\rangle = -F(\w)d_j
\]
for every $j\in[N]$. By convexity of $F$, the chain rule and the identity
$\M(\w)-\M(\ub)=\sum_j(w_j-u_j)\Hb_j$, we therefore obtain
\begin{align*}
    h(\w) &\leq \nabla F(\w)^T(\w-\ub) =\langle\nabla\Psi_\Ac(\M),\M(\w)-\M(\ub)\rangle\\
          &=\sum_{j=1}^N(w_j-u_j) \langle\nabla\Psi_\Ac(\M),\Hb_j\rangle =-F(\w)\sum_{j=1}^N(w_j-u_j)d_j\\
          &=F(\w)\sum_{j=1}^N(w_j-u_j)(d_i-d_j) \leq F(\w)\sum_{j=1}^N b_j(d_i-d_j).
\end{align*}
Here the last equality follows from $\sum_j(w_j-u_j)=0$, and the last inequality follows from $w_j-u_j\leq b_j$ and $d_i-d_j\geq0$ for every $j\in[N]$.

Since $\B\succ\0$, $F$ is smooth on a neighbourhood of the compact simplex $\Wbb$. Its Hessian is therefore bounded on $\Wbb$, so $\nabla F$ has a Lipschitz constant $L>0$ there. Set $\theta:=\min\{1,\mu/(2L)\}$. For each $j\ne i$ with $b_j>0$, let $R_j$ denote the decrease in $F$ if $(j,i)$ is processed first. Since $\theta b_j\leq w_j$, a transfer of $\theta b_j$ from $x_j$ to $x_i$ is feasible. By exact minimization, the Lipschitz bound and $\|\e_i-\e_j\|^2=2$, we have
\begin{align*}
    R_j \geq F(\w)-F\bigl(\w+\theta b_j(\e_i-\e_j)\bigr) \geq\theta b_j F(\w)(d_i-d_j)-L\theta^2 b_j^2.
\end{align*}
Since the term with $j=i$ vanishes in $\sum_j b_j(d_i-d_j)$, summing over these $j$ and using the bound on $h(\w)$ together with \eqref{eq:BEX_excess_weights} gives
\[
    \sum_{j\ne i:\,b_j>0} R_j
    \geq\theta h(\w)-L\theta^2\frac{h(\w)}{\mu}
    \geq\frac{\theta}{2}h(\w).
\]

Since $n_s=N$ and $b_j>0$ implies $w_j>0$, all these pairs belong to the batch. Conditional on the information available before the permutation, each has probability $1/|\mathcal P|$ of being processed first. Subsequent exchanges cannot increase $F$, so the conditional expected decrease over the batch is at least
\[
    \frac{1}{|\mathcal P|}\sum_{j\ne i:\,b_j>0} R_j
    \geq\frac{\theta}{2N\min\{n_a,N\}}h(\w).
\]
Thus the conditional expected gap after the batch is at most $\kappa h(\w)$, where $\kappa:=1-\theta/(2N\min\{n_a,N\})$. This also holds at optimality. Taking expectations and iterating proves the assertion.
\end{proof}

\begin{proof}[Proof of \paperref{Corollaries}{cor:BEX_finite_termination} and~\ref{cor:standardD}]
Since $\eta<1$, \eqref{eq:BEX_conv_certificate} implies almost-sure finite termination. The efficiency guarantee follows from \paperref{Theorem}{thm:effbnd}. For standard $D$-optimality, take $\A=\I_m$. The proofs of \paperref{Theorem}{thm:BEX_convergence} and \paperref{Proposition}{prop:BEX_rate} apply unchanged, since all the properties used therein, including the quadratic growth condition of \paperref{Lemma}{lem:quadratic_growth}, remain valid for $s=m$. Since $r=m$, the optimal information matrix is unique by \paperref{Theorem}{thm:optimal-polytope}. Almost-sure convergence to this matrix follows from \eqref{eq:BEX_conv_conclusion} and continuity of $\M(\w)$.
\end{proof}

\subsection{Singular or zero prior information}\label{app:regularization}

The extension of $\Phi_\Ac$ to $\Sc^m_+$ in \paperref{Section}{ssec:regularization} satisfies
\[
    \Phi_\Ac(\M)=\lim_{\varepsilon\downarrow0}\Phi_\Ac(\M+\varepsilon\I_m)
                =\inf_{\varepsilon>0}\Phi_\Ac(\M+\varepsilon\I_m)
\]
by Loewner isotonicity. As an infimum of continuous functions, it is upper semicontinuous. Passing to the limit preserves concavity, Loewner isotonicity and positive homogeneity of degree one. Thus the extension is an information function in the sense of Definition~5.8 of \cite{pukelsheim}.

If $\Rn(\A_\circ)\subseteq\Rn(\M)$, spectral decomposition gives
$\A_k^T(\M+\varepsilon\I_m)^{-1}\A_k\to\A_k^T\M^+\A_k\succ\0$
for every $k$, where $\M^+$ is the Moore--Penrose inverse. Otherwise,
for some $k$ a column of $\A_k$ has a nonzero projection onto the kernel
of $\M$. Hence the largest eigenvalue of $\A_k^T(\M+\varepsilon\I_m)^{-1}\A_k$
tends to infinity, while all its eigenvalues stay bounded away from zero
since, for $0<\varepsilon\leq1$,
\[
    \A_k^T(\M+\varepsilon\I_m)^{-1}\A_k
    \succeq\A_k^T(\M+\I_m)^{-1}\A_k\succ\0.
\]
Thus $\Phi_\Ac(\M)>0$ precisely when $\Rn(\A_\circ)\subseteq\Rn(\M)$.
Since $\Rn(\M_0(\w))\subseteq\Rn(\B_0+\F\F^T)$ for every design,
with equality for the uniform design, the maximum in the definition
of $\mathrm{eff}_0$ is positive precisely when the targets are jointly estimable.

\begin{proof}[Proof of \paperref{Corollary}{cor:regularized-bex}]
Write $\M(\z):=\M_{\B,\F}(\z)$. Since $\M_0(\ub)=a\M(\w)$ and $\M(\z)\succeq\M_0(\z)$ for every $\z\in\Wbb$, positive homogeneity and Loewner isotonicity of $\Phi_\Ac$ give
\[
    \mathrm{eff}_0(\ub)
    =\frac{a\Phi_\Ac(\M(\w))}
          {\max_{\z\in\Wbb}\Phi_\Ac(\M_0(\z))}
    \geq\frac{a\Phi_\Ac(\M(\w))}
             {\max_{\z\in\Wbb}\Phi_\Ac(\M(\z))}
    =a\,\mathrm{eff}(\w).
\]
By \paperref{Corollary}{cor:BEX_finite_termination}, BEX terminates almost surely with $\mathrm{eff}(\w)\geq a$, so $\mathrm{eff}_0(\ub)\geq a^2=\eta$. If the reduced dimension equals $s$, the criterion is a positive multiple of the standard $D$-criterion, and the same conclusion follows from \paperref{Corollary}{cor:standardD}.
\end{proof}

%%%%%%%%%%%%%%%%%%%%%%%%%%%%%%%%%%%%%%%%%%%%%%%%%%%%%%%%%%%%%%%%%%%%%%%%%
% Supplementary material. Separate counters and PDF destinations keep the
% references to this part independent of numbering in the main manuscript.
%%%%%%%%%%%%%%%%%%%%%%%%%%%%%%%%%%%%%%%%%%%%%%%%%%%%%%%%%%%%%%%%%%%%%%%%%
\clearpage
\setcounter{page}{1}
\renewcommand{\thepage}{S\arabic{page}}
\setcounter{section}{0}
\renewcommand{\thesection}{S\arabic{section}}
\renewcommand{\theHsection}{supp.\arabic{section}}
\setcounter{table}{0}
\renewcommand{\thetable}{S\arabic{table}}
\providecommand{\theHtable}{}
\renewcommand{\theHtable}{supp.\arabic{table}}
\pdfbookmark[0]{Supplementary material}{supplement}
\begin{center}
  {\large Supplement to \emph{Compound Determinant Criteria for Optimal Experimental Design}}\par
  \medskip
  Radoslav Harman
\end{center}

\section{Why the ordering of pairs matters for convergence}\label{sec:ordering}

We give an example in which BEX processes all ten unordered pairs of five candidate points in every batch. The loss strictly decreases from batch to batch, yet the efficiency never exceeds $75\%$. The idea is to move half of the design weight back and forth between points $4$ and $5$. Whenever BEX processes a pair joining one of these points to one of the first three, the point in $\{4,5\}$ has zero weight.

\paragraph{Construction.}
Consider $c$-optimality with $\cb=\e_1$ in dimension $m=3$. Take
\[
    \B=\I_3,\qquad
    \F=\begin{pmatrix}
        1&1&1&0&0\\
        0&1&0&1&0\\
        0&0&1&0&1
    \end{pmatrix},\qquad
    \w^{(0)}=\left(\frac14,\frac18,\frac18,\frac12,0\right)^T.
\]
Run BEX in exact arithmetic without the stopping condition, with $n_s=n_a=N=5$ and the ordering specified below. We write $ij$ for the ordered pair $(i,j)$. Both orientations permit a transfer in either direction.

\paragraph{Pairwise optimality.}
For a design $\w$, write $\M=\M(\w)$ and $\ell=\cb^T\M^{-1}\cb$. Set
\[
    g_1=\frac{w_2}{1+w_2+w_4},\qquad
    g_2=\frac{w_3}{1+w_3+w_5}.
\]
Solving $\M\ub=\cb$ gives
\[
    \M^{-1}\cb=\ell(1,-g_1,-g_2)^T,\qquad
    \ell^{-1}=2-w_4-w_5-w_2g_1-w_3g_2.
\]
By \eqref{eq:varfun}, the sensitivity vector is
\[
    \db(\w)=\ell\left[(1+g_1^2+g_2^2)\1+
       \bigl(1,(1-g_1)^2,(1-g_2)^2,g_1^2,g_2^2\bigr)^T\right],
\]
where $\1$ is the vector of five ones.

Suppose that $w_1+w_2+w_3=w_4+w_5=1/2$. Then $0\leq g_1,g_2\leq1/3$, so each of the first three points is more sensitive than either of the last two. For a pair joining the two groups, $\w$ is therefore pairwise optimal whenever the point in $\{4,5\}$ has zero weight.

For exchanges within either group, the two group totals remain unchanged. The characterization of pairwise optimality in \eqref{eq:BEX_conv_pair} gives three simple rules.
\begin{enumerate}
    \item Processing $12$ sets $w_2=0$, since $d_1>d_2$ whenever $w_2>0$. Similarly, processing $13$ sets $w_3=0$.
    \item If $w_2+w_3>0$, processing $23$ gives both points positive weight, since at either endpoint the point with zero weight is more sensitive. Pairwise optimality therefore requires $d_2=d_3$, or equivalently $g_1=g_2$. Thus
    \[
        w_2:w_3=(1+w_4):(1+w_5).
    \]
    \item If $w_2=0$ and $w_3>0$, then $g_1=0<g_2$ throughout any reallocation between points $4$ and $5$. Hence $d_4<d_5$ throughout, and processing $45$ assigns their entire weight to point $5$. The symmetric conclusion holds if $w_3=0$ and $w_2>0$.
\end{enumerate}

\newpage
\paragraph{Ordering of the pairs.}
Consider a batch starting with $w_1,w_2,w_3>0$, $w_4=1/2$ and $w_5=0$, as in the initial design. By \eqref{eq:BEX_pairs}, the batch contains $16$ ordered pairs, fixed at its beginning. First process $15,25,35$. The design is already pairwise optimal for each of these pairs. Next process the seven ordered pairs in \paperref{Table}{tab:supp-ordering}, reading each row from left to right. Finally, process $14,41,24,42,34,43$. Since point $4$ now has zero weight, none of these six pairs admits an improvement.

\begin{table}[!ht]
\centering
\caption{Changes in the design weights during the middle part of a batch starting with $w_4=1/2$. The initial weights at points $2$ and $3$ are $x$ and $y$. Each subsequent row gives the weights after processing the indicated pairs, with $w_1=1/2-w_2-w_3$ throughout.}
\label{tab:supp-ordering}
\smallskip
\renewcommand{\arraystretch}{1.15}
\begin{tabular}{@{}lcccc@{}}
\toprule
Pairs processed & $w_2$ & $w_3$ & $w_4$ & $w_5$\\
\midrule
Initially & $x$ & $y$ & $1/2$ & $0$\\
$12,21$ & $0$ & $y$ & $1/2$ & $0$\\
$45$ & $0$ & $y$ & $0$ & $1/2$\\
$23$ & $2y/5$ & $3y/5$ & $0$ & $1/2$\\
$13,31$ & $2y/5$ & $0$ & $0$ & $1/2$\\
$32$ & $4y/25$ & $6y/25$ & $0$ & $1/2$\\
\bottomrule
\end{tabular}
\end{table}

The key is to process $23$ and $32$ at different stages of the batch. Since the pairs are selected at the beginning, BEX still processes $23$ after $12$ has reduced $w_2$ to zero. This restores positive weight at point $2$. Similarly, processing $32$ restores positive weight at point $3$ after $13$. In both cases the combined weight is split in the ratio $2:3$ between points $2$ and $3$, since $w_4=0$ and $w_5=1/2$.

Thus the first three weights are again positive, and $w_4=0$, $w_5=1/2$. For a batch starting with $w_5=1/2$, interchange labels $2$ and $3$ and simultaneously labels $4$ and $5$ in the ordering above. By symmetry, the batch ends with $w_4=1/2$ and $w_5=0$, so the construction continues indefinitely.

\paragraph{Failure of convergence to optimality.}
The first exchange within the group $\{1,2,3\}$ strictly decreases the loss in every batch. Nevertheless, $w_4+w_5=1/2$ throughout, so $\ell\geq2/3$. For any design, $\ell^{-1}\leq2$, with equality when all weight is assigned to point $1$. Thus the efficiency never exceeds $(1/2)/(2/3)=3/4$.

In fact, \paperref{Table}{tab:supp-ordering} gives $w_2+w_3=2y/5\leq(2/5)(x+y)$ at the end of the batch. The same bound holds with the labels interchanged. Hence $w_2+w_3\to0$, the loss decreases to $2/3$ and the efficiency increases to $3/4$. The designs at the beginnings of the batches have precisely two accumulation points,
\[
    (1/2,0,0,1/2,0)^T\qquad\text{and}\qquad(1/2,0,0,0,1/2)^T.
\]
Both yield the same sensitivity vector $(4/3,4/3,4/3,2/3,2/3)^T$. Their information matrices are therefore equivalent by \paperref{Lemma}{lem:sens_equivalence}. Thus even convergence of the entire sensitivity vector does not guarantee convergence to optimality.

\paragraph{Higher dimensions.}
For any $m>3$, append $m-3$ zeros to each regressor, take $\B=\I_m$ and set $\A=[\e_1\ \e_4\ \cdots\ \e_m]$. The resulting $D_A$-criterion has degree and rank $s=r=m-2$. Since the extended information matrix is $\diag(\M,\I_{m-3})$, the criterion value is still $\ell$. By \eqref{eq:sens_def}, each sensitivity increases by $m-3$, so the sensitivity ordering and all exchanges are unchanged. The efficiency now tends to $(3/4)^{1/(m-2)}<1$. In particular, for $m=5$ the ordering above prevents convergence to optimality even with the default batch sizes $n_s=N$ and $n_a=m$.
\end{document}